\pdfoutput=1
\documentclass[a4paper]{article}
\newif\ifsubmission
\submissiontrue

\newif\ifhasbibfile
\IfFileExists{refs.bib}{\hasbibfiletrue
}{\hasbibfilefalse
}

\usepackage[T1]{fontenc}
\DeclareFontShape{OT1}{cmr}{m}{scit}{<->ssub*cmr/m/sc}{}
\usepackage{slantsc}

\usepackage[margin=1in]{geometry}
\usepackage{amsmath}
\usepackage{amsthm}
\usepackage{aliascnt}
\usepackage{amssymb}
\usepackage{graphicx}
\graphicspath{{figs/}}
\usepackage{booktabs}
\usepackage{multirow}
\usepackage[dvipsnames]{xcolor}
\usepackage{mathrsfs}
\usepackage[utf8]{inputenc}
\usepackage{adjustbox}
\usepackage{microtype}
\usepackage{enumerate}
\usepackage{verbatim}
\usepackage{tikz}
\usetikzlibrary{shapes,calc,math,backgrounds,matrix}

\usepackage[backend=biber,
bibstyle=numeric,
citestyle=numeric-comp,
maxcitenames=3,
maxbibnames=20,
sorting=ydnt
]{biblatex}
\ifhasbibfile
\fi

\usepackage{hyperref}
\hypersetup{
	colorlinks,
	allcolors=blue,
	unicode,
	bookmarksopen,
	bookmarksdepth=2,
	pdftitle={An Article Template},
	pdfauthor={Anonymous},
	pdfkeywords={article template, placeholder text, LaTeX}
}

\usepackage[capitalise,noabbrev]{cleveref}
\crefname{cond}{Condition}{Conditions}
\creflabelformat{cond}{(#2C#1#3)}
\crefname{eitem}{}{}
\creflabelformat{eitem}{(#2#1#3)}
\crefname{step}{\textbf{Step}}{\textbf{Steps}}
\creflabelformat{step}{{\bf #2#1#3}}

\theoremstyle{plain}
\newtheorem{theorem}{Theorem}[section]
\newaliascnt{corollary}{theorem}

\aliascntresetthe{corollary}
\newaliascnt{lemma}{theorem}
\newtheorem{lemma}[lemma]{Lemma}
\aliascntresetthe{lemma}

\newaliascnt{axiom}{theorem}

\aliascntresetthe{axiom}
\newaliascnt{conjecture}{theorem}

\aliascntresetthe{conjecture}
\newaliascnt{fact}{theorem}

\aliascntresetthe{fact}
\newaliascnt{hypothesis}{theorem}

\aliascntresetthe{hypothesis}
\newaliascnt{assumption}{theorem}

\aliascntresetthe{assumption}
\newaliascnt{proposition}{theorem}
\newtheorem{proposition}[proposition]{Proposition}
\aliascntresetthe{proposition}
\newaliascnt{criterion}{theorem}

\aliascntresetthe{criterion}
\theoremstyle{definition}
\newaliascnt{definition}{theorem}

\aliascntresetthe{definition}
\newaliascnt{example}{theorem}
\newtheorem{example}[example]{Example}
\aliascntresetthe{example}
\newaliascnt{remark}{theorem}
\newtheorem{remark}[remark]{Remark}
\aliascntresetthe{remark}
\newaliascnt{problem}{theorem}

\aliascntresetthe{problem}
\newaliascnt{principle}{theorem}

\aliascntresetthe{principle}

\crefname{theorem}{Theorem}{Theorems}
\Crefname{theorem}{Theorem}{Theorems}
\crefname{corollary}{Corollary}{Corollaries}
\Crefname{corollary}{Corollary}{Corollaries}
\crefname{lemma}{Lemma}{Lemmas}
\Crefname{lemma}{Lemma}{Lemmas}
\crefname{claim}{Claim}{Claims}
\Crefname{claim}{Claim}{Claims}
\crefname{axiom}{Axiom}{Axioms}
\Crefname{axiom}{Axiom}{Axioms}
\crefname{conjecture}{Conjecture}{Conjectures}
\Crefname{conjecture}{Conjecture}{Conjectures}
\crefname{fact}{Fact}{Facts}
\Crefname{fact}{Fact}{Facts}
\crefname{hypothesis}{Hypothesis}{Hypotheses}
\Crefname{hypothesis}{Hypothesis}{Hypotheses}
\crefname{assumption}{Assumption}{Assumptions}
\Crefname{assumption}{Assumption}{Assumptions}
\crefname{proposition}{Proposition}{Propositions}
\Crefname{proposition}{Proposition}{Propositions}
\crefname{criterion}{Criterion}{Criteria}
\Crefname{criterion}{Criterion}{Criteria}
\crefname{definition}{Definition}{Definitions}
\Crefname{definition}{Definition}{Definitions}
\crefname{example}{Example}{Examples}
\Crefname{example}{Example}{Examples}
\crefname{remark}{Remark}{Remarks}
\Crefname{remark}{Remark}{Remarks}
\crefname{problem}{Problem}{Problems}
\Crefname{problem}{Problem}{Problems}
\crefname{principle}{Principle}{Principles}
\Crefname{principle}{Principle}{Principles}

\usepackage[linesnumbered,ruled,vlined,commentsnumbered]{algorithm2e}

\makeatletter
\def\begin@lgo{\begin{minipage}{1in}\begin{tabbing}
        \quad\=\qquad\=\qquad\=\qquad\=\qquad\=\qquad\=\qquad\=\qquad\=\qquad\=\qquad\=\qquad\=\qquad\=\qquad\=\kill}
\def\end@lgo{\end{tabbing}\end{minipage}}

\newenvironment{algobox}
{\begin{tabular}{|l|}\hline\begin@lgo}
{\end@lgo\\\hline\end{tabular}}

\def\beginc@de{\noindent\begin{center}\begin{minipage}{1in}\ttfamily
        \begin{tabbing}~~~~\=~~~~\=~~~~\=~~~~\=~~~~\=~~~~\=~~~~\=~~~~\=\kill}
\def\endc@de{\end{tabbing}\end{minipage}\end{center}}

\makeatother

\usepackage[pagewise]{lineno}
\usepackage[colorinlistoftodos]{todonotes}

\definecolor{done}{rgb}{0.55, 0.71, 0.0}
\definecolor{highpriority}{rgb}{0.82, 0.1, 0.26}
\definecolor{lowpriority}{rgb}{1.0, 0.75, 0.0}
\definecolor{mediumpriority}{rgb}{1.0, 0.49, 0.0}

\newcommand{\Mcomment}[3]{\ifsubmission
	\else
	\unskip\ {\color{#1}\bfseries\sffamily(#2: #3)}\fi
}
\newcommand{\TaskNewPerson}[3]{\expandafter\newcommand\csname #2\endcsname[1]{\Mcomment{#3}{#2}{##1}}\expandafter\newcommand\csname Task#1\endcsname[2][mediumpriority]{\expandafter\TaskPerson[backgroundcolor=##1]{#1}{##2}}}

\newcommand*{\TaskPerson}[3][]{\ifsubmission
	\else
	\todo[inline,#1]{\textbf{(#2)} #3}\fi
}

\newcommand{\email}[1]{\href{mailto:#1}{\texttt{#1}}}

\IfFileExists{ccicons.sty}{\usepackage{ccicons}\newcommand{\ccbyicon}{\ccby\enspace}}{\newcommand{\ccbyicon}{}}
\newcommand{\ccbynotice}{\ccbyicon This work is licensed under a \href{https://creativecommons.org/licenses/by/4.0/}{Creative Commons Attribution 4.0 International License (CC BY 4.0)}.}
\makeatletter
\def\ps@ccbyfoot{\let\@mkboth\@gobbletwo
	\let\@oddhead\@empty
	\let\@evenhead\@empty
	\def\@oddfoot{\reset@font\vtop{\hsize\textwidth
		\centering\thepage\par\smallskip
		{\scriptsize\sffamily\ccbynotice\par}}}\let\@evenfoot\@oddfoot}
\newcommand{\ccbylicense}{\@ifstar
	{\pagestyle{ccbyfoot}\thispagestyle{ccbyfoot}}{\thispagestyle{ccbyfoot}}}
\makeatother

\newcommand{\printtemplatebibliography}{\ifhasbibfile
		\printbibliography
	\else
		\paragraph{Bibliography note}
		Add a file named \texttt{refs.bib} to print the bibliography.
	\fi
}

\usetikzlibrary{positioning,arrows.meta}
\theoremstyle{plain}
\newtheorem*{restated*}{\restatedhead}
\newcommand{\restatedhead}{}
\newenvironment{restated}[1]{\renewcommand{\restatedhead}{\Cref*{#1}}\begin{restated*}}{\end{restated*}}
\crefname{part}{part}{parts}
\creflabelformat{part}{#2(#1)#3}
\newcounter{ovstep}
\crefname{ovstep}{Step}{Steps}
\newcommand{\defprob}[3]{\par\vspace{1mm}\noindent\fbox{\begin{minipage}{\dimexpr\textwidth-2\fboxsep-2\fboxrule\relax}
  #1 \\
  \textbf{Input:} #2 \\
  \textbf{Output:} #3
\end{minipage}}\par\smallskip}
\newcommand{\mis}{\textnormal{\textsc{Maximum Independent Set}}}
\newcommand{\mwis}{\textnormal{\textsc{Maximum Weight Independent Set}}}

\hypersetup{
	pdftitle={Maximum Independent Set in Even-Hole-Free Graphs in Polynomial Time},
	pdfauthor={Duc A. Hoang},
	pdfkeywords={even-hole-free graphs, maximum independent set, graph algorithms}
}

\title{\textbf{Maximum Independent Set in\\Even-Hole-Free Graphs in Polynomial Time}}
\author{Duc A.\ Hoang \\ VNU University of Science, Vietnam National University \\ Hanoi, Vietnam \\ \email{hoanganhduc@hus.edu.vn}}
\date{}

\begin{document}
\maketitle

\begin{abstract}
An \emph{independent set} of a graph is a set of pairwise nonadjacent vertices.
Given a graph, \textsc{Maximum Independent Set} asks for an independent set of maximum size.
A \emph{hole} is an induced cycle of length at least four, and a graph is \emph{even-hole-free} if it contains no hole of even length.
The complexity of \textsc{Maximum Independent Set} on even-hole-free graphs has been open for many years, and a quasipolynomial-time algorithm for it is known.
We show that \textsc{Maximum Independent Set} can be solved in polynomial time on even-hole-free graphs.
More precisely, we give an algorithm that finds a maximum independent set of every $n$-vertex even-hole-free graph in time polynomial in~$n$.

\end{abstract}

\section{Introduction}\label{sec:intro}

An \emph{independent set} of a graph $G$ is a set of pairwise nonadjacent vertices of $G$.
The \emph{independence number} $\alpha(G)$ is the maximum cardinality of an independent set of $G$.
In \mis{}, we are given a graph $G$ and asked to find an independent set of size $\alpha(G)$.
A \emph{hole} is an induced cycle of length at least four.
A graph is \emph{even-hole-free} if it contains no hole of even length.
We study \mis{} on even-hole-free graphs, that is, the following problem.
\defprob{\mis{} on Even-Hole-Free Graphs}
{A finite simple even-hole-free graph $G$ on $n$ vertices.}
{An independent set of $G$ of size $\alpha(G)$.}

In \mwis{}, each vertex is assigned a weight and we wish to maximize the sum of the weights of the vertices in an independent set.

A graph is \emph{chordal} if it contains no hole, so every chordal graph is even-hole-free.
On the other hand, an odd cycle of length at least five is even-hole-free but is not chordal.
For an overview of the structural and algorithmic results on even-hole-free graphs, we refer readers to the survey of Vu\v{s}kovi\'c~\cite{Vuskovic2010survey}.

\subsection{Our main result}

In this subsection, we recall the status of the problem and state our main result.
The complexity of \mis{} on even-hole-free graphs has been open for many years.
Vu\v{s}kovi\'c~\cite{Vuskovic2010survey} and da Silva and Vu\v{s}kovi\'c~\cite{daSilva2013starcutsets} explicitly mentioned this problem in 2010 and 2013, respectively.
Recently, Chudnovsky, Gartland, Hajebi, Lokshtanov and Spirkl~\cite{Chudnovsky2025treeIV} gave a quasipolynomial-time algorithm for \mwis{} on even-hole-free graphs.
In particular, their algorithm solves \mis{} in quasipolynomial time by assigning weight one to each vertex.
The question of whether \mis{} can be solved in polynomial time on this graph class was raised again in two papers on the tree-independence number~\cite{Chudnovsky2026polylog,Chudnovsky2026minor}.

In this paper, we answer this question in the affirmative.
Throughout, we measure running time in terms of the number $n$ of vertices of the input graph.

\begin{theorem}\label{thm:main}
\mis{} can be solved in polynomial time on even-hole-free graphs.
More precisely, there is an algorithm that, for every $n$-vertex even-hole-free graph, finds a maximum independent set in time polynomial in $n$.
\end{theorem}

\subsection{Related work}\label{sec:related}

In this subsection, we review related results on even-hole-free graphs and on algorithms for independent sets.
Conforti, Cornu\'ejols, Kapoor and Vu\v{s}kovi\'c~\cite{Conforti2002decomposition,Conforti2002recognition} gave a decomposition theorem for even-hole-free graphs and a polynomial-time algorithm for recognizing them.
Later, da Silva and Vu\v{s}kovi\'c~\cite{daSilva2013starcutsets} gave a decomposition in which one of the possible outcomes is a star cutset.
A \emph{star cutset} is a set of vertices whose deletion disconnects the graph and which contains a vertex adjacent to all its other vertices.
Trotignon and Vu\v{s}kovi\'c~\cite{Trotignon2012twojoins} showed that \mwis{} can be solved in polynomial time on even-hole-free graphs with no star cutset.
Conforti, Gerards and Pashkovich~\cite{Conforti2015stable} obtained a polynomial-time algorithm for the weighted problem on even-hole-free graphs with no cap.
A \emph{cap} consists of a hole and a vertex outside it whose only neighbors on the hole are two consecutive vertices.
Chudnovsky, Thomass\'e, Trotignon and Vu\v{s}kovi\'c~\cite{Chudnovsky2019pyramid} solved the weighted problem in polynomial time on even-hole-free graphs with no pyramid (defined in \cref{sec:prelim}).
Abrishami et al.~\cite{Abrishami2022separators} also obtained this result, as a consequence of a polynomial bound on the number of minimal separators of these graphs.

Two algorithms for the unweighted problem use a simple property of even-hole-free graphs.
The union of two independent sets induces a forest, since a shortest cycle in the resulting bipartite graph would be an even hole.
Husi\'c, Thomass\'e and Trotignon~\cite{Husic2019fpt} used this property to show that finding an independent set of size $k$ is fixed-parameter tractable with respect to $k$.
Bonnet, Thomass\'e, Tran and Watrigant~\cite{PTAS} obtained a polynomial-time approximation scheme by local search.

Another approach uses tree decompositions.
The \emph{tree-independence number} of a graph is the minimum, over its tree decompositions, of the largest independence number of a bag~\cite{Yolov,DMS}.
Chudnovsky et al.~\cite{Chudnovsky2026inducedXV} showed that, for every fixed positive integer $t$, an $n$-vertex even-hole-free graph with no clique of size $t$ has treewidth $O(\log n)$ and \mis{} can be solved in polynomial time on such graphs.
For the whole class, their quasipolynomial-time algorithm~\cite{Chudnovsky2025treeIV} uses a bound of $O(\log^{10} n)$ on the tree-independence number.
To see the difficulty in obtaining a polynomial bound this way, suppose that each bag of a given tree decomposition has independence number at most $b$.
Enumerating the independent subsets of a bag by trying all subsets of size at most $b$ takes $n^{O(b)}$ time.
Even a logarithmic bound on $b$ would only give a quasipolynomial bound by this argument.
Sintiari and Trotignon~\cite{Sintiari2021layered} constructed even-hole-free graphs with no clique of size four and with arbitrarily large treewidth, which they call layered wheels.
By a lemma of Dallard, Milani\v{c} and \v{S}torgel~\cite{DMS}, which follows from Ramsey's theorem, the treewidth of a graph is bounded by a function of its tree-independence number and its clique number.
Since layered wheels have clique number at most three, their tree-independence number is unbounded.
Consequently, the $n^{O(b)}$ estimate above does not give a uniform polynomial-time guarantee for \mis{} on all even-hole-free graphs.
In \cref{sec:overview}, we explain how our algorithm avoids this obstacle.

\subsection{Overview of the algorithm and its analysis}\label{sec:overview}

In this subsection, we explain the idea of our algorithm and the steps of its analysis.
Let $G$ be an even-hole-free graph on $n$ vertices.
Our algorithm finds a maximum independent set of $G$ by deleting vertices one at a time.
It deletes a vertex only if some maximum independent set of the current graph avoids this vertex, so the independence number never changes.
The algorithm stops when no edge remains, and since each deleted vertex is an endpoint of an edge, this happens after at most $n-1$ deletions if $n\ge1$.
At that point, the remaining vertices are pairwise nonadjacent and their number is $\alpha(G)$, so they form a maximum independent set of $G$.
The difficulty lies in deciding, in polynomial time, which vertex we may delete.
For example, if $G$ is a star with center $x$ and at least two leaves, then we may delete $x$, but deleting a leaf decreases the independence number.

To decide which endpoint of an edge $xr$ to delete, we solve a smaller problem on an induced subgraph that contains neither $x$ nor $r$.
We choose the edge so that this subgraph is \emph{hub-free}, that is, none of its vertices is the center of a proper wheel or a loaded pyramid corner; these configurations are defined in \cref{sec:prelim}.
Every hub-free even-hole-free graph has a vertex ordering such that, whenever an initial segment is deleted, the neighbors of each remaining component among the deleted vertices form a set of bounded independence number.
Along such an ordering, a dynamic program solves the smaller problem in polynomial time.

By \cref{sec:related,rem:td}, no uniform constant gives such an ordering for all even-hole-free graphs, so this ordering argument does not guarantee polynomial time for \mis{} on the input graph itself.
In the \emph{central bag method}, a separator found in an induced subgraph with fewer hubs is grown into a separator of the whole graph.
Chudnovsky et~al.~\cite{Chudnovsky2025treeIV} use this method to reduce their separator problem to the case where one of the two vertices to be separated has no hub among its neighbors.
Their full argument gives the $O(\log^{10} n)$ tree-independence bound and the quasipolynomial-time algorithm for \mwis{}, hence also for \mis{}, recalled above.
Our approach to \mis{} differs in the following two respects.
First, for every hub-free even-hole-free graph, we construct in polynomial time an ordering with an absolute-constant bound on the independence number of the deleted neighbors of each remaining component (\cref{thm:order}), using \cref{lem:globalhit}.
Second, each deletion decision asks whether some maximum independent set of one suitably chosen hub-free induced subgraph avoids the neighbors of $r$ (\cref{ovstep:delete,ovstep:edge}).
Our reduction therefore requires the constant ordering bound only on that subgraph and does not use the central bag method.

\begin{figure}[tb]
\centering
\begin{adjustbox}{max width=\textwidth}
\begin{tikzpicture}[line width=.6pt,node distance=5mm,font=\small,
  act/.style={draw,rounded corners=2pt,align=flush center,text width=6cm,
    inner sep=4pt,minimum height=7mm},
  test/.style={act,fill=MidnightBlue!30},
  stop/.style={draw,rounded corners=2pt,align=flush center,inner sep=4pt,
    minimum height=7mm},
  note/.style={align=flush left,text width=6cm,inner sep=1pt},
  flow/.style={-{Stealth[length=2mm]}}]
  \node[act] (input) {Input: an even-hole-free graph $G$};
  \node[test,below=of input] (edge) {Does $G$ have an edge?};
  \node[act,below=8mm of edge] (pair) {Choose an ordered pair $(x,r)$ of adjacent vertices minimizing $|U(x,r)|$, and let $H=G[U(x,r)]$};
  \node[act,below=of pair] (order) {Order $V(H)$ one vertex at a time: in a remaining component $D$, delete $D\cap Z$ for a balanced separator $Z$ that is a union of at most $K$ cliques, or the least vertex of $D$ if $Z$ misses $D$};
  \node[act,below=of order] (dp) {Run the dynamic program along the rooted forest of the ordering};
  \node[test,below=of dp] (avoid) {Does some maximum independent set of $H$ avoid $N_G(r)$?};
  \node[stop,text width=2.6cm,below=8mm of avoid.south west,anchor=north west] (delx) {Delete $x$ from $G$};
  \node[stop,text width=2.6cm,below=8mm of avoid.south east,anchor=north east] (delr) {Delete $r$ from $G$};
  \coordinate (notes) at ($(input.east)+(9mm,0)$);
  \node[stop,anchor=west] (return) at (notes |- edge.east) {Return $V(G)$};
  \node[note,text width=3.3cm,right=2mm of return] {A maximum independent set of the input graph (\cref{prop:correct})};
  \node[note,anchor=west] at (notes |- pair.east) {\Cref{ovstep:edge}: $H$ is hub-free (\cref{lem:host,lem:nohub})};
  \node[note,anchor=west] at (notes |- order.east) {\Cref{ovstep:structure,ovstep:order}: whenever an initial segment of the ordering is deleted from $H$, each remaining component $C$ satisfies $\alpha_H(N_H(C))\le L$ (\cref{thm:order}, using \cref{lem:balanced,lem:globalhit})};
  \node[note,anchor=west] at (notes |- dp.east) {\Cref{ovstep:dp}: the tables are computed correctly (\cref{lem:projection,lem:score})};
  \node[note,anchor=west] at (notes |- avoid.east) {\Cref{ovstep:delete}: the deletion does not change $\alpha(G)$ (\cref{lem:safe})};
  \node[note,anchor=west] at (notes |- delr.east) {At most $n-1$ deletions if $n\ge1$, and each iteration takes polynomial time (\cref{prop:correct,sec:time})};
  \draw[flow] (input) -- (edge);
  \draw[flow] (edge) -- node[right]{yes} (pair);
  \draw[flow] (edge) -- node[above]{no} (return);
  \draw[flow] (pair) -- (order);
  \draw[flow] (order) -- (dp);
  \draw[flow] (dp) -- (avoid);
  \draw[flow] (avoid.south -| delx) -- node[left]{yes} (delx);
  \draw[flow] (avoid.south -| delr) -- node[right]{no} (delr);
  \coordinate (merge) at ($(delx.south)+(0,-4mm)$);
  \coordinate (loop) at ($(edge.west)+(-6mm,0)$);
  \draw[flow] (delr.south) |- (merge);
  \draw[flow] (delx.south) -- (merge) -| (loop) -- (edge.west);
\end{tikzpicture}
\end{adjustbox}
\caption{The main loop of the algorithm, where $G$ denotes the current graph, initially the input graph on $n$ vertices.
The shaded boxes are tests, and after each deletion the algorithm returns to the first test.
The notes on the right name the steps of the overview and the results that justify the parts of the loop, the output and the running time.
The set $U(x,r)$, the constants $K$ and $L$ and balanced separators are introduced in \cref{ovstep:delete,ovstep:structure,ovstep:order}.}\label{fig:overview}
\end{figure}
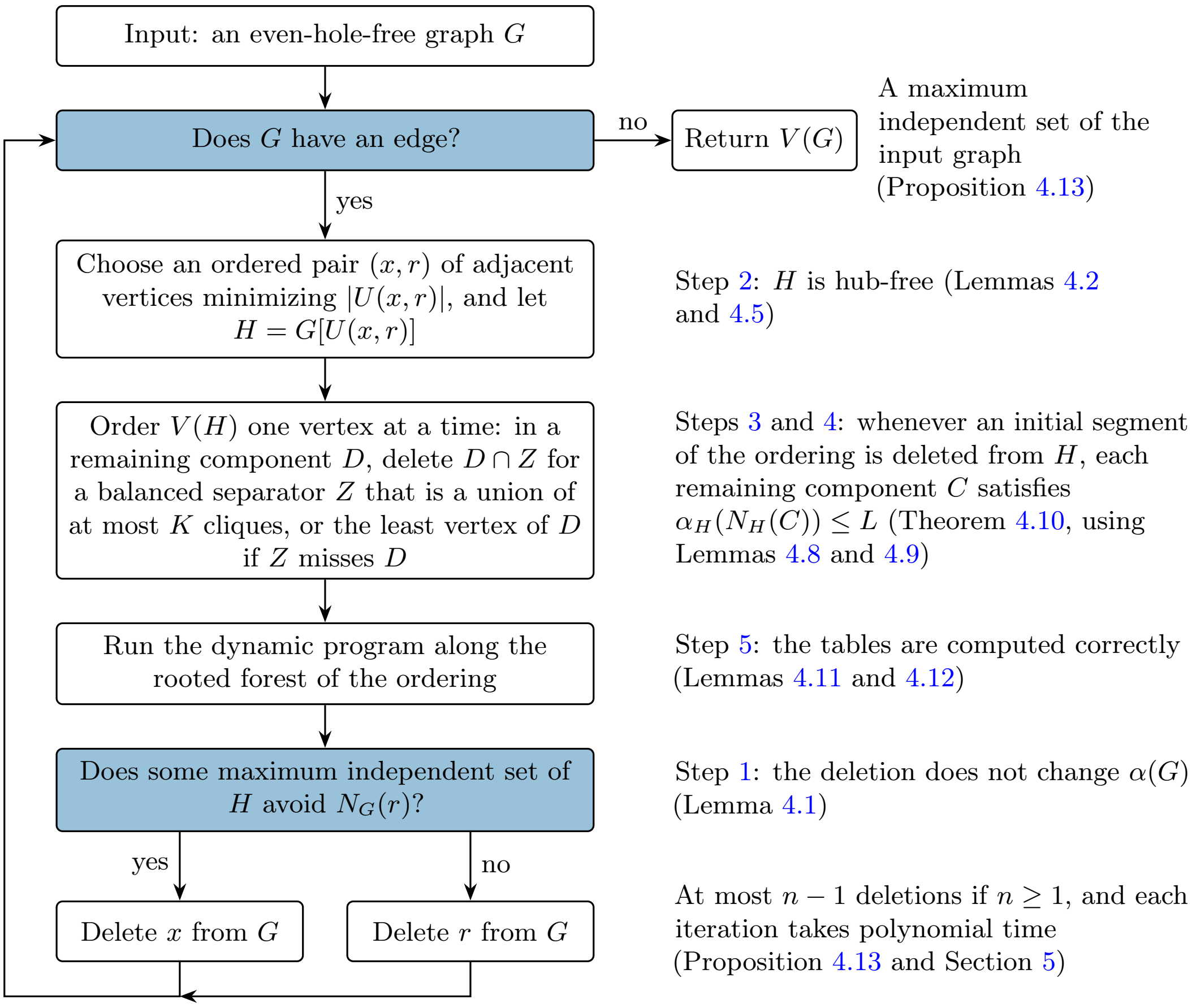

Our proof has to answer two questions.
The first question is which endpoint of a given edge we may delete, and \cref{ovstep:delete} below answers it.
Our second question is how to find this endpoint in polynomial time, and we split it into three smaller questions.
\Cref{ovstep:edge} chooses the edge so that the smaller problem concerns a hub-free graph.
The structure of hub-free even-hole-free graphs that we use is described in \cref{ovstep:structure}, and \cref{ovstep:order} shows how to find it.
Finally, \cref{ovstep:dp} uses this structure to decide which endpoint to delete.
\Cref{fig:overview} illustrates how these steps fit into one iteration of the algorithm and which results justify them.

\refstepcounter{ovstep}\label{ovstep:delete}In Step~\theovstep, we ask which endpoint of a given edge we may delete.
We use the notation of \cref{sec:prelim}: $N(v)$ and $N[v]$ denote the neighborhood and the closed neighborhood of a vertex $v$, and $\alpha(S)$ denotes the independence number of the subgraph induced by a vertex set $S$.
Let $x$ and $r$ be adjacent vertices of $G$.
We delete $x$ and its neighbors temporarily, and we let $U(x,r)$ be the union of the remaining components that contain a neighbor of $r$.
By \cref{lem:safe}, if some maximum independent set of $G[U(x,r)]$ contains no neighbor of $r$, then we can delete $x$, and otherwise we can delete $r$.
Intuitively, the difference $\alpha(U(x,r))-\alpha(U(x,r)\setminus N(r))$ is the number of vertices outside $N[x]$ that we lose by choosing $r$ when we choose no other neighbor of $x$.
If we lose none, then some independent set containing $r$ is at least as large as every independent set containing $x$.
Otherwise, for every independent set $T\subseteq N(x)$ containing $r$, an exchange argument shows that dropping $r$ from $T$ allows us to choose at least one more vertex outside $N[x]$.
In this case, every maximum independent set containing $r$ can be replaced by one that avoids $r$, possibly by changing the entire choice outside $N[x]$.
The exchange argument uses that $G$ is even-hole-free: every induced path joining two nonadjacent neighbors of $x$ with interior outside $N[x]$ has odd length, since together with $x$ it induces a hole.
After \cref{ovstep:delete}, each deletion decision reduces to one question about the smaller graph $G[U(x,r)]$, namely whether some maximum independent set of this graph avoids $N(r)$.
This question still concerns maximum independent sets in an even-hole-free graph, so the rule alone does not make the problem easier.
Next, we use our freedom in choosing the edge to give $G[U(x,r)]$ more structure.

\refstepcounter{ovstep}\label{ovstep:edge}In Step~\theovstep, we ask which edge we should use.
The deletion rule holds for every ordered pair of adjacent vertices, so we may choose the pair.
We choose a pair for which $|U(x,r)|$ is minimum, and we can find such a pair by computing $U(x,r)$ for all ordered pairs of adjacent vertices.
Let $J$ be the subgraph of $G$ induced by $U(x,r)$, its neighbors and $x$.
We say that a vertex $v$ is \emph{covered} in $J$ if $J-N_J[v]$ is nonempty and connected, and each neighbor of $v$ has a neighbor in $J-N_J[v]$.
We use this name because the vertices of $J-N_J[v]$ and their neighbors cover all vertices of $J$ except $v$.
By \cref{lem:host}, every vertex of $U(x,r)$ is covered in $J$.
If some vertex of $U(x,r)$ were not covered, we could find another pair $(x',r')$ with $U(x',r')\subsetneq U(x,r)$, and this argument again uses parity.
By \cref{lem:nohub}, a covered vertex of an even-hole-free graph is neither the center of a proper wheel nor a loaded pyramid corner.
For proper wheels, we use the proper wheel theorem of Abrishami, Chudnovsky and Vu\v{s}kovi\'c~\cite{ISTD1} in the form stated by Chudnovsky et~al.~\cite{Chudnovsky2026inducedXV}, and for loaded pyramids, we re-prove the part of a theorem of Chudnovsky et~al.~\cite{Chudnovsky2025treeIV} that we need.
Hence, $G[U(x,r)]$ is hub-free.
The graph $G$ itself need not be hub-free.
For example, the vertex $9$ in \cref{ex:union} is the center of a proper wheel, and the algorithm chooses $x=9$ there.
After \cref{ovstep:edge}, every deletion decision concerns a hub-free even-hole-free graph, and we never need to decompose $G$ itself.
Next, we describe the structure of hub-free even-hole-free graphs that we use to answer the question from \cref{ovstep:delete}.

\refstepcounter{ovstep}\label{ovstep:structure}In Step~\theovstep, we describe the structure of hub-free even-hole-free graphs that we use.
We show that every hub-free even-hole-free graph has a vertex ordering with the following property (\cref{thm:order}).
Whenever an initial segment of the ordering is deleted, the neighbors of each remaining component among the deleted vertices form a set of independence number at most $L$, where $L$ is an absolute constant.
An independent set contains at most $L$ vertices of such a set.
Hence, the independent sets of deleted vertices forbid at most $(n+1)^L$ different sets of vertices in each remaining component.
This bound keeps the number of table entries in \cref{ovstep:dp} polynomial.
For a nonempty graph, the ordering also gives a tree decomposition in which every bag has independence number at most $L+1$ (\cref{rem:td}).
After \cref{ovstep:structure}, the question from \cref{ovstep:delete} reduces to finding such an ordering of $G[U(x,r)]$ and using it.
\Cref{ovstep:order} finds the ordering in polynomial time, and \cref{ovstep:dp} uses it.

\refstepcounter{ovstep}\label{ovstep:order}In Step~\theovstep, we explain how to find this ordering.
Let $H$ be a hub-free even-hole-free graph.
We order the vertices of $H$ by working on one remaining component at a time.
Let $D$ be a remaining component, and let $B$ be the set of its neighbors among the deleted vertices.
Initially, no vertex is deleted, so $B=\varnothing$ for every component of $H$.
We delete vertices of $D$ so that the new components again have sets of deleted neighbors with small independence number.
For this purpose, we use a \emph{balanced separator} for $B$, that is, a set $Z$ such that every component of $H[D\cup B]-Z$ meets $B$ in a set of independence number at most $K$, where $K$ is the absolute constant in \cref{eq:constants}.
If $\alpha(B)\le 2K+1$, then some union of at most $K$ cliques is a balanced separator for $B$, and we can find one in polynomial time (\cref{lem:balanced}).
We delete the vertices of this separator in $D$ one at a time, or the least vertex of $D$ if the separator misses $D$.
Whenever a component needs a new separator, its set of deleted neighbors has independence number at most $2K+1$, and in between, this independence number is at most $2K+1+K=L$ (\cref{thm:order}).
Thus, we can repeat the procedure until all vertices of $H$ are ordered.

Proving that such a separator exists is the main structural part of our argument.
We use \emph{brambles}, that is, families of connected vertex sets in which every two members intersect or are joined by an edge (see \cref{sec:prelim}).
If $\alpha(B)\le 2K+1$, then the connected sets $Y$ of $H[D\cup B]$ with $\alpha(Y\cap B)>K$ form a bramble, since two such sets that are disjoint and joined by no edge would contain $2K+2$ pairwise nonadjacent vertices of $B$.
A set meets every member of this bramble exactly when it is a balanced separator for $B$.
Hence, it suffices to show that, for every bramble in a hub-free even-hole-free graph, some union of at most $K$ cliques meets all its members (\cref{lem:globalhit}).
We prove this statement in three parts.
The first part is global: for every bramble, there is a set of at most $23$ vertices whose closed neighborhoods together meet every member of the bramble (\cref{lem:centres}).
Here, we adapt a path argument of Chudnovsky et~al.~\cite{Chudnovsky2026inducedXV}.
The second part is local: for each such vertex $a$, the members that avoid $a$ but meet $N(a)$ all meet a set of independence number at most $29$ together with a subset of $N(a)$ of independence number at most $2$ (\cref{lem:localhit}).
Adding $a$ to the second set keeps its independence number at most $2$ and takes care of the members that contain $a$.
This local bound relies on \cref{lem:routes}, which states that, in a hub-free even-hole-free graph, no three pairwise disjoint paths, no two of which are joined by an edge, lead from $N(a)$ to an induced subgraph that has no clique cutset and is disjoint from $N[a]$.
The third part turns bounds on the independence number into numbers of cliques.
Since an even-hole-free graph has no induced cycle of length four, a family of polynomially many cliques that contains every maximal clique can be constructed in polynomial time (\cref{lem:pool}).
For every nonnegative integer $t$, every vertex set of independence number at most $t$ is covered by at most $t+\binom{t}{2}$ cliques from this family (\cref{lem:cliquecover}).
Together, the three parts give the value of $K$ in \cref{eq:constants}.

Although the existence proof uses brambles, the algorithm never constructs one.
It tries every union of $K$ distinct cliques from the family, or the union of the whole family if the family has fewer than $K$ members.
For each union, it finds the components left in $H[D\cup B]$ and tests for independence every set of $K+1$ vertices of $B$ that lies in one of these components.
The union passes exactly when none of these sets is independent.
Since $K$ is a constant, there are polynomially many unions to try, and each check takes polynomial time.
After \cref{ovstep:order}, we can construct the ordering of \cref{ovstep:structure} for $G[U(x,r)]$ in polynomial time.
It remains to use this ordering to answer the question from \cref{ovstep:delete}.

\refstepcounter{ovstep}\label{ovstep:dp}In Step~\theovstep, we use the ordering to answer the question from \cref{ovstep:delete}.
Let $H=G[U(x,r)]$.
The ordering of $H$ defines a rooted forest on $V(H)$.
For each vertex $v$, the vertex set $D_v$ of its subtree is the component that contains $v$ just before $v$ is deleted.
An independent set chosen outside $D_v$ affects the choices inside $D_v$ only through the vertices of $D_v$ that it forbids.
By \cref{ovstep:structure}, there are at most $(n+1)^L$ possible sets of forbidden vertices in $D_v$.
For each such set $P$, the table at $v$ records the maximum size of an independent set of $H[D_v\setminus P]$, together with a flag that shows whether some independent set of this size avoids $N_G(r)$.
The possible sets $P$ are generated from the roots toward the leaves, since the restrictions at a child come from those at its parent and from the choice made at the parent (\cref{lem:projection}).
We then compute the tables from the leaves toward the roots: at each vertex $v$, we compare excluding $v$ with including $v$ when $v\notin P$, and we add the values of the children, no two of whose subtrees are joined by an edge (\cref{lem:score}).
The flag at $v$ is true exactly when some maximizing choice avoids $N_G(r)$ at $v$ and gives true flags at all children.
At the roots, these entries show whether some maximum independent set of $H$ avoids $N_G(r)$, and hence which endpoint of $xr$ we delete.
After \cref{ovstep:dp}, each deletion decision takes polynomial time, which answers the second question.

We now put the steps together.
Each iteration of our algorithm chooses $x$ and $r$ as in \cref{ovstep:edge}, constructs the ordering of $G[U(x,r)]$ as in \cref{ovstep:structure,ovstep:order}, runs the dynamic program of \cref{ovstep:dp}, and deletes $x$ or $r$ according to \cref{ovstep:delete}.
By \cref{prop:correct}, the vertices left when the algorithm stops form a maximum independent set of $G$.
Since $K$ and $L$ are constants, each iteration takes polynomial time, and the algorithm runs in $O(n^3(n+1)^{2L})$ time in total (\cref{sec:time}).

The rest of this paper is organized as follows.
In \cref{sec:prelim}, we give the necessary definitions.
\Cref{sec:algorithm} describes the algorithm, and \cref{sec:correctness} proves its correctness by following \cref{ovstep:delete,ovstep:edge,ovstep:structure,ovstep:order,ovstep:dp}.
We analyze the running time and prove \cref{thm:main} in \cref{sec:time}.
Finally, \cref{sec:brambles} proves \cref{lem:globalhit}, the main structural result behind \cref{ovstep:order}.

\section{Preliminaries}\label{sec:prelim}

We use $V(G)$ and $E(G)$ to denote the sets of vertices and edges of a (simple, undirected) graph $G$, respectively.
In this section, we fix our notation, describe the configurations used in the proof, and recall some properties of tree decompositions.

\subsection{Graph notation}

In this subsection, we fix our notation for graphs, sets and paths.
All graphs considered in this paper are finite.
For $S\subseteq V(G)$, we denote by $G[S]$ the subgraph of $G$ induced by $S$.
We write $G-S$ for $G[V(G)\setminus S]$ and $G-v$ for $G-\{v\}$.
When we speak of a component or a path as a set, we mean its vertex set.
A nonempty vertex set $S$ is \emph{connected} if $G[S]$ is connected.

The neighborhood of a vertex $v$ in $G$, denoted by $N_G(v)$, is the set $\{w\in V(G):vw\in E(G)\}$.
The closed neighborhood of $v$ in $G$, denoted by $N_G[v]$, is simply the set $N_G(v)\cup\{v\}$.
For $S\subseteq V(G)$, the \emph{neighborhood} $N_G(S)$ is the set of vertices in $V(G)\setminus S$ with a neighbor in $S$, and $N_G[S]=S\cup N_G(S)$.
We omit the subscript $G$ when the graph is clear.

As in Chudnovsky et~al.~\cite{Chudnovsky2025treeIV}, a set $X$ is \emph{complete} to a disjoint set $Y$ if every vertex of $X$ is adjacent to every vertex of $Y$, and $X$ is \emph{anticomplete} to $Y$ if no edge joins $X$ and $Y$.
A vertex $v$ is complete or anticomplete to $Y$ if $\{v\}$ is.
A \emph{clique} is a set of pairwise adjacent vertices.
We write $\alpha_G(S)$ for $\alpha(G[S])$, or $\alpha(S)$ if $G$ is clear.
In particular, $\alpha_G(\varnothing)=0$.

A path with ends $x$ and $y$ is an $xy$-path.
Unless otherwise specified, paths are induced and their lengths count edges.
We allow a path with a single vertex.
The \emph{interior} of a path consists of all its vertices except its ends.
For two vertices $u,v$ of a path $P$, we denote by $uPv$ the subpath of $P$ from $u$ to $v$.
As in Diestel~\cite{Diestel}, for vertex sets $X$ and $Y$, an \emph{$X$--$Y$ path} is a path whose first vertex is its only vertex in $X$ and whose last vertex is its only vertex in $Y$.
Every induced subgraph of an even-hole-free graph is even-hole-free.

\subsection{Configurations}

In this subsection, we describe the configurations used in the proof and define hubs.
We use the configurations of Chudnovsky and Seymour~\cite{Chudnovsky2023bisimplicial}.
A \emph{theta} with \emph{ends} $s$ and $t$ consists of three internally disjoint $st$-paths of length at least two and no further edges.
A \emph{pyramid} consists of a triangle with vertices $b_1,b_2,b_3$, a vertex $a$ outside the triangle, and three paths $P_1,P_2,P_3$ of positive length joining $a$ to $b_1,b_2,b_3$, respectively.
The paths meet only at $a$, at most one has length one, and the triangle edges are the only other edges.
We call $a$ the \emph{apex} and the triangle the \emph{base} of the pyramid.
A \emph{prism} consists of two disjoint triangles and three disjoint paths joining corresponding vertices of the triangles, with no further edges.
A \emph{near-prism} is defined in the same way, except that the two triangles may share one vertex, in which case the corresponding path has length zero.
The three paths of a theta, a pyramid or a near-prism are its \emph{constituent paths}.
A constituent path of a pyramid is \emph{short} if it has length one, and \emph{long} otherwise.

As in Chudnovsky, Thomass\'e, Trotignon and Vu\v{s}kovi\'c~\cite{Chudnovsky2019pyramid}, a \emph{wheel} consists of a hole, called the \emph{rim}, and a vertex outside it, called the \emph{center}, with at least three neighbors on the rim.
A wheel is \emph{even} if its center has an even number of neighbors on the rim.
Chudnovsky and Seymour~\cite{Chudnovsky2023bisimplicial} do not count a vertex with exactly three neighbors on a hole, two of them adjacent, as the center of a wheel, but this difference does not affect even wheels.
We follow Chudnovsky et al.~\cite{Chudnovsky2025treeIV} in defining proper wheels, loaded pyramids and hubs.
A wheel is \emph{proper} unless the neighbors of the center on the rim induce a three-vertex path or the disjoint union of an edge and a single vertex.

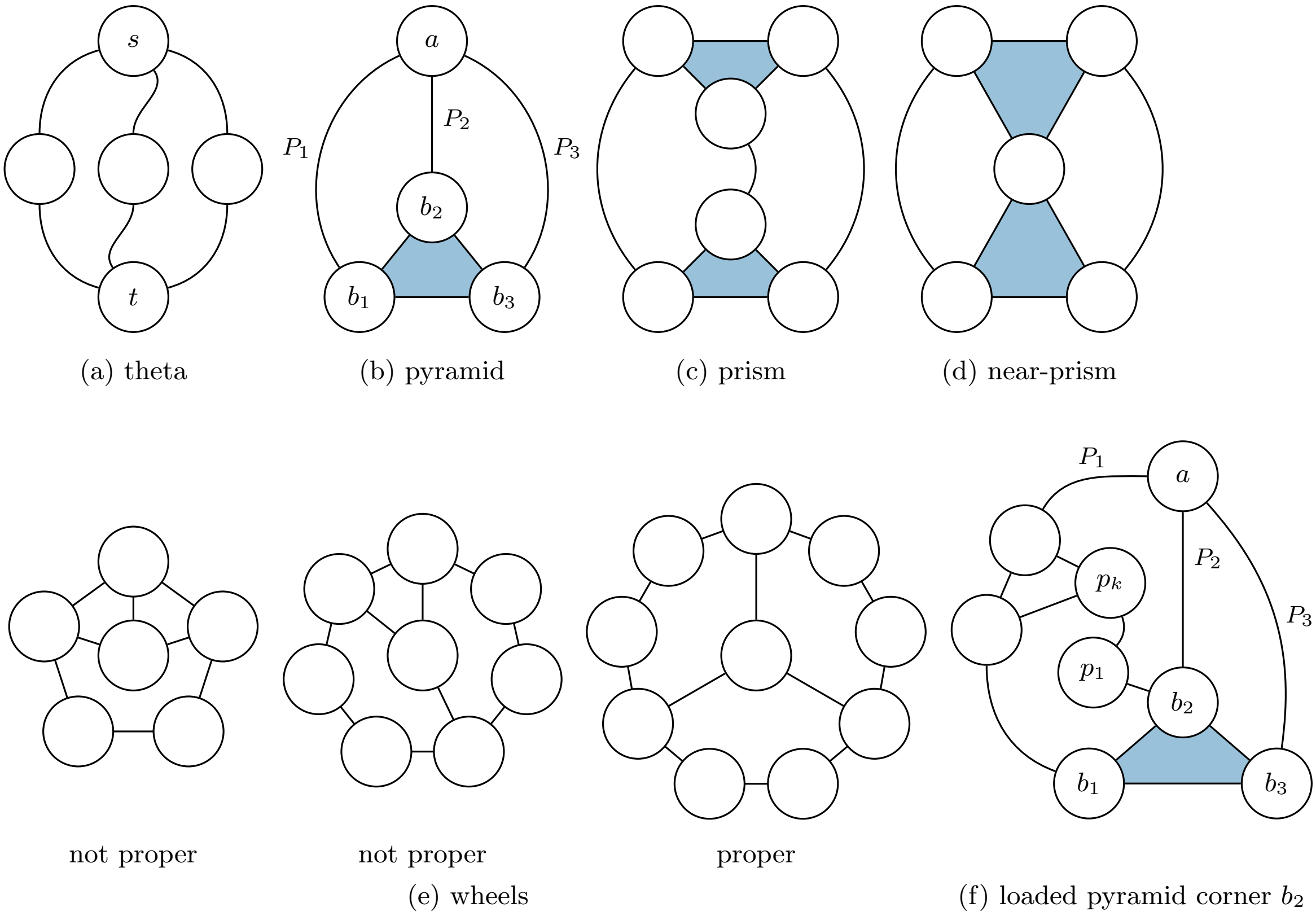
\begin{figure}[tb]
\centering
\begin{adjustbox}{max width=\textwidth}
\begin{tikzpicture}[line width=.6pt,font=\small,
  vertex/.style={circle,draw=black,fill=white,inner sep=0pt,
  minimum size=8.2mm,font=\small},
  base/.style={fill=MidnightBlue!30,draw=none},
  pcap/.style={anchor=north,font=\small},
  pl/.style={font=\footnotesize}]
  \begin{scope}
    \node[vertex] (s) at (0,3) {$s$};
    \node[vertex] (t) at (0,0) {$t$};
    \node[vertex] (m1) at (-1.1,1.5) {};
    \node[vertex] (m2) at (0,1.5) {};
    \node[vertex] (m3) at (1.1,1.5) {};
    \draw (s) to[out=195,in=90] (m1) to[out=-90,in=165] (t);
    \draw (s) to[out=-55,in=90] (m2) to[out=-90,in=125] (t);
    \draw (s) to[out=-15,in=90] (m3) to[out=-90,in=15] (t);
    \node[pcap] at (0,-.6) {(a) theta};
  \end{scope}
  \begin{scope}[xshift=3.5cm]
    \fill[base] (-.85,0) -- (0,1.05) -- (.85,0) -- cycle;
    \node[vertex] (a) at (0,3) {$a$};
    \node[vertex] (b1) at (-.85,0) {$b_1$};
    \node[vertex] (b2) at (0,1.05) {$b_2$};
    \node[vertex] (b3) at (.85,0) {$b_3$};
    \draw (b1) -- (b2) -- (b3) -- (b1);
    \draw (a) -- node[pl,right,pos=.45] {$P_2$} (b2);
    \draw (a) to[bend right=50] node[pl,left] {$P_1$} (b1);
    \draw (a) to[bend left=50] node[pl,right] {$P_3$} (b3);
    \node[pcap] at (0,-.6) {(b) pyramid};
  \end{scope}
  \begin{scope}[xshift=7cm]
    \fill[base] (-.85,3) -- (.85,3) -- (0,2.15) -- cycle;
    \fill[base] (-.85,0) -- (.85,0) -- (0,.85) -- cycle;
    \node[vertex] (u1) at (-.85,3) {};
    \node[vertex] (u2) at (.85,3) {};
    \node[vertex] (u3) at (0,2.15) {};
    \node[vertex] (w1) at (-.85,0) {};
    \node[vertex] (w2) at (.85,0) {};
    \node[vertex] (w3) at (0,.85) {};
    \draw (u1) -- (u2) -- (u3) -- (u1);
    \draw (w1) -- (w2) -- (w3) -- (w1);
    \draw (u1) to[bend right=40] (w1);
    \draw (u2) to[bend left=40] (w2);
    \draw (u3) to[bend left=30] (w3);
    \node[pcap] at (0,-.6) {(c) prism};
  \end{scope}
  \begin{scope}[xshift=10.5cm]
    \fill[base] (-.85,3) -- (.85,3) -- (0,1.5) -- cycle;
    \fill[base] (-.85,0) -- (.85,0) -- (0,1.5) -- cycle;
    \node[vertex] (u1) at (-.85,3) {};
    \node[vertex] (u2) at (.85,3) {};
    \node[vertex] (c) at (0,1.5) {};
    \node[vertex] (w1) at (-.85,0) {};
    \node[vertex] (w2) at (.85,0) {};
    \draw (u1) -- (u2) -- (c) -- (u1);
    \draw (w1) -- (w2) -- (c) -- (w1);
    \draw (u1) to[bend right=40] (w1);
    \draw (u2) to[bend left=40] (w2);
    \node[pcap] at (0,-.6) {(d) near-prism};
  \end{scope}
  \begin{scope}[yshift=-4.2cm]
    \foreach \i in {0,...,4} \coordinate (r\i) at ({90+72*\i}:1.1);
    \draw (r0) -- (r1) -- (r2) -- (r3) -- (r4) -- (r0);
    \node[vertex] (c) at (0,0) {};
    \foreach \i in {4,0,1} \draw (c) -- (r\i);
    \foreach \i in {0,...,4} \node[vertex] at (r\i) {};
    \node[pcap] at (0,-2.1) {not proper};
  \end{scope}
  \begin{scope}[xshift=3.39cm,yshift=-4.2cm]
    \foreach \i in {0,...,6} \coordinate (r\i) at ({90+360/7*\i}:1.25);
    \draw (r0) -- (r1) -- (r2) -- (r3) -- (r4) -- (r5) -- (r6) -- (r0);
    \node[vertex] (c) at (0,0) {};
    \foreach \i in {0,1,4} \draw (c) -- (r\i);
    \foreach \i in {0,...,6} \node[vertex] at (r\i) {};
    \node[pcap] at (0,-2.1) {not proper};
  \end{scope}
  \begin{scope}[xshift=7.3cm,yshift=-4.2cm]
    \foreach \i in {0,...,8} \coordinate (r\i) at ({90+40*\i}:1.6);
    \draw (r0) -- (r1) -- (r2) -- (r3) -- (r4) -- (r5) -- (r6) -- (r7) -- (r8) -- (r0);
    \node[vertex] (c) at (0,0) {};
    \foreach \i in {0,3,6} \draw (c) -- (r\i);
    \foreach \i in {0,...,8} \node[vertex] at (r\i) {};
    \node[pcap] at (0,-2.1) {\vphantom{t}proper};
  \end{scope}
  \node[pcap] at (3.92,-6.75) {(e) wheels};
  \begin{scope}[xshift=12.3cm,yshift=-5.7cm]
    \fill[base] (-1.1,0) -- (0,.95) -- (1.1,0) -- cycle;
    \node[vertex] (a) at (0,3.6) {$a$};
    \node[vertex] (b1) at (-1.1,0) {$b_1$};
    \node[vertex] (b2) at (0,.95) {$b_2$};
    \node[vertex] (b3) at (1.1,0) {$b_3$};
    \node[vertex] (q) at (-1.85,2.85) {};
    \node[vertex] (q2) at (-2.3,1.8) {};
    \draw (b1) -- (b2) -- (b3) -- (b1);
    \draw (a) -- node[pl,right,pos=.3] {$P_2$} (b2);
    \draw (a) to[out=180,in=60] node[pl,above,pos=.45] {$P_1$} (q);
    \draw (q) -- (q2);
    \draw (q2) to[out=-90,in=160] (b1);
    \draw (a) to[bend left=25] node[pl,right] {$P_3$} (b3);
    \node[vertex] (p1) at (-1.05,1.3) {$p_1$};
    \node[vertex] (pk) at (-.85,2.35) {$p_k$};
    \draw (p1) -- (b2);
    \draw (p1) to[bend right=30] (pk);
    \draw (pk) -- (q) (pk) -- (q2);
    \node[pcap] at (-.6,-1.05) {(f) loaded pyramid corner $b_2$};
  \end{scope}
\end{tikzpicture}
\end{adjustbox}
\caption{The configurations defined in \cref{sec:prelim}, where circles are vertices, straight segments are edges, and curves represent induced paths whose internal vertices need not all be drawn.
(a) A theta with ends $s$ and $t$, (b) a pyramid with apex $a$ and shaded base $b_1b_2b_3$, (c) a prism and (d) a near-prism, with the triangles in (c) and (d) shaded.
(e) Two wheels that are not proper and a proper wheel.
(f) A loaded pyramid corner $b_2$ with the path $p_1\cdots p_k$; edges joining $b_1$ to this path may exist but are not drawn.}\label{fig:configurations}
\end{figure}

Let $P_1,P_2,P_3$ be the constituent paths of a pyramid with apex $a$ and base vertices $b_1,b_2,b_3$, respectively, where $P_2$ is the edge $ab_2$.
The vertex $b_2$ is a \emph{loaded pyramid corner} if, after possibly interchanging $P_1$ and $P_3$, there is a path $p_1\cdots p_k$ disjoint from the pyramid with the following properties.
\begin{enumerate}[(1)]
\item The path is anticomplete to $V(P_3)$, and $p_1$ is its only vertex adjacent to $b_2$.
\item The vertex $p_k$ has a neighbor in the interior of $P_1$.
\item The set $V(P_1)\setminus\{b_1\}$ is anticomplete to $\{p_1,\ldots,p_{k-1}\}$.
\end{enumerate}
Here, $k=1$ is allowed, and edges joining the path to $b_1$ are unrestricted.
The pyramid together with this path is a \emph{loaded pyramid}.
A \emph{hub} is the center of a proper wheel or a loaded pyramid corner.
A graph is hub-free if it has no hub.
If $J$ is an induced subgraph of $G$, then every configuration witnessing that a vertex is a hub in $J$ is also present in $G$.
Consequently, every induced subgraph of a hub-free graph is hub-free.
\Cref{fig:configurations} illustrates the configurations defined in this subsection.

\subsection{Clique cutsets, brambles and tree decompositions}

In this subsection, we recall clique cutsets, brambles and tree decompositions, together with the properties of tree decompositions that we use.
As in Cameron et al.~\cite{Cameron2018cap}, a \emph{clique cutset} of a graph is a clique whose deletion leaves a graph with at least two components, and an \emph{atom} is a graph with no clique cutset.
We consider only nonempty atoms.
Since the empty set is a clique, every atom is connected.

Two vertex sets \emph{touch} if they intersect or an edge joins them.
Following Diestel~\cite{Diestel}, we call a family of pairwise touching connected vertex sets a bramble.
We say that a set \emph{hits} a bramble if it meets every member of the bramble.
A \emph{tree decomposition} of a graph $G$ consists of a tree with a set of vertices of $G$, called a \emph{bag}, assigned to each node~\cite{Diestel}.
The nodes whose bags contain a given vertex of $G$ induce a nonempty subtree.
For each edge of $G$, some bag contains both ends.
The intersection of the end bags of a tree edge is its \emph{adhesion}~\cite{Chudnovsky2026inducedXV}.
We use the following standard properties of tree decompositions.

\begin{lemma}[{\cite{Diestel}}]\label{lem:td-facts}
Let $G$ be a graph with a tree decomposition on a tree $T$.
\begin{enumerate}[(a)]
\item\label[part]{lem:td-facts-a} If a connected vertex set meets bags at nodes in both components of $T-e$ for an edge $e$ of $T$, then it meets the adhesion of $e$.
\item\label[part]{lem:td-facts-b} Every clique of $G$ is contained in some bag.
\item\label[part]{lem:td-facts-c} Every bramble in $G$ is hit by some bag.
\end{enumerate}
\end{lemma}

\Cref{lem:td-facts-a} follows from the separation property of tree decompositions: the adhesion of an edge separates the vertices in bags on its two sides~\cite{Diestel}.
\Cref{lem:td-facts-b,lem:td-facts-c} are standard properties of tree decompositions~\cite{Diestel}.

Three earlier results help explain our use of brambles.
For even-hole-free graphs without proper wheel centers and with bounded clique number, a result of Abrishami, Alecu, Chudnovsky, Hajebi and Spirkl~\cite{ISTD10} bounds the treewidth.
Abrishami et~al.~\cite{Abrishami2024treeI} showed that even-hole-free graphs have bounded tree-independence number if none of their induced subgraphs is a pyramid or a complete graph on four vertices with one edge deleted.
With the definition of hub used here, Chudnovsky et al.~\cite{Chudnovsky2025treeIV} showed that two nonadjacent vertices of an $n$-vertex even-hole-free graph can be separated by the union of $O(\log n)$ cliques if one of the vertices has no hub among its neighbors.
In \cref{lem:globalhit}, we show that in a hub-free even-hole-free graph a constant number of cliques suffice to hit a given bramble, with no bound on the clique number.

\section{The algorithm}\label{sec:algorithm}

In this section, we describe the algorithm.
The main loop in \cref{sec:main-loop} deletes one vertex in each iteration, as in \cref{ovstep:delete,ovstep:edge}.
\Cref{sec:order} describes how we order the vertices of the chosen subgraph, as in \cref{ovstep:structure,ovstep:order}, and \cref{sec:tables} gives the dynamic program of \cref{ovstep:dp}.
We prove that the algorithm is correct in \cref{sec:correctness} and analyze its running time in \cref{sec:time}.

\subsection{The main loop}\label{sec:main-loop}

In this subsection, we describe the main loop of the algorithm, which deletes one vertex in each iteration.
Let $G_0$ be an even-hole-free graph on $n$ vertices.
We find a maximum independent set of $G_0$ by repeatedly deleting a vertex while preserving the independence number.
In each iteration, the current graph $G$ is the subgraph of $G_0$ induced by the remaining vertices.
For adjacent vertices $x$ and $r$ of $G$, let
\begin{equation}\label{eq:union}
 U(x,r)=\bigcup\{D:D\text{ is a component of }G-N[x]\text{ and }D\cap N(r)\ne\varnothing\}.
\end{equation}
Every vertex outside $U(x,r)$ with a neighbor in $U(x,r)$ is adjacent to $x$.

We fix an ordering of $V(G_0)$ to break ties, call the position of a vertex in this ordering its \emph{label}, and start with $S=V(G_0)$.
We repeat the following steps.
\begin{enumerate}[(1)]
\item\label[step]{step:pair} Let $G=G_0[S]$.
If $G$ has no edge, we stop.
Otherwise, we choose an ordered pair $(x,r)$ of adjacent vertices of $G$ minimizing $(|U(x,r)|,x,r)$ lexicographically.
\item\label[step]{step:order} Let $U=U(x,r)$ and $A=U\cap N_G(r)$.
We order the vertices of $H=G[U]$ by the procedure of \cref{sec:order}.
\item\label[step]{step:decide} Using \cref{sec:tables}, we determine whether some maximum independent set of $H$ avoids $A$.
If so, we delete $x$ from $S$.
Otherwise, we delete $r$ from $S$.
\end{enumerate}
When the loop stops, we return $S$.

We can find the pair in \cref{step:pair} by computing the components of $G-N_G[x]$ for each $x$.
If $U=\varnothing$, then $H$ is empty, its only maximum independent set avoids $A$, and we delete $x$.
The next example shows why we allow $G[U]$ to be disconnected and ask whether some maximum independent set avoids $N_G(r)$.

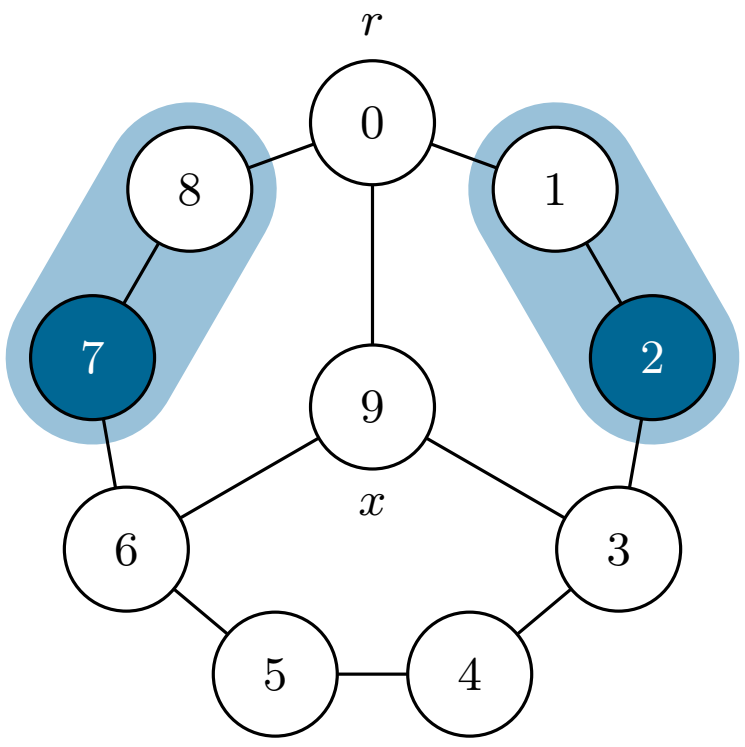
\begin{figure}[tb]
\centering
\begin{adjustbox}{max width=\textwidth}
\begin{tikzpicture}[vertex/.style={circle,draw=black,fill=white,inner sep=0pt,
  minimum size=8.2mm,font=\small}, selected/.style={vertex,fill=MidnightBlue,
  text=white},line width=.6pt,font=\small]
  \foreach \i in {0,...,8} \coordinate (v\i) at ({90-40*\i}:1.88);
  \coordinate (v9) at (0,0);
  \foreach \i/\j in {1/2,7/8}
    \draw[MidnightBlue!30,line cap=round,line width=11.5mm] (v\i) -- (v\j);
  \draw (v0) \foreach \i in {1,...,8}{--(v\i)} -- cycle;
  \foreach \i in {0,3,6} \draw (v9) -- (v\i);
  \foreach \i in {0,1,3,4,5,6,8,9} \node[vertex] at (v\i) {\i};
  \foreach \i in {2,7} \node[selected] at (v\i) {\i};
  \node[above=4.5mm] at (v0) {$r$};
  \node[below=4.5mm] at (v9) {$x$};
\end{tikzpicture}
\end{adjustbox}
\caption{The graph of \cref{ex:union} and a minimum union with two components, for $x=9$ and $r=0$.
The shaded pairs are the components of $G[U(x,r)]$.
In each pair, the open circle marks a neighbor of $r$.
The two filled circles form a maximum independent set of $G[U(x,r)]$ avoiding $N(r)$.}\label{fig:domain}
\end{figure}

\begin{example}\label{ex:union}
The graph in \cref{fig:domain} consists of a nine-cycle on $0,\ldots,8$ in this order and a vertex $9$ adjacent precisely to $0,3,6$.
Every hole containing $9$ uses a path of length three on the nine-cycle joining consecutive neighbors of $9$, so the graph is even-hole-free.
For each vertex $x$ on the nine-cycle, $G-N[x]$ is connected, has six or seven vertices and contains a neighbor of every vertex in $N(x)$.
For $x=9$, the graph $G-N[9]$ consists of three disjoint edges, and each neighbor of $9$ has neighbors in just two of these edges.
Thus, with the vertices ordered as $0,\ldots,9$, the algorithm chooses $(9,0)$ and $U(9,0)=\{1,2,7,8\}$.
Both $\{1,8\}$ and $\{2,7\}$ are maximum independent sets in this union.
Since the latter avoids $N(0)$, we delete $9$.
\end{example}

\subsection{Constructing the ordering}\label{sec:order}

In this subsection, we describe how we order the vertices of a hub-free even-hole-free graph $H$.
Whenever we delete an initial segment of the ordering, we want the neighborhood of each remaining component to have bounded independence number.
We first describe a family of cliques, then a search for balanced separators, and finally the procedure that deletes the vertices one at a time.
In \cref{sec:order-proof}, we show that this procedure orders all vertices of every hub-free even-hole-free graph and bounds the independence number of the neighborhood of each remaining component.

Farber~\cite{Farber} showed that the number of maximal cliques in a graph with no induced four-cycle is at most quadratic in its order.
We use a family of cliques that includes all maximal cliques and may include smaller ones.
This family lets us enumerate the possible balanced separators.

Let $J$ be a graph on $s$ vertices with no induced four-cycle.
We process its vertices in decreasing order of their labels, starting with the family $\{\varnothing\}$.
When we process $v$, let $F$ be the set of vertices already processed.
We update the family as follows.
\begin{enumerate}[(1)]
\item We replace each current clique $C$ by $C\cup\{v\}$ if $v$ is complete to $C$, and leave it unchanged otherwise.
\item\label[eitem]{step:pool-add} For every $u\in F$ nonadjacent to $v$, we add the set
$\{v\}\cup(F\cap N_J(u)\cap N_J(v))$.
\item We add the empty set and keep just one copy of each set.
\end{enumerate}
Let $\mathcal C(J)$ denote the resulting family after all vertices have been processed.

For a nonnegative integer $t$, let $c(t)=t+\binom{t}{2}$.
For the rest of the paper, let
\begin{equation}\label{eq:constants}
 K=23\big(c(29)+c(2)\big)=10074\qquad\text{and}\qquad L=3K+1=30223.
\end{equation}
We use $K$ to bound the number of cliques needed to hit a bramble and $L$ to bound the independence number of a neighborhood during the construction of the ordering.
The numbers $23$, $29$ and $2$ in \cref{eq:constants} come from \cref{lem:centres,lem:localhit}, and the function $c$ comes from \cref{lem:cliquecover}.

For an induced subgraph $J$ of $H$ and a set $B\subseteq V(J)$, we seek a set $Z\subseteq V(J)$ such that
\begin{equation}\label{eq:balance}
  \alpha_J(B\cap R)\le K\qquad\text{for every component $R$ of $J-Z$.}
\end{equation}
We call such a set a balanced separator for $B$.
We allow $J-Z$ to be empty or connected.
To search for a balanced separator, we consider the unions of exactly $\min(K,|\mathcal C(J)|)$ distinct members of $\mathcal C(J)$.
For each union $Z$, we find the components $R$ of $J-Z$ and test whether some $(K+1)$-subset of $B\cap R$ is independent.
Among the unions satisfying \cref{eq:balance}, we choose the one for which the increasing list of vertex labels is lexicographically least, with a proper prefix ordered first.
If no union satisfies \cref{eq:balance}, the search fails.

For a component $D$ of the graph induced by the remaining vertices, let $B=N_H(D)$.
Every vertex of $B$ has already been deleted.
Our goal is to keep $\alpha_H(B)$ bounded as we delete further vertices.
For this purpose, we use a balanced separator for $B$ in $H[D\cup B]$, keeping track of the vertices it contains in $D$.

Suppose that we need to choose a new set of vertices to delete in $D$.
We apply the search above to $J=H[D\cup B]$ and $B$.
If the search returns $Z$, we choose $T=D\cap Z$ if $D\cap Z\ne\varnothing$, and $T=\{\min D\}$ otherwise.
Minima refer to the original vertex labels.
In either case, $T$ is nonempty and $\alpha_H(T)\le K$.
We continue to delete vertices of $T$ in each resulting component as long as that component meets $T$.

More precisely, we maintain a list of pairs $(C,T)$.
Initially, the list contains the components $C$ of $H$ in order of least label, each paired with the empty set.
We repeat the following steps until the list is empty.
\begin{enumerate}[(1)]
\item Let $(C,T)$ be the first pair.
If $C\cap T=\varnothing$, we choose a new set $T$ as above with $D=C$.
If no candidate passes the test, we stop with failure.
\item We append $v=\min(C\cap T)$ to the ordering.
\item We replace the first pair by the pairs $(C',T)$ for the components $C'$ of $H[C\setminus\{v\}]$, in order of least label.
The rest of the list stays unchanged.
\end{enumerate}

\subsection{The dynamic program}\label{sec:tables}

In this subsection, we describe the dynamic program that decides which endpoint to delete.
Let $G$ be the current graph and let $x$ and $r$ be the adjacent vertices chosen in \cref{step:pair} of the main loop.
For $U=U(x,r)$, we order the vertices of $H=G[U]$ by the procedure of \cref{sec:order}.
We also keep the set $A=U\cap N_G(r)$, since $r$ itself does not belong to $H$.
Our goal is to decide whether some maximum independent set of $H$ avoids $A$.
The ordering gives a rooted forest on $V(H)$.
We first determine which vertices in each subtree may be forbidden by earlier choices.
We then work from the leaves to the roots to decide whether we can avoid $A$ without decreasing the independence number.

Let $v_1,\ldots,v_s$ be the vertices of $H$ in the order in which the procedure of \cref{sec:order} deletes them.
For $v=v_i$, let $D_v$ be the component containing $v$ in $H[\{v_i,\ldots,v_s\}]$, and let $B_v=N_H(D_v)$.
All vertices of $B_v$ precede $v$.

We form a rooted forest on $V(H)$.
The first vertex of each component of $H$ is a root.
The children of $v$ are the first vertices of the components of $H[D_v\setminus\{v\}]$.
We denote the set of children of $v$ by $C_v$.
A component of $H[D_v\setminus\{v\}]$ whose first vertex is $u$ remains intact until $u$ is deleted, and its only possible neighbors outside it are in $B_v\cup\{v\}$.
Consequently, this component is $D_u$, and
\begin{equation}\label{eq:children}
 D_v\setminus\{v\}=\biguplus_{u\in C_v}D_u
 \qquad\text{and}\qquad
 B_u\subseteq B_v\cup\{v\}\ \text{for every }u\in C_v.
\end{equation}
The sets in the union are pairwise anticomplete.
Starting from the components of $H$ and applying these partitions recursively gives each non-root vertex a unique parent.
Every parent precedes its children.\footnote{
This forest and the tree decomposition in \cref{rem:td} are classical constructions from the study of sparse Gaussian elimination, applied to the reverse ordering $v_s,\ldots,v_1$; see Liu~\cite{Liu}.
}

\begin{remark}\label{rem:td}
For nonempty $H$, we can also obtain a tree decomposition by joining the roots into a tree and assigning the bag $B_v\cup\{v\}$ to $v$.
Each edge occurs in the bag of its later endpoint.
By \cref{eq:children}, if a vertex belongs to $B_u$ for some $u$, then it occurs in every bag on the way from $u$ to its own vertex in the forest.
The bags containing it therefore induce a subtree.
This construction uses no property of $H$ or of the ordering, so it applies to every vertex ordering of every nonempty graph.
For the ordering of $H$ constructed above, \cref{thm:order} gives each bag independence number at most $L+1$.
Some maximum independent set of $H$ avoids $A$ if and only if $\alpha(H-A)=\alpha(H)$.
The tree decomposition above and the decomposition obtained by deleting $A$ from every bag therefore allow us to compute both numbers with the algorithm of Dallard, Milani\v{c} and \v{S}torgel~\cite{DMS}, using unit vertex weights.
We work with the forest directly, since the same tables give the maximum size and record whether it can be attained while avoiding $A$.
\end{remark}

An independent set chosen outside $D_v$ affects the choices inside $D_v$ only through its neighbors in $D_v$.
Bui-Xuan, Telle and Vatshelle~\cite{Boolean} also use unions of neighborhoods across a cut in algorithms for independent sets.
Among the vertices of $H$ outside $D_v$, only those in $B_v$ have neighbors in $D_v$.
Thus, the possible sets of forbidden vertices are precisely the members of the family
\[
 \mathcal P_v=\{D_v\cap N_H(T):T\subseteq B_v,\ T\text{ is independent}\}.
\]

Suppose that the vertices of $P\in\mathcal P_v$ are forbidden.
We may exclude $v$, and we may include $v$ if $v\notin P$.
Let $E=\varnothing$ in the first case and $E=\{v\}$ in the second.
For each child $u$ of $v$, the set of vertices we must now forbid in $D_u$ is
\begin{equation}\label{eq:projection}
 P_u(E)=D_u\cap\big(P\cup N_H(E)\big).
\end{equation}

We generate the families $\mathcal P_v$ in the order $v_1,\ldots,v_s$ as follows.
We start with $\{\varnothing\}$ at each root.
When we reach a vertex $v$, for each distinct set $P$ obtained at $v$ and each permitted choice of $E$, we add the set $P_u(E)$ of \cref{eq:projection} at each child $u$ of $v$.
In \cref{sec:tables-proof}, we show that this procedure produces exactly the families $\mathcal P_v$.

For each $v\in V(H)$ and $P\in\mathcal P_v$, let $f_v(P)=\alpha_H(D_v\setminus P)$.
We also need to know for which sets $P$ we can attain this maximum while avoiding $A$.
Let $\mathcal Q_v$ consist of the sets $P\in\mathcal P_v$ for which some maximum independent set of $H[D_v\setminus P]$ avoids $A$.
To compute $f_v(P)$, we compare the choices $E\subseteq\{v\}\setminus P$, where the choice $E$ has the value $|E|+\sum_{u\in C_v}f_u(P_u(E))$.
We put $P$ in $\mathcal Q_v$ if some choice of maximum value satisfies $E\cap A=\varnothing$ and $P_u(E)\in\mathcal Q_u$ for every $u\in C_v$.
\Cref{lem:score} shows that these rules compute $f_v$ and $\mathcal Q_v$ correctly.

We first generate the families $\mathcal P_v$ by the procedure above, and then we compute the tables in the order $v_s,\ldots,v_1$, so the table at each child is available when we need it.
At a leaf $v$, we have $D_v=\{v\}$.
If $v\in P$, the empty set is maximum and avoids $A$.
Otherwise, the unique maximum independent set is $\{v\}$, which avoids $A$ if and only if $v\notin A$.
Some maximum independent set of $H$ avoids $A$ exactly when $\varnothing\in\mathcal Q_v$ for every root $v$ (see \cref{eq:result}).

\section{Correctness}\label{sec:correctness}

In this section, we prove that the algorithm of \cref{sec:algorithm} returns a maximum independent set, following the steps of the overview.
We first show that the deletion rule preserves the independence number (\cref{sec:deletion}) and that the chosen subgraph is hub-free (\cref{sec:covered}).
Next, we show that the procedure of \cref{sec:order} orders all vertices of every hub-free even-hole-free graph and bounds the independence number of the neighborhood of each remaining component (\cref{sec:order-proof}).
This argument uses \cref{lem:globalhit}, which we prove in \cref{sec:brambles}.
Finally, we show that the dynamic program is correct (\cref{sec:tables-proof}) and combine these results (\cref{sec:correct-proof}).

\subsection{The deletion rule is safe}\label{sec:deletion}

In this subsection, we show that the deletion rule in \cref{step:decide} of the main loop preserves the independence number.
If $U(x,r)=\varnothing$, then $N[r]\subseteq N[x]$, and conversely.
In this case, we can replace $x$ by $r$ in every independent set containing $x$.

More generally, we ask whether some maximum independent set of $G[U(x,r)]$ avoids $N(r)$.
The following lemma shows that the answer determines an endpoint we can delete.

\begin{lemma}\label{lem:safe}
Let $x$ and $r$ be adjacent vertices of an even-hole-free graph $G$, and let $U=U(x,r)$.
\begin{enumerate}[(1)]
\item\label[part]{lem:safe-x} If $\alpha(U\setminus N(r))=\alpha(U)$, then $\alpha(G-x)=\alpha(G)$.
\item\label[part]{lem:safe-r} If $\alpha(U\setminus N(r))<\alpha(U)$, then $\alpha(G-r)=\alpha(G)$.
\end{enumerate}
\end{lemma}

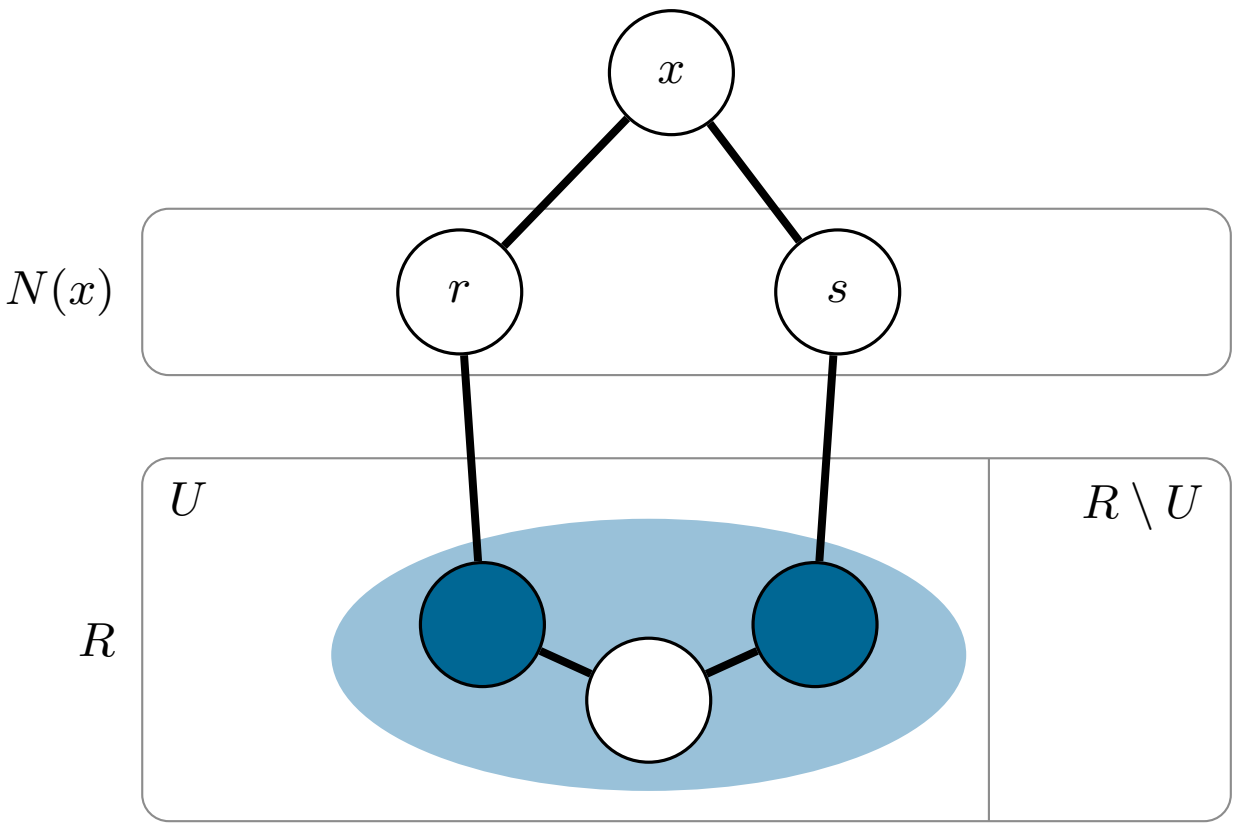
\begin{figure}[tb]
\centering
\begin{adjustbox}{max width=\textwidth}
\begin{tikzpicture}[line width=.6pt,font=\small,
  vertex/.style={circle,draw=black,fill=white,inner sep=0pt,
  minimum size=8.2mm,font=\small},
  selected/.style={vertex,fill=MidnightBlue,text=white},
  region/.style={draw=black!45,rounded corners=5pt,line width=.4pt},
  hl/.style={line width=1.5pt}]
  \draw[region] (-3.5,1.5) rectangle (3.7,2.6);
  \node[anchor=east] at (-3.55,2.05) {$N(x)$};
  \draw[region] (-3.5,-1.45) rectangle (3.7,.95);
  \draw[draw=black!45,line width=.4pt] (2.1,-1.45) -- (2.1,.95);
  \node[anchor=east] at (-3.55,-.25) {$R$};
  \node[anchor=north west] at (-3.45,.92) {$U$};
  \node[anchor=north east] at (3.65,.92) {$R\setminus U$};
  \fill[MidnightBlue!30] (-.15,-.35) ellipse (2.1cm and .9cm);
  \node[vertex] (x) at (0,3.5) {$x$};
  \node[vertex] (r) at (-1.4,2.05) {$r$};
  \node[vertex] (s) at (1.1,2.05) {$s$};
  \node[selected] (b1) at (-1.25,-.15) {};
  \node[vertex] (a1) at (-.15,-.65) {};
  \node[selected] (b2) at (.95,-.15) {};
  \draw[hl] (x) -- (r) -- (b1) -- (a1) -- (b2) -- (s) -- (x);
\end{tikzpicture}
\end{adjustbox}
\caption{The configuration excluded in the proof of \cref{lem:safe}.
In $R$, the filled circles lie in $I_2\setminus I_1$, and the open circle lies in $I_1\setminus I_2$.
The shaded region represents a hypothetical component of the graph induced by the symmetric difference of $I_1$ and $I_2$ that contains the interior of an $rs$-path.
The thick cycle consists of this path and $x$.}\label{fig:exchange}
\end{figure}

\begin{proof}
To prove both parts, we compare the largest independent sets that we can obtain after fixing the vertices chosen in $N(x)$, and \cref{fig:exchange} illustrates the configuration that we exclude in the second part.
The first part follows from a direct comparison of two such choices.
For the second part, we prove an exchange inequality, which says that the loss caused by choosing $r$ does not decrease when other neighbors of $x$ are chosen as well.\footnote{
Here, we adapt the proof of an exchange inequality of Trotignon and Vu\v{s}kovi\'c~\cite{Trotignon2012twojoins}, who exchange components of the bipartite graph induced by the union of two independent sets and use a parity condition on paths.
}
To justify the exchange, we use the odd length of induced paths joining nonadjacent neighbors of $x$ with interior outside $N[x]$.

Let $R=V(G)\setminus N[x]$.
For each independent set $T\subseteq N(x)$, let $h(T)=\alpha(R\setminus N(T))$.
Thus, $h(T)$ is the maximum number of vertices of $R$ we can add to $T$.

The sets $U$ and $R\setminus U$ are unions of different components of $G[R]$, and $r$ has no neighbor in $R\setminus U$.
Consequently, $h(\varnothing)=\alpha(U)+\alpha(R\setminus U)$ and $h(\{r\})=\alpha(U\setminus N(r))+\alpha(R\setminus U)$.
Subtracting, we obtain
\begin{equation}\label{eq:cancel}
 h(\varnothing)-h(\{r\})=\alpha(U)-\alpha(U\setminus N(r)).
\end{equation}

\begin{enumerate}[(1)]
\item Suppose that the difference in \cref{eq:cancel} is zero.
If no maximum independent set of $G$ contains $x$, we are done.
Otherwise, $\alpha(G)\le 1+h(\varnothing)$, since every independent set containing $x$ has size at most $1+h(\varnothing)$.
The vertex $r$ together with a maximum independent set of $G[R\setminus N(r)]$ forms an independent set of size $1+h(\{r\})=1+h(\varnothing)$.
Hence, this set is a maximum independent set of $G$ avoiding $x$.

\item Suppose that the difference is positive.
We show that dropping $r$ from an independent set in $N(x)$ allows us to add at least one more vertex of $R$.
Let $T\subseteq N(x)$ be independent with $r\in T$, and let $S=T\setminus\{r\}$.
We claim that
\begin{equation}\label{eq:exchange}
 h(T)+h(\varnothing)\le h(S)+h(\{r\}).
\end{equation}
Let $I_1$ and $I_2$ be maximum independent sets of $G[R\setminus N(T)]$ and $G[R]$, respectively.
The graph induced by their symmetric difference is bipartite with parts $I_1\setminus I_2$ and $I_2\setminus I_1$.
No component of this graph can contain both a neighbor of $r$ and a neighbor of some $s\in S$.
Indeed, a shortest $rs$-path with interior in such a component would have its first and last internal vertices in $I_2\setminus I_1$, since $I_1$ is anticomplete to $T$.
The path would have even length, including the case in which it has only one internal vertex.
Since $r$ and $s$ are nonadjacent and $x$ has no neighbor in the interior, the path together with $x$ would induce an even hole.

We construct independent sets $I_1'$ in $R\setminus N(S)$ and $I_2'$ in $R\setminus N(r)$.
Initially, both sets contain $I_1\cap I_2$.
For each component $C$ of the symmetric difference, if $C$ is anticomplete to $S$, we add $C\cap I_2$ to $I_1'$ and $C\cap I_1$ to $I_2'$.
Otherwise, $C$ is anticomplete to $\{r\}$, and we add $C\cap I_2$ to $I_2'$ and $C\cap I_1$ to $I_1'$.
These assignments respect both restrictions since $I_1$ is anticomplete to $T$.
The vertices of $I_1\cap I_2$ have no neighbors in the symmetric difference, and distinct components are anticomplete.
Thus, $I_1'$ and $I_2'$ are independent and $|I_1'|+|I_2'|=|I_1|+|I_2|$, proving \cref{eq:exchange}.

By \cref{eq:cancel,eq:exchange}, we have $h(S)-h(T)\ge h(\varnothing)-h(\{r\})\ge 1$, where the last inequality follows from integrality.
If no maximum independent set contains $r$, we are done.
Otherwise, let $I$ be such a set containing $r$.
Since $xr$ is an edge, $x\notin I$.
For $T=I\cap N(x)$ and $S=T\setminus\{r\}$, we obtain $|I|\le |T|+h(T)\le |S|+h(S)$.
Since $r\notin R$, the set $S$ together with a maximum independent set of $G[R\setminus N(S)]$ is a maximum independent set of $G$ avoiding $r$.
\qedhere
\end{enumerate}
\end{proof}

All components in \cref{eq:union} matter.
For example, let $G$ be the tree with edges $xr,rd,rp,pq$.
Of the two components of $G-N[x]$, the one on $\{p,q\}$ has a maximum independent set avoiding $N(r)$, whereas the one on $\{d\}$ does not.
Using only the first component would lead us to delete $x$, decreasing the independence number from three to two.

\subsection{The chosen subgraph is hub-free}\label{sec:covered}

In this subsection, we show that the subgraph $G[U(x,r)]$ in \cref{step:order} of the main loop is hub-free.
We say that a vertex $v$ is covered in $J$ if some component $C$ of $J-N_J[v]$ satisfies $N_J[C]=V(J)\setminus\{v\}$.
Equivalently, $J-N_J[v]$ is nonempty and connected, and each neighbor of $v$ has a neighbor in $J-N_J[v]$.
We give this property a name because the rest of this subsection uses it repeatedly.
When we require several vertices to be covered in $J$, we use the same graph $J$ for all of them.

We now show that if we minimize $|U(x,r)|$, then the vertices of $U(x,r)$ are all covered in one induced subgraph.
The covering component may depend on the vertex.
In fact, the following weaker minimality condition suffices.

\begin{lemma}\label{lem:host}
If $G$ is even-hole-free and $U=U(x,r)$ is inclusion-minimal among the sets in \cref{eq:union} over all ordered pairs of adjacent vertices of $G$, then every vertex of $U$ is covered in $G[U\cup N_G(U)\cup\{x\}]$.
\end{lemma}

\begin{proof}
We prove both properties of a covered vertex by showing that a violation would contradict the minimality of $U$.
Let $J=G[U\cup N_G(U)\cup\{x\}]$, and for $y\in U$, let $C$ be the component of $J-N_J[y]$ containing $x$.
We first show that each neighbor of $y$ has a neighbor in $C$.
We then show that $C$ is the only component of $J-N_J[y]$.
In each step, a violation gives adjacent vertices $x'$ and $r'$ with $U(x',r')\subsetneq U$.

Every vertex of $N_G(U)$ that remains in $J-N_J[y]$ belongs to $C$, since it is adjacent to $x$.
Moreover, $N_J[y]=N_G[y]$.
Every other component $E$ of $J-N_J[y]$ lies in $U\setminus\{y\}$.
It is also a component of $G-N_G[y]$, since no vertex of $U$ has a neighbor outside $J$.

Suppose that a neighbor $w$ of $y$ has no neighbor in $C$.
Then $w\in U$, since every neighbor of $y$ outside $U$ is adjacent to $x$.
All neighbors of $w$ lie in $J$, and those outside $N_G[y]$ belong to components different from $C$.
It follows that $U(y,w)\subseteq U\setminus\{y\}$, contrary to minimality.
Hence, every neighbor of $y$ has a neighbor in $C$.

Suppose now that some component $E\ne C$ remains.
Let $B=N_G(E)$.
This set is contained in $N_G(y)$.
The set $B$ is nonempty since $J$ is connected.
Indeed, each component in the union $U$ contains a neighbor of $r$, so $r\in N_G(U)$, and every vertex of $N_G(U)$, including $r$, is adjacent to $x$.
Every vertex of $B$ has a neighbor in each of $E$ and $C$.
If two vertices of $B$ were nonadjacent, we could join them by a shortest path with interior in $E$ and another with interior in $C$.
Each path of length $\ell$ would close through $y$ to a hole of length $\ell+2$.
Hence, both paths would have odd length.
Since their interiors are anticomplete, their union would be an even hole.
Thus, $B$ is a clique.

Let $b\in B$ and let $t\in E$ be a neighbor of $b$.
Since $B\subseteq N_G[b]$, each component of $G-N_G[b]$ meeting $E$ is contained in $E$.
Every neighbor of $t$ outside $N_G[b]$ belongs to $E$.
It follows that $U(b,t)\subseteq E\setminus\{t\}\subsetneq U$, again contrary to minimality.
Consequently, $C$ is the only component of $J-N_J[y]$, and $N_J[C]=V(J)\setminus\{y\}$.
\end{proof}

If a vertex $v$ is covered in an even-hole-free graph $G$, then all vertices outside $N_G[v]$ lie in a single component of $G-N_G[v]$.
We use this component to exclude the two configurations that would make $v$ a hub.
We first recall some consequences of a result of Chudnovsky and Seymour, which we use in \cref{sec:brambles}.
We then use the proper wheel theorem of Abrishami, Chudnovsky and Vu\v{s}kovi\'c to exclude a proper wheel with center $v$, and we re-prove the part of a theorem of Chudnovsky et~al.~\cite{Chudnovsky2025treeIV} that we need to exclude a loaded pyramid with corner $v$.
It follows that $J[U]$ is hub-free whenever $J$ is even-hole-free and every vertex of a set $U\subseteq V(J)$ is covered in $J$.

We will use the following consequences of the result of Chudnovsky and Seymour~\cite{Chudnovsky2023bisimplicial} to rule out several configurations.
The restriction on the neighbors that a vertex outside a hole has on the hole applies even when the vertex is a hub.

\begin{lemma}\label{lem:wheel-parity}
For every even-hole-free graph $G$, the following hold.
\begin{enumerate}[(a)]
\item The graph $G$ contains neither a theta nor a near-prism.
\item If a vertex of $G$ outside a hole $H$ has a positive even number of neighbors on $H$, then it has exactly two such neighbors and they are consecutive.
\end{enumerate}
\end{lemma}

\begin{proof}
We derive both parts from an observation of Chudnovsky and Seymour~\cite{Chudnovsky2023bisimplicial}: the graph $G$ contains no theta, no near-prism and no even wheel.
\begin{enumerate}[(a)]
\item This part is contained in the observation.
\item Let $x$ be a vertex outside $H$ with a positive even number of neighbors on $H$.
Since $H$ and $x$ do not form an even wheel, $x$ has exactly two neighbors on $H$.
If they were nonadjacent, then the two subpaths of $H$ joining them and the path through $x$ would form a theta.
\qedhere
\end{enumerate}
\end{proof}

The proper wheel theorem of Abrishami, Chudnovsky and Vu\v{s}kovi\'c~\cite{ISTD1}, in the form stated by Chudnovsky et~al.~\cite{Chudnovsky2026inducedXV}, excludes the first configuration, a proper wheel with center $v$.
It states that if $v$ is the center of a proper wheel with rim $H$ in a graph $G$ of a class that contains every even-hole-free graph, then no component $D$ of $G-N_G[v]$ satisfies $V(H)\subseteq N_G[D]$.
Here, we use the same definition of a proper wheel as Chudnovsky et~al.~\cite{Chudnovsky2026inducedXV}.

\begin{lemma}\label{lem:wheel}
If $v$ is covered in an even-hole-free graph $G$, then $v$ is not the center of a proper wheel in $G$.
\end{lemma}

\begin{proof}
To show that a covered vertex is not the center of a proper wheel, we apply the proper wheel theorem directly.
Since $v$ is covered, some component $D$ of $G-N_G[v]$ satisfies $N_G[D]=V(G)\setminus\{v\}$, and this set contains the rim of every wheel with center $v$.
Hence, by the proper wheel theorem, no wheel with center $v$ is proper.
\end{proof}

For the next lemma, we re-prove the part of a theorem of Chudnovsky et~al.~\cite{Chudnovsky2025treeIV} on loaded pyramids that we need.

\begin{lemma}\label{lem:nohub}
Let $G$ be an even-hole-free graph.
If $v$ is covered in $G$, then $v$ is not a hub of $G$.
Consequently, if $U\subseteq V(G)$ and every vertex of $U$ is covered in $G$, then $G[U]$ is hub-free.
\end{lemma}

\begin{proof}
To show that $v$ is not a hub, we argue by contradiction, using \cref{lem:wheel-parity,lem:wheel} and the fact that $G-N_G[v]$ is connected.
By \cref{lem:wheel}, $v$ is not the center of a proper wheel, so suppose that $v$ is a loaded pyramid corner.
We first choose a loaded pyramid with corner $v$ minimizing the number of vertices of the path $p_1\cdots p_k$ in the definition.
We show that $p_k$ has a neighbor in the interior of $P_1$ distinct from the neighbor of the apex on $P_1$.
We then obtain a contradiction either from four induced cycles through neighbors of $v$ whose lengths cannot all be odd, or from a theta.
Let $D=V(G)\setminus N_G[v]$.
Since $v$ is covered, $G[D]$ is connected, and by definition $v$ has no neighbor in $D$.

Among all loaded pyramids with corner $v$, we choose one whose path $P=p_1\cdots p_k$ has as few vertices as possible.
Let $a$, $b_1,b_2,b_3$ and $P_1,P_2,P_3$ be as in the definition of a loaded pyramid corner, with $b_2=v$ and $P_2=av$.
The neighbors of $v$ in the loaded pyramid are exactly $a,b_1,b_3,p_1$.
Since $P_2$ has length one, $P_1$ and $P_3$ have length at least two.
The path $P_1$ and the path $b_1va$ form a hole, as do $P_3$ and $b_3va$.
Since $G$ is even-hole-free, $P_1$ and $P_3$ have odd length at least three.
Let $\ell$ be the neighbor of $a$ on $P_1$, and let $y$ be the first neighbor of $p_k$ on $P_1$ as we go from $a$ to $b_1$.
Since $p_k$ is nonadjacent to $a$ and has a neighbor in the interior of $P_1$, the vertex $y$ lies in the interior of $P_1$.

We first show that $p_k$ has a neighbor in the interior of $P_1$ other than $\ell$.
If $y$ is adjacent to $b_1$, then $y\ne\ell$, since $P_1$ has length at least three.
Suppose now that $y$ is nonadjacent to $b_1$.
We show that $b_1$ has no neighbor on $P$ and that the neighbors of $p_k$ on $P_1$ form a clique.
In each of the two situations that we have to exclude, we replace $P_1$ by an $ab_1$-path $P_1'$ that contains $p_k$, and we define an index $i$.
Suppose first that $b_1$ has a neighbor on $P$.
Let $i$ be the greatest index such that $b_1$ is adjacent to $p_i$.
The path $P_1'$ follows $P_1$ from $a$ to $y$, continues through $p_k,\ldots,p_i$ and ends at $b_1$.
By the choices of $y$ and $i$, the only neighbor of $p_k$ on $aP_1y$ is $y$, and the only neighbor of $b_1$ on $p_i\cdots p_k$ is $p_i$.
The set $\{p_1,\ldots,p_{k-1}\}$ is anticomplete to $V(aP_1y)$ by the definition of a loaded pyramid corner, and $b_1$ has no neighbor on $aP_1y$ since it is nonadjacent to $y$.
Hence, $P_1'$ is induced.
Suppose next that $b_1$ has no neighbor on $P$ and that the neighbors of $p_k$ on $P_1$ do not form a clique.
Let $x$ be the last neighbor of $p_k$ on $P_1$ as we go from $a$ to $b_1$.
Then $x$ and $y$ are distinct and nonadjacent, and every other neighbor of $p_k$ on $P_1$ lies in the interior of $yP_1x$.
We obtain $P_1'$ from $P_1$ by replacing $yP_1x$ with the path $yp_kx$, and we set $i=k$.

In both situations, the vertices of $P$ on $P_1'$ are $p_i,\ldots,p_k$, and they are anticomplete to $V(P_3)$.
If $i=1$, then $P_1'$, $P_3$ and the edge $b_1b_3$ form a hole on which $v$ has exactly the four neighbors $a,b_1,b_3,p_1$, contrary to \cref{lem:wheel-parity}.
If $i>1$, then $a$ and $b_1$ are the only neighbors of $v$ on $P_1'$, so $P_1',av,P_3$ are the constituent paths of a pyramid with apex $a$ and base vertices $b_1,v,b_3$.
This pyramid and the path $p_1\cdots p_{i-1}$ form a loaded pyramid with corner $v$.
Indeed, $p_{i-1}$ is adjacent to the internal vertex $p_i$ of $P_1'$.
For $j<i-1$, the vertex $p_j$ is anticomplete to $V(P_1')\setminus\{b_1\}$ by the definition of a loaded pyramid corner and since $P$ is induced.
The path $p_1\cdots p_{i-1}$ is anticomplete to $V(P_3)$, and $p_1$ is its only vertex adjacent to $v$.
Since $i-1<k$, this loaded pyramid contradicts the choice of $P$.

Hence, when $y$ is nonadjacent to $b_1$, the vertex $b_1$ has no neighbor on $P$, and the neighbors of $p_k$ on $P_1$ form a clique of internal vertices of $P_1$.
If $y$ is the only such neighbor, then the paths $vaP_1y$, $vb_1P_1y$ and $vp_1\cdots p_ky$ form a theta, contrary to \cref{lem:wheel-parity}.
Thus, $p_k$ is also adjacent to the vertex that follows $y$ on $P_1$, and this vertex is an internal vertex of $P_1$ other than $\ell$.
Therefore, both when $y$ is adjacent to $b_1$ and when it is not, $p_k$ has a neighbor in the interior of $P_1$ other than $\ell$.

We next make an observation on the four neighbors $a,b_3,b_1,p_1$ of $v$, where $b_3b_1$ is the only edge joining a vertex of $\{a,b_3\}$ to a vertex of $\{b_1,p_1\}$.
Let $q\in D$, and let $X,Y\subseteq D\setminus\{q\}$ be disjoint sets such that $X$ is anticomplete to $Y\cup\{b_1,p_1\}$ and $Y$ is anticomplete to $\{a,b_3\}$.
We claim that the following four paths do not all exist: a $qa$-path and a $qb_3$-path with interiors in $X$, and a $qb_1$-path and a $qp_1$-path with interiors in $Y$.
Suppose that they exist.
We choose each of the four paths shortest among the paths with the same ends and the same condition on the interior, and we denote their respective lengths by $d_a,d_3,d_1,d_p$.
We combine each of the first two paths with each of the last two.
The two paths of such a pair share only $q$, and after we remove $q$, the only possible edge joining them is $b_3b_1$.
We close the pair that ends at $b_3$ and $b_1$ with the edge $b_3b_1$, and each of the other three pairs with the two edges from its ends to $v$, which has no neighbor in $D$.
We obtain induced cycles of lengths $d_3+d_1+1$, $d_a+d_1+2$, $d_a+d_p+2$ and $d_3+d_p+2$.
Each of them is a triangle or a hole, so all four lengths are odd, since $G$ is even-hole-free.
The four lengths cannot all be odd, since their sum $2(d_a+d_3+d_1+d_p)+7$ is odd.

To apply this observation, let $T$ be the interior of $P_3$, and let $S=(V(P_1)\setminus\{a,\ell,b_1\})\cup(V(P)\setminus\{p_1\})$.
The sets $S$, $T$ and $\{\ell\}$ are pairwise disjoint subsets of $D$, and $T$ is anticomplete to $S\cup\{\ell,b_1,p_1\}$.
The graph $G[T]$ is connected, and $T$ contains a neighbor of $a$ and a neighbor of $b_3$.
The graph $G[S]$ is connected, since $p_k$ has a neighbor in the interior of $P_1$ other than $\ell$.
The set $S$ contains a neighbor of $b_1$ and a neighbor of $p_1$, and it is anticomplete to $\{a,b_3\}$.
Here, the neighbor of $p_1$ is $p_2$ if $k\ge2$, and a vertex of $P_1$ if $k=1$.
The vertex $\ell$ is adjacent to $a$, has a neighbor in $S$ and is nonadjacent to $b_1$.
If $k\ge2$, then $\ell$ is nonadjacent to $p_1$ by the definition of a loaded pyramid corner.
If $k=1$, then $\ell$ is nonadjacent to $p_1$, since otherwise $a,\ell,p_1,v$ would give an induced four-cycle.

Let $X$ be the vertex set of the component of $G[D\setminus N_G[S\cup\{\ell,b_1,p_1\}]]$ that contains $T$.
Then $X$ is anticomplete to $S\cup\{\ell,b_1,p_1\}$, and every vertex of $D\setminus X$ with a neighbor in $X$ has a neighbor in $S\cup\{\ell,b_1,p_1\}$.
Since $G[D]$ is connected and $\ell\in D\setminus X$, some vertex $q\in D\setminus X$ has a neighbor in $X$.
The vertex $q$ is not in $S\cup\{\ell\}$, and it has a neighbor in $S\cup\{\ell,b_1,p_1\}$.
Since $G[X]$ is connected and $T\subseteq X$, there are a $qa$-path and a $qb_3$-path with interiors in $X$.
We distinguish three cases according to the neighbors of $q$ in $S\cup\{b_1,p_1\}$.

\begin{itemize}
\item \textbf{Case 1: The vertex $q$ has a neighbor in $S$, or is adjacent to both $b_1$ and $p_1$.}
There are a $qb_1$-path and a $qp_1$-path with interiors in $S$, contrary to the observation applied to $q$, $X$ and $S$.

\item \textbf{Case 2: The vertex $q$ has no neighbor in $S$ and is adjacent to exactly one of $b_1,p_1$, say $e$.}
If $q$ is nonadjacent to $\ell$, then the sets $\{v\}$, $S\cup\{\ell\}$ and $X\cup\{q\}$ induce connected subgraphs, are pairwise disjoint and anticomplete, and each contains a neighbor of $a$ and a neighbor of $e$.
Since $a$ and $e$ are nonadjacent, shortest $ae$-paths with interiors in these three sets form a theta, contrary to \cref{lem:wheel-parity}.
If $q$ is adjacent to $\ell$, then $q$ is nonadjacent to $a$, since otherwise $q,e,v,a$ would give an induced four-cycle.
The paths $q\ell a$ and $qeva$ and a shortest $qa$-path with interior in $X$ then form a theta, since $X$ is anticomplete to $\{\ell,e,v\}$ and $\ell$ is adjacent to neither $e$ nor $v$.
This theta again contradicts \cref{lem:wheel-parity}.

\item \textbf{Case 3: The vertex $q$ has no neighbor in $S\cup\{b_1,p_1\}$.}
Then $q$ is adjacent to $\ell$.
The edge $\ell a$ and an $\ell b_3$-path with interior in $X\cup\{q\}$, together with an $\ell b_1$-path and an $\ell p_1$-path with interiors in $S$, contradict the observation applied to $\ell$, $X\cup\{q\}$ and $S$.
\end{itemize}

Each case leads to a contradiction, so $v$ is not a loaded pyramid corner.
Finally, every configuration witnessing a hub in $G[U]$ would witness a hub at the same vertex in $G$, since all its edges and non-edges are preserved.
\end{proof}

By \cref{lem:host}, every vertex of $U$ is covered in the even-hole-free graph $J=G[U\cup N_G(U)\cup\{x\}]$, so \cref{lem:nohub}, applied to $J$, shows that $G[U]=J[U]$ is hub-free.

\subsection{The remaining components have neighborhoods of small independence number}\label{sec:order-proof}

In this subsection, we show that the procedure of \cref{sec:order} orders all vertices of every hub-free even-hole-free graph and keeps the independence number of the neighborhood of each remaining component at most $L$.
We first bound the size of the family of cliques and the number of its members needed to cover a set of bounded independence number.
Using \cref{lem:globalhit}, we then find balanced separators and prove \cref{thm:order}.

The following lemma bounds the size of the constructed family $\mathcal C(J)$ and shows that it contains every maximal clique.
We include the proof because Farber's bound~\cite{Farber} concerns only maximal cliques, whereas $\mathcal C(J)$ may contain other cliques.

\begin{lemma}\label{lem:pool}
If $J$ is a graph on $s$ vertices with no induced four-cycle, then $\mathcal C(J)$ consists of at most $1+s(s+1)/2$ cliques and contains every maximal clique of $J$.
\end{lemma}

\begin{proof}
We first show that every member of $\mathcal C(J)$ is a clique and count the members, and then we use induction to show that, after each vertex is processed, the family contains all maximal cliques of the graph induced by the vertices processed so far.\footnote{
This induction adapts that of Farber~\cite{Farber}.
}
Two nonadjacent vertices of $J$ have a clique as their common neighborhood, since two nonadjacent common neighbors would give an induced four-cycle.
Thus, every set added in rule~\labelcref{step:pool-add} of the construction of $\mathcal C(J)$ is a clique.
Processing the $i$th vertex increases the number of cliques by at most $i$, including the empty set.
Summing over the $s$ vertices gives the desired bound.

The assertion about maximal cliques holds initially.
Let $Q$ be a maximal clique of $J[F\cup\{v\}]$.
If $v\notin Q$, then $Q$ was maximal in $J[F]$ and $v$ is not complete to $Q$.
By the induction hypothesis, $Q$ is present before we process $v$ and remains unchanged.
If $v\in Q$, let $Q'$ be a maximal clique of $J[F]$ containing $Q\setminus\{v\}$.
When $F=\varnothing$, we take $Q'=\varnothing$.
By the induction hypothesis, $Q'$ is in the family.
If $v$ is complete to $Q'$, then $Q'\cup\{v\}=Q$ by maximality.
Otherwise, some $u\in Q'$ is nonadjacent to $v$.
The clique added for $u$ in rule~\labelcref{step:pool-add} contains $Q$, so it also equals $Q$.
\end{proof}

The following lemma bounds the number of members of $\mathcal C(J)$ needed to cover a vertex set in terms of its independence number.

\begin{lemma}\label{lem:cliquecover}
Let $J$ be a graph with no induced four-cycle, and let $t$ be a nonnegative integer.
If $Y\subseteq V(J)$ satisfies $\alpha_J(Y)\le t$, then at most $c(t)$ members of $\mathcal C(J)$ cover $Y$.
\end{lemma}

\begin{proof}
We derive the bound from a coloring theorem of Wagon and from \cref{lem:pool}.
Wagon~\cite{Wagon} showed that if a graph has no induced pair of disjoint edges and no clique of size $t+1$, then its vertex set is the union of at most $\binom{t+1}{2}$ independent sets.
The complement of $J[Y]$ has both properties, since $J$ has no induced four-cycle and $\alpha_J(Y)\le t$.
Its independent sets are cliques of $J$, and $\binom{t+1}{2}=c(t)$, so $Y$ is the union of at most $c(t)$ cliques of $J$.
We extend each nonempty one to a maximal clique of $J$, which belongs to $\mathcal C(J)$ by \cref{lem:pool}.
\end{proof}

The next lemma is the main structural result of this paper, and we prove it in \cref{sec:brambles}.
\begin{lemma}\label{lem:globalhit}
In a hub-free even-hole-free graph $J$, every bramble is hit by the union of at most $K$ members of $\mathcal C(J)$.
\end{lemma}

The next lemma provides the balanced separators that the procedure of \cref{sec:order} needs.

\begin{lemma}\label{lem:balanced}
If $J$ is a hub-free even-hole-free graph and $B\subseteq V(J)$ satisfies $\alpha_J(B)\le 2K+1$, then the search of \cref{sec:order}, applied to $J$ and $B$, takes polynomial time and returns a union $Z$ of at most $K$ members of $\mathcal C(J)$ satisfying \cref{eq:balance}.
In particular, $\alpha_J(Z)\le K$.
\end{lemma}

\begin{proof}
We prove existence using a bramble and test the candidates using only components and independent sets of a fixed size.\footnote{
The idea of using large connected sets as a bramble occurs in Adler~\cite{Adler}.
}
Here, we measure a set by the independence number of its intersection with $B$.
Let $\mathcal B$ be the family of connected sets $Y$ in $J$ for which $\alpha_J(Y\cap B)>K$.
Two such sets cannot be disjoint and anticomplete, since we could then choose $K+1$ independent vertices from each inside $B$ and obtain an independent set of size $2K+2$ in $B$.
Thus, $\mathcal B$ is a bramble.

A set $Z$ hits $\mathcal B$ if and only if it satisfies \cref{eq:balance}.
Indeed, a component violating the bound is itself a member disjoint from $Z$, and every member disjoint from $Z$ lies in a component violating the bound.
By \cref{lem:globalhit}, there is a subfamily of at most $K$ members of $\mathcal C(J)$ whose union satisfies \cref{eq:balance}.

Adding more cliques preserves the hitting property.
Hence, some union of exactly $\min(K,|\mathcal C(J)|)$ distinct members of $\mathcal C(J)$ satisfies \cref{eq:balance}, so the search of \cref{sec:order}, which tests every such union, returns a set $Z$ satisfying \cref{eq:balance}.
By \cref{lem:pool}, there are at most $(|V(J)|+1)^{2K}$ subfamilies to test.
Since $K$ is fixed, the search takes polynomial time.
Finally, an independent set in $Z$ contains at most one vertex of each of the chosen cliques.
\end{proof}

The next theorem gives the bound we need for dynamic programming.

\begin{theorem}\label{thm:order}
If $H$ is a hub-free even-hole-free graph, then the procedure of \cref{sec:order} orders all vertices of $H$ in polynomial time.
Moreover, if $v_1,\ldots,v_s$ is the resulting ordering, then for every $i\in\{0,\ldots,s\}$, every component $C$ of $H-\{v_1,\ldots,v_i\}$ satisfies $\alpha_H(N_H(C))\le L$.
\end{theorem}

\begin{proof}
To show that the procedure orders all vertices of $H$ in polynomial time and that, whenever an initial segment of the ordering is deleted, every remaining component $C$ satisfies $\alpha_H(N_H(C))\le L$, we adapt the construction of tree decompositions from balanced separators, using the independence number to measure separators.\footnote{
Dallard et~al.~\cite{DFGKM} and Choi et~al.~\cite{Choi25} also measure separators by their independence number.
}
We show that $\alpha_H(B)\le2K+1$ whenever we need to choose a new set $T$ in a component $D$ with $B=N_H(D)$.
While we are deleting vertices of $T$, we allow the larger bound $L$.
Initially, $N_H(C)=\varnothing$ for every component $C$ of $H$.

Suppose that $\alpha_H(B)\le 2K+1$ when we start with $D$.
Since $J=H[D\cup B]$ is hub-free and even-hole-free, the search succeeds by \cref{lem:balanced}.
The resulting set $Z$ satisfies \cref{eq:balance} and $\alpha_H(Z)\le K$.

\begin{itemize}
\item \textbf{Case 1: The set $D\cap Z$ is nonempty.}
For each component $D'$ of $H[D\setminus T]$, every neighbor of $D'$ outside $Z$ belongs to $B\setminus Z$ and lies in the component of $J-Z$ containing $D'$.
Such neighbors contribute at most $K$ to the independence number of $N_H(D')$ by \cref{eq:balance}.
The neighbors in $Z$ contribute at most $K$ more.

\item \textbf{Case 2: The set $D\cap Z$ is empty.}
Since every vertex of $B$ has a neighbor in $D$, the set $B\setminus Z$ lies in the same component of $J-Z$ as $D$.
Thus, $\alpha_H(B)\le 2K$.
Deleting the least vertex of $D$ adds at most one vertex to the neighborhood of each resulting component.
\end{itemize}
In both cases, every component $D'$ of $H[D\setminus T]$ satisfies $\alpha_H(N_H(D'))\le 2K+1$.

While a component $C$ obtained from $D$ is still paired with $T$, each deletion can add only the deleted vertex to the neighborhood of a resulting component.
Hence, $N_H(C)$ is contained in $B$ together with the vertices of $T$ already deleted.
Its independence number is at most $2K+1+K=L$.
As soon as $C\cap T=\varnothing$, this containment implies that $C$ is an entire component of $H[D\setminus T]$.
Indeed, $C$ is connected and has no neighbor in $D\setminus(T\cup C)$.
Thus, the smaller bound holds when the next search is needed, even if a different component still meets $T$.

Every member of the list is either a component $C$ of $H$, with $N_H(C)=\varnothing$, or was obtained from the component $D$ of its most recent search and is still paired with the set $T$ chosen there.
At all times, the components in the list partition the remaining vertices and are pairwise anticomplete.
Hence, they are exactly the components of the graph induced by the remaining vertices, and each of them satisfies $\alpha_H(N_H(C))\le L$ by the estimates above.
Since every search succeeds, each iteration appends exactly one vertex, so the procedure orders all vertices of $H$.
There are at most $|V(H)|$ searches, and each takes polynomial time.
\end{proof}

\subsection{The dynamic program is correct}\label{sec:tables-proof}

In this subsection, we show that the dynamic program of \cref{sec:tables} decides whether some maximum independent set of $H$ avoids $A$.
The following lemma shows that the generation procedure produces the right families.

\begin{lemma}\label{lem:projection}
For each vertex $v$ of $H$, the family obtained at $v$ is exactly $\mathcal P_v$.
\end{lemma}

\begin{proof}
We prove the lemma by induction on the distance from a root.
For each root $v$, we have $B_v=\varnothing$.
Suppose that the assertion holds at $v$, and let $u$ be a child of $v$.

If $T\subseteq B_v$ is independent and $P=D_v\cap N_H(T)$, then $T\cup E$ is independent since $E$ avoids $P$.
Every vertex of $T\cup E$ with a neighbor in $D_u$ belongs to $B_u$.
Thus, the independent set $(T\cup E)\cap B_u$ gives precisely $P_u(E)$ in $\mathcal P_u$.

Conversely, let $T'\subseteq B_u$ be independent.
By \cref{eq:children}, $T'\setminus\{v\}$ lies in $B_v$.
By the induction hypothesis, the corresponding set $P$ occurs at $v$.
If $v\in T'$, then $v\notin P$ by the independence of $T'$.
Hence, the choice $E=T'\cap\{v\}$ is always permitted and gives $P_u(E)=D_u\cap N_H(T')$.
\end{proof}

The following recurrence allows us to compute $f_v$ and $\mathcal Q_v$ from the corresponding tables at the children of $v$.
When both choices at $v$ give the same maximum size, it suffices that one of them allows us to avoid $A$.

\begin{lemma}\label{lem:score}
For each $v\in V(H)$ and $P\in\mathcal P_v$, the following hold.
\begin{enumerate}[(a)]
\item We have
\begin{equation}\label{eq:score}
 f_v(P)=\max_E\left(|E|+\sum_{u\in C_v}f_u(P_u(E))\right),
\end{equation}
where $E$ ranges over the subsets of $\{v\}\setminus P$.
\item We have $P\in\mathcal Q_v$ if and only if some choice of $E$ attaining the maximum in \cref{eq:score} satisfies $E\cap A=\varnothing$ and $P_u(E)\in\mathcal Q_u$ for every $u\in C_v$.
\end{enumerate}
\end{lemma}

\begin{proof}
To prove both parts, we fix the intersection $E$ of an independent set with $\{v\}$ and split the rest of the independent set among the subtrees of the children of $v$.
\begin{enumerate}[(a)]
\item By \cref{eq:children,eq:projection}, every independent set of $H[D_v\setminus P]$ with this intersection is the union of $E$ and an independent set in each $H[D_u\setminus P_u(E)]$.
Conversely, the union of $E$ and such sets is always independent, since the sets $D_u$ are pairwise anticomplete and $P_u(E)$ contains every neighbor of $E$ in $D_u$.
By \cref{lem:projection}, each $P_u(E)$ belongs to $\mathcal P_u$.
Thus, for this choice of $E$, the largest possible size is $|E|+\sum_{u\in C_v}f_u(P_u(E))$.
Taking the maximum over $E$ gives \cref{eq:score}.
\item For a choice of $E$ attaining this maximum, we must take a maximum independent set in each $H[D_u\setminus P_u(E)]$.
The union avoids $A$ exactly when $E$ and all the chosen sets avoid $A$.
Since we can make the choices in different components independently, the stated criterion for membership in $\mathcal Q_v$ follows.
\qedhere
\end{enumerate}
\end{proof}

For each root $v$, the set $D_v$ is a component of $H$ and $\mathcal P_v=\{\varnothing\}$.
A maximum independent set of $H$ consists of a maximum independent set in each component.
Consequently,
\begin{equation}\label{eq:result}
 \alpha(H-A)=\alpha(H)
 \quad\text{if and only if}\quad
 \varnothing\in\mathcal Q_v\text{ for every root }v.
\end{equation}
If $U=\varnothing$, both independence numbers are zero and there are no roots.

\subsection{Proof of correctness}\label{sec:correct-proof}

In this subsection, we combine the results of this section to prove that the algorithm is correct.
The next proposition shows that the vertices left at the end form a maximum independent set of the original graph.

\begin{proposition}\label{prop:correct}
For every $n$-vertex even-hole-free graph $G_0$, the following hold.
\begin{enumerate}[(a)]
\item The set $S$ returned by the algorithm of \cref{sec:algorithm} is a maximum independent set of $G_0$.
\item If $n\ge1$, the algorithm makes at most $n-1$ deletions.
\end{enumerate}
\end{proposition}

\begin{proof}
We prove the first part by showing that, at the beginning of each iteration, $\alpha(G_0[S])=\alpha(G_0)$, and the second part by noting that each deletion removes an endpoint of an edge.
\begin{enumerate}[(a)]
\item The equality holds initially.
Suppose that $G=G_0[S]$ has an edge.
Since $G$ is an induced subgraph of $G_0$, it is even-hole-free.
The minimum-cardinality set $U$ is inclusion-minimal, so by \cref{lem:host}, every vertex of $U$ is covered in the even-hole-free graph $J=G[U\cup N_G(U)\cup\{x\}]$.
Applying \cref{lem:nohub} to $J$, we see that the even-hole-free graph $H=J[U]$ is hub-free.
Hence, \cref{thm:order} gives an ordering of all vertices of $H$.

By \cref{lem:projection,lem:score}, the dynamic program of \cref{sec:tables} computes $f_v$ and $\mathcal Q_v$ for every vertex $v$ of $H$, so by \cref{eq:result}, we delete $x$ exactly when $\alpha(H-A)=\alpha(H)$.
Since $H-A=G[U\setminus N_G(r)]$, \cref{lem:safe}\labelcref{lem:safe-x} gives $\alpha(G-x)=\alpha(G)$ in this case.
Otherwise, $\alpha(H-A)<\alpha(H)$, so \cref{lem:safe}\labelcref{lem:safe-r} gives $\alpha(G-r)=\alpha(G)$.
Thus, each deletion preserves the independence number.
Every iteration that continues past \cref{step:pair} deletes one vertex, so the loop terminates with $G_0[S]$ edgeless.
At that point, $S$ is independent and $|S|=\alpha(G_0)$.
If $n=0$, we stop immediately with $S=\varnothing$.
\item Every deletion removes one endpoint of an edge.
For $n\ge1$, the algorithm therefore reaches an edgeless graph after at most $n-1$ deletions.
\qedhere
\end{enumerate}
\end{proof}

\section{Running time}\label{sec:time}

In this section, we bound the running time of the algorithm and prove \cref{thm:main}.
Recall that $n=|V(G_0)|$, where $G_0$ is the input graph.
We bound the time needed to choose the vertices $x$ and $r$, construct the ordering of $H$ and compute the tables in one iteration of the algorithm in \cref{sec:algorithm}.
All the graphs considered in these three steps have at most $n$ vertices.
We assume that we can test whether two vertices are adjacent in one operation, and we list the vertices of each set in the fixed order on $V(G_0)$.
We count each adjacency test, each comparison of two vertices in this order and each addition or comparison of integers between $0$ and $n$ as one operation.
Moving to the next member of a list and reading or writing one vertex or one integer between $0$ and $n$ also count as one operation each.
The constants $K$ and $L$ are given in \cref{eq:constants}.

\subsection{Choosing \texorpdfstring{$x$ and $r$}{x and r}}

In this subsection, we bound the time needed to choose $x$ and $r$.
There are at most $n(n-1)$ ordered pairs of adjacent vertices in the current graph $G$.
For each such pair $(x,r)$, we find the components of $G-N_G[x]$ and take the union of those containing a neighbor of $r$.
A graph search takes $O(n^2)$ time, since we examine at most $n$ possible neighbors of each vertex.
We can check which components meet $N_G(r)$ in the same time.
Thus, we can choose the pair minimizing $(|U(x,r)|,x,r)$ in $O(n^4)$ time.

\subsection{Constructing the ordering}

In this subsection, we bound the time needed to construct the ordering of $H$.
The procedure of \cref{sec:order} makes at most one search before appending each vertex, so we need at most $n$ applications of \cref{lem:balanced}.
In each application, the graph $J$ in which we seek a balanced separator has at most $n$ vertices.
By the proof of \cref{lem:pool}, the family $\mathcal C(J)$ has at most $(n+1)^2$ members at every stage of its construction.
When we process a vertex, we update each current clique and add at most $n$ further sets, including the empty set.
Even if we compare all pairs of sets to remove repetitions, processing one vertex takes $O(n^5)$ time, since comparing two sets takes $O(n)$ time.
Hence, we can construct $\mathcal C(J)$ in $O(n^6)$ time.

By the proof of \cref{lem:balanced}, we examine at most $(n+1)^{2K}$ subfamilies.
For each one, we form its union $Z$ and find the components of $J-Z$ in $O(n^2)$ time.
We record the component containing each vertex of $J-Z$.
We then examine all $(K+1)$-subsets of $B\setminus Z$.
The union $Z$ fails to satisfy \cref{eq:balance} if and only if one of these sets is independent and lies in a single component of $J-Z$.
There are at most $n^{K+1}$ such subsets, and each test takes constant time since $K$ is fixed.
Whenever a union satisfies \cref{eq:balance}, we compare its increasing list of vertices with the least such list found so far.
Each comparison takes $O(n)$ time.

After deleting a vertex of $H$, we can find the new components and their neighborhoods in $O(n^2)$ time.
Thus, we can construct the entire ordering in $O(n^7+n^{K+2}(n+1)^{2K})$ time.

\subsection{Computing the tables}

In this subsection, we bound the time needed to compute the tables, and we prove \cref{thm:main}.
We can construct the forest of \cref{sec:tables} in $O(n^3)$ time by finding the components of $H[D_v\setminus\{v\}]$ for each vertex $v$ and identifying the first vertex of each component in the ordering.

For $v=v_i$, the set $D_v$ is a component of $H-\{v_1,\ldots,v_{i-1}\}$, so \cref{thm:order} gives $\alpha_H(B_v)\le L$.
Thus, every independent set $T\subseteq B_v$ has at most $L$ vertices, and
\begin{equation}\label{eq:key-count}
 |\mathcal P_v|\le \sum_{j=0}^{\min(|V(G)|,L)}\binom{|V(G)|}{j}\le (|V(G)|+1)^L.
\end{equation}
The second inequality follows from the binomial theorem, since $\binom{|V(G)|}{j}\le |V(G)|^j$ for $0\le j\le |V(G)|$.
Since the current graph has at most $n$ vertices, \cref{eq:key-count} gives
\begin{equation}\label{eq:archive}
 \sum_{v\in V(H)}|\mathcal P_v|\le n(n+1)^L.
\end{equation}
The entry for $P$ in the table at $v$ gives $f_v(P)$ and records whether $P\in\mathcal Q_v$.

We count the work along each edge of the forest.
Let $u$ be a child of $v$.
In the generation procedure of \cref{sec:tables}, each $P\in\mathcal P_v$ gives at most two sets $P_u(E)$.
We can form each set in $O(n)$ time by \cref{eq:projection}.
To avoid repetitions, we compare it with the sets already in the table at $u$.
There are at most $(n+1)^L$ such sets, so each search takes $O(n(n+1)^L)$ time.
The same bound applies when we look up $f_u(P_u(E))$ and check whether $P_u(E)\in\mathcal Q_u$ in \cref{lem:score}.

In each of the two passes, generating the families and computing the tables, we make at most $2(n+1)^L$ searches per edge of the forest.
The forest has at most $n$ edges.
All sums in \cref{eq:score} are at most $n$, since the sets $D_u$ for the children of $v$ are pairwise disjoint.
By \cref{eq:archive}, initializing the entries and comparing the available choices at each entry take $O(n^2(n+1)^L)$ time in total.
Hence, we can compute the tables and test \cref{eq:result} in $O(n^2(n+1)^{2L})$ time.

We now restate and prove \cref{thm:main}.
\begin{restated}{thm:main}
\mis{} can be solved in polynomial time on even-hole-free graphs.
More precisely, there is an algorithm that, for every $n$-vertex even-hole-free graph, finds a maximum independent set in time polynomial in $n$.
\end{restated}

\begin{proof}
To prove the theorem, we combine \cref{prop:correct} with the bounds of this section.
By \cref{prop:correct}, the final set $S$ is a maximum independent set of $G_0$.

If $n=0$, the algorithm stops immediately.
For $n\ge1$, there are at most $n-1$ deletions and one final test for the absence of edges.
Since $L=3K+1$ and $K\ge1$, the bounds for all three steps are $O(n^2(n+1)^{2L})$ per iteration.
Therefore, the algorithm runs in $O(n^3(n+1)^{2L})$ time, which is polynomial in the number of vertices of $G_0$.
\end{proof}

\section{Hitting brambles with few cliques}\label{sec:brambles}

In this section, we prove \cref{lem:globalhit}, which states that every bramble in a hub-free even-hole-free graph is hit by the union of at most $K$ cliques from the family of \cref{sec:order}.
The proof consists of the three parts described in \cref{ovstep:order}.
\Cref{sec:routes} proves \cref{lem:routes} on paths from the neighborhood of a vertex to an atom and, along the way, \cref{lem:route-naming}, which chooses an ordering of three pairwise nonadjacent neighbors of a vertex.
We prove the global part in \cref{sec:centres}, where \cref{lem:route-naming} is used, and the local part in \cref{sec:local}, where \cref{lem:routes} is used.
In \cref{sec:combine}, we combine them with the clique covers of \cref{lem:cliquecover}.

\subsection{Anticomplete paths to an atom}\label{sec:routes}

In this subsection, we show that, in a hub-free even-hole-free graph, no three disjoint, pairwise anticomplete paths lead from the neighborhood of a vertex to an induced atom outside its closed neighborhood.
Given three such paths, we first order their first vertices so that no induced path joining the first two with interior in the component containing the atom contains a neighbor of the third.
We then study how paths from neighbors of the third vertex attach to these induced paths.
We use these paths to find a clique whose deletion would disconnect the atom.
The ordering is chosen in \cref{sec:route-naming}, where \cref{lem:route-naming} states its properties.
Its proof uses the elementary changes of \cref{sec:route-changes} and the arms of \cref{sec:route-missed,sec:route-persistence}, and it is completed at the end of \cref{sec:route-persistence}.
\Cref{sec:route-cut} constructs the clique, and \cref{sec:route-proof} completes the proof of \cref{lem:routes}.

\begin{lemma}\label{lem:routes}
If $G$ is a hub-free even-hole-free graph, $a\in V(G)$, and $A$ is an induced subgraph of $G-N_G[a]$ that is an atom, then $G$ has no three pairwise disjoint, pairwise anticomplete $N_G(a)$--$V(A)$ paths.
\end{lemma}

The first vertices of three such paths would be pairwise nonadjacent.
Such a path does not contain $a$, since $a$ would have two neighbors on it, whereas only the first vertex of the path lies in $N_G(a)$.
All vertices after the first vertices would therefore lie in the component of $G-N_G[a]$ containing $A$.
We first study the subgraph induced by this component, $a$, and the three first vertices.
We will use the same rule for ordering three neighbors in \cref{sec:centres}.

\subsubsection{Choosing one of three neighbors}\label{sec:route-naming}

In this subsection, we define arms, use a pyramid with apex $a$ to find an arm, and choose an ordering of three neighbors of $a$.
Let $H$ be a hub-free even-hole-free graph in which $a$ has exactly three neighbors, all pairwise nonadjacent.
Suppose that $H-N_H[a]$ is connected and that each neighbor of $a$ has a neighbor in it.
For each ordering $x,y,z$ of $N_H(a)$, let $W=H-\{a,z\}$.
Since $x$ and $y$ both have neighbors in $H-N_H[a]$, the graph $W$ is connected.

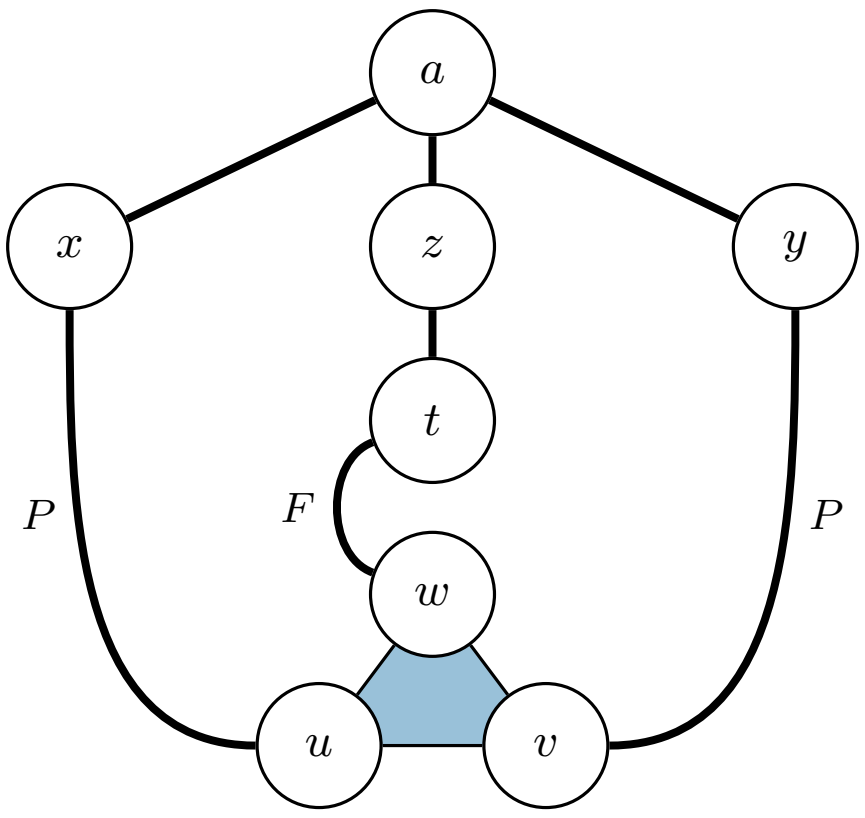
\begin{figure}[tb]
\centering
\begin{adjustbox}{max width=\textwidth}
\begin{tikzpicture}[line width=.6pt,font=\small,
  vertex/.style={circle,draw=black,fill=white,inner sep=0pt,
  minimum size=8.2mm,font=\small},
  hl/.style={line width=1.5pt}]
  \fill[MidnightBlue!30] (0,1) -- (-.75,0) -- (.75,0) -- cycle;
  \node[vertex] (a) at (0,4.45) {$a$};
  \node[vertex] (x) at (-2.4,3.3) {$x$};
  \node[vertex] (z) at (0,3.3) {$z$};
  \node[vertex] (y) at (2.4,3.3) {$y$};
  \node[vertex] (t) at (0,2.15) {$t$};
  \node[vertex] (w) at (0,1) {$w$};
  \node[vertex] (u) at (-.75,0) {$u$};
  \node[vertex] (v) at (.75,0) {$v$};
  \draw[hl] (a) -- (z) -- (t);
  \draw[hl] (t) to[bend right=70] node[left,font=\footnotesize] {$F$} (w);
  \draw[hl] (a) -- (x);
  \draw[hl] (x) to[out=-90,in=180] node[left,pos=.35,font=\footnotesize] {$P$} (u);
  \draw[hl] (a) -- (y);
  \draw[hl] (y) to[out=-90,in=0] node[right,pos=.35,font=\footnotesize] {$P$} (v);
  \draw (u) -- (v) -- (w) -- (u);
\end{tikzpicture}
\end{adjustbox}
\caption{A $z$-arm $F$ from $t$ to $w$ that attaches to an $xy$-path $P$ at the edge $uv$.
The thick paths are the constituent paths of the pyramid with apex $a$ and shaded base $wuv$.
Curves represent induced paths, possibly of length zero, with internal vertices suppressed.}\label{fig:arms}
\end{figure}

Let $P$ be an $xy$-path in $W$.
Suppose that $z$ has no neighbor on $P$, and let $uv$ be an edge of $P$, with $u$ closer to $x$.
A \emph{$z$-arm} at $uv$ is a nonempty path $F$ in $W-V(P)$ with first vertex $t$ and last vertex $w$ such that $N_H(z)\cap V(F)=\{t\}$ and the only edges joining $F$ to $P$ are $wu$ and $wv$.
We say that $F$ \emph{attaches} to $P$ at $uv$.
The path $F$ may consist of a single vertex, in which case $t=w$.
When $z$ is clear from the context, we simply call $F$ an \emph{arm}.
The triangle on $w,u,v$ is the base of a pyramid with apex $a$.
One constituent path starts with $az$ and continues along $zt$ and $F$ to $w$.
The other two start with $ax$ and $ay$ and follow $xPu$ and $yPv$, respectively.
Since $x$ and $y$ are nonadjacent, at most one of these constituent paths has length one.
Thus, $F$ is the part of the constituent path through $z$ that follows $z$.
We give it a name because we follow it while the path $P$ changes.
\Cref{fig:arms} illustrates an arm and the pyramid it forms.

We need one ordering of $N_H(a)$ that works for every $xy$-path in $W$.
The key point is that the entire path forming a $z$-arm stays the same even if the edge at which it attaches changes.

\begin{lemma}\label{lem:route-naming}
If $H$ is a hub-free even-hole-free graph, $a$ is a vertex of $H$ with exactly three neighbors, these neighbors are pairwise nonadjacent, and $H-N_H[a]$ is connected and contains a neighbor of each vertex in $N_H(a)$, then there is an ordering $x,y,z$ of $N_H(a)$ with the following properties for $W=H-\{a,z\}$.
\begin{enumerate}[(a)]
\item No $xy$-path in $W$ contains a neighbor of $z$.
\item\label[part]{lem:route-naming-b} If a path $F$ is a $z$-arm on some $xy$-path in $W$, then $F$, with the same vertices in the same order, is a $z$-arm on every $xy$-path in $W$.
\item\label[part]{lem:route-naming-c} For every $xy$-path $P$ in $W$, there is no nonempty path $E$ in $W-V(P)$ such that the first vertex of $E$ is its only vertex adjacent to $z$ and the only edge joining $E$ to $P$ joins its last vertex to an end of $P$.
\end{enumerate}
\end{lemma}

We use the restrictions on holes from \cref{lem:wheel-parity} throughout the proof.
In particular, if a vertex outside a hole has exactly two neighbors on the hole, then they are consecutive.
Since $H$ has no proper wheel, a vertex with at least three neighbors on a hole has exactly three, including two consecutive ones.
For every $xy$-path $P$ in $W$, let $C(P)$ denote the hole induced by $V(P)\cup\{a\}$.
Since $H$ is even-hole-free, $P$ has odd length.
If $z$ has a neighbor on $P$, then its neighbors on $P$ are precisely two consecutive internal vertices of $P$.
Indeed, $z$ is adjacent to $a$ and nonadjacent to both neighbors of $a$ on $C(P)$.
If $z$ had just one neighbor on $P$, then its two neighbors on $C(P)$ would be nonadjacent.
Hence, whenever $z$ has a neighbor on $P$, it has exactly three neighbors on $C(P)$, and the consecutive pair must lie on $P$.

To find a pyramid with apex $a$, we use the connector lemma of Abrishami et~al.~\cite{ISTD2,Connector}, as restated by Chudnovsky et~al.~\cite{Chudnovsky2025treeIV}, in the case where the three given vertices are pairwise nonadjacent.

\begin{lemma}[{\cite{ISTD2,Connector}}]\label{lem:connector}
Let $x_1,x_2,x_3$ be pairwise nonadjacent vertices of a graph $G$, and let $M$ be an inclusion-minimal connected vertex set of $G-\{x_1,x_2,x_3\}$ containing a neighbor of each of $x_1,x_2,x_3$.
Then one of the following holds.
\begin{enumerate}[(a)]
\item\label[part]{lem:connector-a} For some ordering $i,j,k$ of $1,2,3$, there is an $x_ix_j$-path with interior $M$, and either $x_k$ has two nonadjacent neighbors in $M$ or $x_k$ has exactly two neighbors in $M$ and they are adjacent.
\item\label[part]{lem:connector-b} There are a vertex $c\in M$ and paths $P_1,P_2,P_3$, where $P_i$ is a $cx_i$-path, such that $M=(V(P_1)\cup V(P_2)\cup V(P_3))\setminus\{x_1,x_2,x_3\}$ and the sets $V(P_1)\setminus\{c\}$, $V(P_2)\setminus\{c\}$ and $V(P_3)\setminus\{c\}$ are pairwise disjoint and anticomplete.
\item\label[part]{lem:connector-c} There are a triangle $c_1c_2c_3$ in $G[M]$ and pairwise disjoint paths $P_1,P_2,P_3$, where $P_i$ is a $c_ix_i$-path, such that $M=(V(P_1)\cup V(P_2)\cup V(P_3))\setminus\{x_1,x_2,x_3\}$ and the only edges joining distinct paths are $c_1c_2$, $c_1c_3$ and $c_2c_3$.
\end{enumerate}
\end{lemma}

The next lemma shows that, for some ordering of $N_H(a)$, a $z$-arm exists on at least one $xy$-path.

\begin{lemma}\label{lem:route-pyramid}
Under the hypotheses of \cref{lem:route-naming}, there is a pyramid with apex $a$ whose three constituent paths start with the three edges at $a$.
For each long constituent path, let $z$ be its first vertex after $a$, let $x,y$ be the other two neighbors of $a$, and let $W=H-\{a,z\}$.
For this choice of $x,y,z$ and $W$, there is an $xy$-path in $W$ that contains no neighbor of $z$ and on which the part of the chosen constituent path strictly after $z$ is a $z$-arm.
\end{lemma}

\begin{proof}
We obtain the pyramid by applying \cref{lem:connector} in $H-a$ to the three neighbors $x_1,x_2,x_3$ of $a$.\footnote{
This argument follows that of Chudnovsky et~al.~\cite{Chudnovsky2025treeIV} for three neighbors that are not hubs.
}
We include the argument to describe the constituent paths used in the second assertion.
The absence of proper wheels forces the first outcome to give a pyramid, while the second outcome would give a theta.
In the third outcome, the pyramid is obtained directly.
For each long constituent path, its portion after the first neighbor of $a$ is an arm on the path formed from the other two constituent paths and their base edge.

Since $H-N_H[a]$ is connected and contains a neighbor of each $x_i$, there is an inclusion-minimal connected vertex set $M$ of $H-N_H[a]$ containing a neighbor of each of $x_1,x_2,x_3$.
Since $H-N_H[a]$ is the graph obtained from $H-a$ by deleting $x_1,x_2,x_3$, the set $M$ satisfies the hypothesis of \cref{lem:connector} in $H-a$.
The vertex $a$ has no neighbor in $M$.

\begin{itemize}
\item \textbf{Case 1: Outcome~\labelcref{lem:connector-a} of \cref{lem:connector} holds.}
The $x_ix_j$-path with interior $M$ forms a hole with $a$.
The neighbors of $x_k$ on this hole are $a$ and the neighbors of $x_k$ in $M$.
If $x_k$ had two nonadjacent neighbors in $M$, then these two neighbors and $a$ would be pairwise nonadjacent, and $x_k$ would be the center of a proper wheel.
Hence, $x_k$ has exactly two neighbors in $M$, and they are adjacent.
Together with $x_k$, they form the base of a pyramid with apex $a$.
Its constituent paths are the edge $ax_k$ and the two paths from $a$ through $x_i$ and $x_j$ along the hole to the respective base vertices.

\item \textbf{Case 2: Outcome~\labelcref{lem:connector-b} of \cref{lem:connector} holds.}
For each $i$, the path $P_i$ followed by the edge $x_ia$ joins $c$ to $a$ and has length at least two.
The interiors $V(P_i)\setminus\{c\}$ of these three paths are pairwise disjoint and anticomplete.
Thus, the paths form a theta, contrary to \cref{lem:wheel-parity}.

\item \textbf{Case 3: Outcome~\labelcref{lem:connector-c} of \cref{lem:connector} holds.}
For each $i$, the path from $a$ through $x_i$ and along $P_i$ to $c_i$ has length at least two, since $x_i\notin M$.
These three paths are the constituent paths of a pyramid with apex $a$ and base $c_1c_2c_3$.
\end{itemize}

For each long constituent path, let $az$ be its first edge and let $ax$ and $ay$ be the first edges of the other constituent paths.
After we delete $a$, the other two constituent paths together with the edge joining their base vertices form an $xy$-path in $W=H-\{a,z\}$ containing no neighbor of $z$.
The part of the chosen constituent path strictly after $z$ is a $z$-arm at this base edge.
\end{proof}

We now choose the ordering for \cref{lem:route-naming}.
If some ordering gives an $xy$-path in $W$ that contains no neighbor of $z$ and has $z$-arms at two distinct edges, then we choose such an ordering.
Otherwise, we choose an ordering given by a long constituent path in \cref{lem:route-pyramid}.
In the latter case, for every ordering of $N_H(a)$, at most one edge of each $xy$-path containing no neighbor of $z$ has a $z$-arm.
We will use this fact when we interchange two neighbors of $a$.

\subsubsection{Changing one segment of a path}\label{sec:route-changes}

For every ordering of $N_H(a)$, we can pass from one $xy$-path in $W$ to another by changing one segment at a time.
To follow an arm through such a change, we need to know which edges join the old segment to the new one.

\begin{figure}[tb]
\centering
\begin{adjustbox}{max width=\textwidth}
\begin{tikzpicture}[line width=.6pt,font=\small,
  vertex/.style={circle,draw=black,fill=white,inner sep=0pt,
  minimum size=8.2mm,font=\small},
  hl/.style={line width=1.5pt},
  hlb/.style={line width=1.5pt,draw=MidnightBlue!60},
  pl/.style={font=\footnotesize}]
  \begin{scope}[yshift=6cm]
    \node[vertex] (x) at (0,1) {$x$};
    \node[vertex] (p0) at (1.7,1) {$p_0$};
    \node[vertex] (p1) at (2.9,1) {$p_1$};
    \node[vertex] (ph1) at (5.2,1) {$p_{h-1}$};
    \node[vertex] (ph) at (6.4,1) {$p_h$};
    \node[vertex] (y) at (8.1,1) {$y$};
    \node[vertex] (v1) at (2.55,-.1) {$v_1$};
    \node[vertex] (vm) at (5.55,-.1) {$v_m$};
    \draw (x) to[bend left=18] (p0);
    \draw (p0) -- (p1);
    \draw (p1) to[bend left=18] (ph1);
    \draw (ph1) -- (ph);
    \draw (ph) to[bend left=18] (y);
    \draw (p0) -- (v1);
    \draw (v1) to[bend right=18] (vm);
    \draw (vm) -- (ph);
    \draw[dashed] (p1) -- (v1);
    \node[anchor=north] at (4.05,-.7) {(a)};
  \end{scope}
  \begin{scope}
    \node[vertex] (a) at (4.175,4.2) {$a$};
    \node[vertex] (z) at (4.175,3.1) {$z$};
    \node[vertex] (w) at (4.175,2) {$w$};
    \node[vertex] (x) at (0,1) {$x$};
    \node[vertex] (p0) at (1.3,1) {$p_0$};
    \node[vertex] (p1) at (2.45,1) {$p_1$};
    \node[vertex] (pi) at (3.6,1) {$p_i$};
    \node[vertex] (pi1) at (4.75,1) {$p_{i+1}$};
    \node[vertex] (ph1) at (6.45,1) {$p_{h-1}$};
    \node[vertex,label={[font=\small]right:$p_h$}] (y) at (7.7,1) {$y$};
    \node[vertex] (v1) at (2.1,-.1) {$v_1$};
    \node[vertex] (vm) at (6.75,-.1) {$v_m$};
    \draw (a) -- (x);
    \draw (a) -- (y);
    \draw (a) -- (z);
    \draw[hl] (z) to[bend left=40] node[pl,right] {$zSw$} (w);
    \draw (w) -- (pi1);
    \draw[hl] (w) -- (pi);
    \draw[hl] (x) to[bend left=18] (p0);
    \draw[hl] (p0) -- (p1);
    \draw[hl] (p1) to[bend left=18] (pi);
    \draw (pi) -- (pi1);
    \draw[hlb] (pi1) to[bend left=18] (ph1);
    \draw (ph1) -- (y);
    \draw (p0) -- (v1);
    \draw[hlb] (v1) to[bend right=12] (vm);
    \draw (vm) -- (y);
    \draw[dashed] (p1) -- (v1);
    \node[anchor=north] at (3.85,-.7) {(b)};
  \end{scope}
\end{tikzpicture}
\end{adjustbox}
\caption{An elementary change and the configuration in the proof of \cref{lem:route-lost}, where curves represent induced paths, possibly of length zero, with internal vertices suppressed.
(a) The dashed edge is the extra edge $p_1v_1$.
(b) The configuration after proving $p_h=y$, where the black thick path is the $xz$-path $xPp_iwSz$ and the lighter thick paths are the $y$-arms $v_m\cdots v_1$ at $p_0p_1$ and $p_{h-1}\cdots p_{i+1}$ at $p_iw$.}\label{fig:elementary-change}
\end{figure}
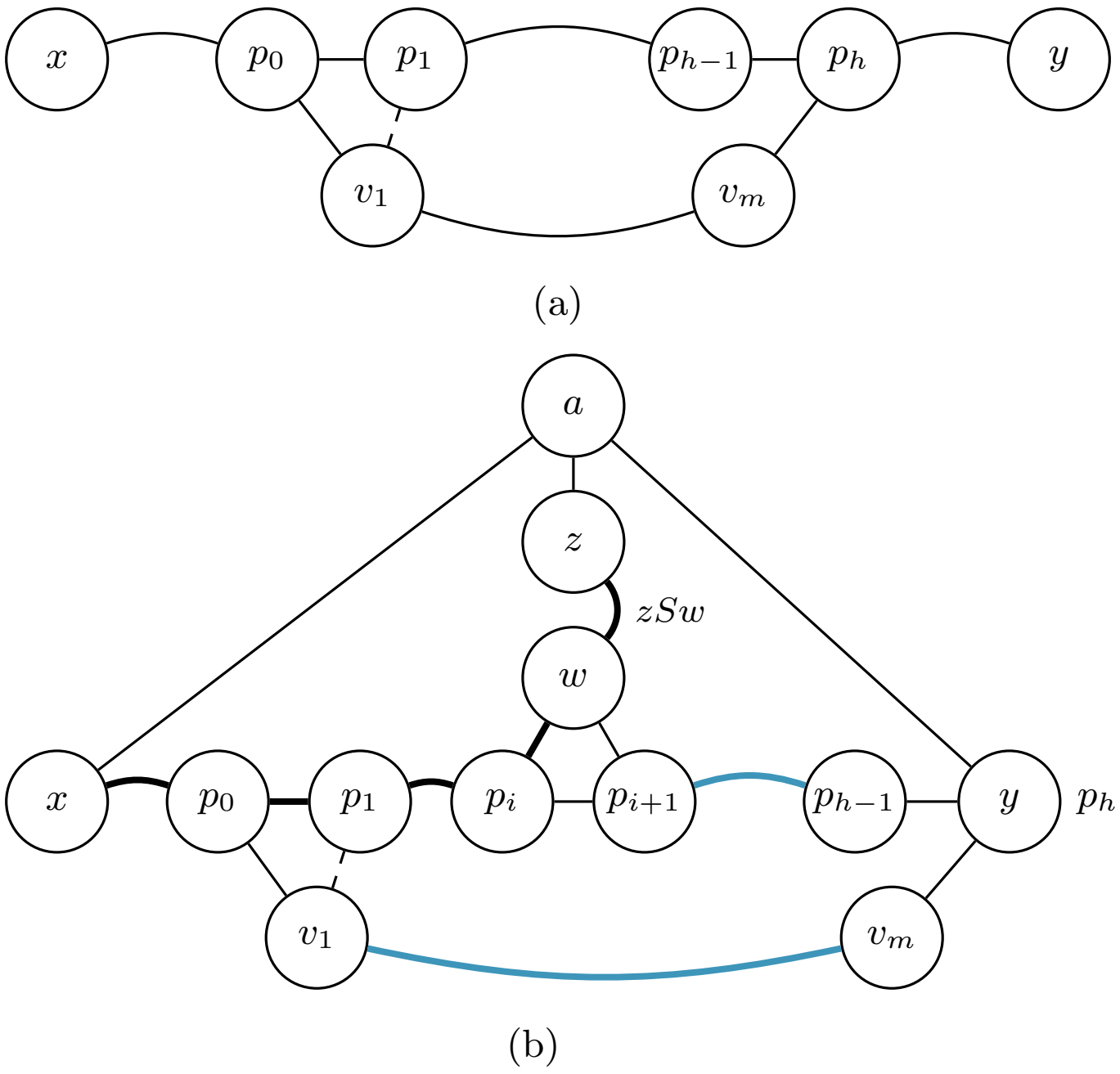

An \emph{elementary change} from $P$ to $P'$ replaces a segment $p_0p_1\cdots p_h$ with $h\ge 2$ by a segment $p_0v_1\cdots v_m p_h$ with $m\ge 1$, where the vertices $v_1,\dots,v_m$ do not lie on $P$.
Let $V'=\{v_1,\dots,v_m\}$.
We require that $H[V(P)\cup V(P')]$ have exactly one edge in addition to the edges of the two paths.
We also require that, after we reverse both paths if necessary, the extra edge be $p_1v_1$.
Interchanging $x$ and $y$ within this change if necessary, which leaves $W$ unchanged, we may assume that $p_0$ precedes $p_h$ along $P$ from $x$.
The reverse change is also elementary.
We give these changes a name because we follow arms through them in the rest of this subsection.
\Cref{fig:elementary-change}\,(a) illustrates an elementary change.

\begin{lemma}\label{lem:route-changes}
Under the hypotheses of \cref{lem:route-naming}, for every ordering $x,y,z$ of $N_H(a)$ and every two $xy$-paths in $W$, we can pass from one to the other by a sequence of elementary changes.
\end{lemma}

\begin{proof}
We prove the lemma by contradiction, using a pair of paths of different colors with as few vertices as possible.
Suppose that some $xy$-path cannot be reached from a fixed one by elementary changes.
We color the reachable paths red and all other paths blue.
Among pairs of paths of different colors, let $P,Q$ minimize $|V(P)\cup V(Q)|$.
We show that $P$ and $Q$ differ by a single elementary change.

Each path has a vertex outside the other, since an induced path contains just one path joining its ends.
For each $u\in V(P)\setminus V(Q)$ and $v\in V(Q)\setminus V(P)$, deleting $u$ and $v$ separates $x$ from $y$ in $H[V(P)\cup V(Q)]$.
Otherwise, we could pair a shortest surviving $xy$-path with whichever of $P$ and $Q$ has the opposite color.
Their union would omit at least one of $u$ and $v$, contrary to minimality.
In particular, for a common vertex $c$, we cannot have $u$ before $c$ on $P$ and $v$ after $c$ on $Q$.
Indeed, the walk $xQcPy$ would avoid both $u$ and $v$.
Interchanging $P$ and $Q$ excludes the opposite order.

Thus, for each common vertex $c$, all vertices belonging to only one path lie on the same side of $c$ along their respective paths.
Indeed, the position of one such vertex on $P$ determines the side of $c$ for all such vertices on $Q$, and conversely.
It follows that $P$ and $Q$ have a common initial segment and a common final segment, and the two intervening segments have disjoint interiors.
The orders on the common initial segment agree because it induces a path starting at $x$, and the same holds for the final segment ending at $y$.
Let the intervening segments be $c\,u_1\cdots u_k\,d$ and $c\,v_1\cdots v_m\,d$, where $k,m\ge 1$.
Since $P$ and $Q$ both have odd length, $k$ and $m$ have the same parity.
Some edge joins the two interiors, since otherwise the two segments would form an even hole.

\begin{itemize}
\item \textbf{Case 1: Both interiors have at least two vertices.}
An edge $u_i v_j$ with $i<k$ and $j>1$ would give an $xy$-walk avoiding $u_k,v_1$ by passing from $P$ to $Q$ at that edge.
Passing from $Q$ to $P$ in the same way excludes an edge with $i>1$ and $j<m$, since the resulting walk would avoid $v_m$ and $u_1$.
Only $u_1v_1$ and $u_kv_m$ remain possible.
If both edges were present, then the two interiors would induce a hole of even length $k+m$.

\item \textbf{Case 2: One interior has only one vertex, say $k=1$.}
The vertex $u_1$ is adjacent to $c$ and $d$ on $C(Q)$ and has a neighbor among $v_1,\dots,v_m$.
It has exactly three neighbors on $C(Q)$, including a consecutive pair.
Since $c,d$ are nonadjacent, the third neighbor is $v_1$ or $v_m$.
\end{itemize}

In both cases, exactly one edge joins the two interiors.
It joins either the two neighbors of $c$ or the two neighbors of $d$ on the respective segments.
Since both paths are induced, there are no extra edges incident with a common vertex.
Thus, one elementary change joins the two paths of different colors, a contradiction.
\end{proof}

We need two more consequences of the restrictions on holes.
The first separates arms that attach at distinct edges.
The second describes what happens when an elementary change removes both ends of the edge at which an arm attaches.

\begin{lemma}\label{lem:route-separated}
Let $C$ be a hole of an even-hole-free graph and let $F_1,F_2$ be connected vertex sets disjoint from $V(C)$.
For each $i\in\{1,2\}$, suppose that a vertex $w_i\in F_i$ is adjacent to both ends of an edge $e_i$ of $C$ and that no other edge joins $F_i$ to $C$.
If $e_1\ne e_2$, then $F_1$ and $F_2$ are disjoint and anticomplete, and no connected vertex set disjoint from and anticomplete to $V(C)$ can touch both $F_1$ and $F_2$.
\end{lemma}

\begin{proof}
We show that either violation would give a near-prism.
If $F_1$ and $F_2$ touch, then $F_1\cup F_2$ contains a path joining $w_1$ to $w_2$.
If a connected set disjoint from and anticomplete to $V(C)$ touches both, then the union of this set with $F_1\cup F_2$ contains such a path.
The vertices $w_1$ and $w_2$ are distinct because their neighbors on $C$ differ.
A shortest such path is induced, and its interior is anticomplete to $V(C)$.
Together with the two paths left after deleting $e_1$ and $e_2$ from $C$, it gives the three constituent paths of a near-prism whose triangles contain $e_1$ and $e_2$.
There are no further edges.
If $e_1$ and $e_2$ share a vertex, then one constituent path consists of just that vertex.
The resulting near-prism contradicts \cref{lem:wheel-parity}.
\end{proof}

Suppose that a path starting at $z$ has no neighbor on the new path and that its only neighbors on the old path are the two ends of an edge strictly inside the replaced segment.
We will interchange $y$ and $z$ to find two arms that attach at distinct edges.
The orientation and indices are those in the definition of an elementary change, so the extra edge is $p_1v_1$.

\begin{lemma}\label{lem:route-lost}
Under the hypotheses of \cref{lem:route-naming}, let $P,P'$ be $xy$-paths in $W$ related by an elementary change.
If a path $S$ from $a$ through $z$ to $w$, possibly $S=az$ with $w=z$, is disjoint from both paths and its only edges to their union are $ax$, $ay$, $wp_i$ and $wp_{i+1}$, where $1\le i<h-1$, then $p_h=y$, and some $xz$-path in $H-\{a,y\}$ contains no neighbor of $y$ and has $y$-arms at two distinct edges.
\end{lemma}

\begin{proof}
We prove the first conclusion by contradiction, using a theta, and the second by constructing the required $xz$-path shown in \cref{fig:elementary-change}\,(b).
If $p_h\ne y$, then two paths from $p_h$ to $a$ follow $P'$ in opposite directions and end with $xa$ and $ya$, respectively.
A third path follows $P$ backwards to $p_{i+1}$ and then goes through $w$ along $S$ to $a$.
All three paths have length at least two.
The part of $P$ used by the third path omits $p_1$ and hence does not contain the extra edge $p_1v_1$.
It also omits $p_i$, the other neighbor of $w$ on $P$.
Thus, the three paths form a theta, so $p_h=y$.

We now follow $P$ from $x$ to $p_i$ and then go through $w$ along $S$ to $z$.
This $xz$-path is induced and omits $p_{h-1}$, so it contains no neighbor of $y$.
The path $v_m\cdots v_1$ is a $y$-arm at $p_0p_1$ because $v_1$ is adjacent to both $p_0$ and $p_1$.
The path $p_{h-1}\cdots p_{i+1}$ is a $y$-arm at $p_iw$.
No other edges join these paths to the $xz$-path, since the edges of $S$ to the two paths are prescribed and the change has a single extra edge.
The two edges are distinct even if $i=1$, and either arm may consist of a single vertex.
\end{proof}

\subsubsection{Paths with no neighbor of \texorpdfstring{$z$}{z}}\label{sec:route-missed}

If two $z$-arms attach at distinct edges of the same $xy$-path, then we can find disjoint anticomplete paths from $x$ and $y$ to neighbors of $z$.
We will use these paths to show that no $xy$-path in $W$ contains a neighbor of $z$.
We first show how to replace one of the two neighbors of $z$ on a path that contains neighbors of $z$.
For an $xy$-path $P$ in $W$ containing a neighbor of $z$, let $p,q$ be the neighbors of $z$ on $P$ in order from $x$, and let $X=V(xPp)\setminus\{p\}$ and $Y=V(qPy)\setminus\{q\}$.

\begin{lemma}\label{lem:route-switch}
Under the hypotheses of \cref{lem:route-naming}, let $P$ be an $xy$-path in $W$ containing a neighbor of $z$, and let $p,q,X,Y$ be as above.
If $t\in V(W)\setminus\{p,q\}$ is adjacent to $z$ and can reach $X\cup Y$ in $W$ by a path on which $t$ is the only neighbor of $z$, then $t$ is adjacent to at least one of $p,q$, and some $xy$-path in $W$ contains exactly two neighbors of $z$, namely $t$ and one of $p,q$.
\end{lemma}

\begin{proof}
We prove the forced adjacency and construct the replacement path by following a shortest attachment from $t$ toward one of the two long constituent paths of the pyramid with short constituent path $az$ and base $z,p,q$.
The absence of thetas restricts the attachment to one side.
Avoiding a loaded pyramid corner then forces an edge from $t$ to the opposite base vertex, and this edge gives the new $xy$-path.

The two long constituent paths go from $a$ through $x$ to $p$ and through $y$ to $q$.
These paths form a pyramid with $az$ because $p$ and $q$ are consecutive internal vertices of $P$ and no other vertex of $P$ is adjacent to $z$.

Let $F$ be a shortest path in $W$ from $t$ to a vertex $f$ with a neighbor in $X\cup Y$ such that no vertex after $t$ is adjacent to $z$.
Such a path exists by hypothesis and may consist of $t$ alone.
Since both $p$ and $q$ are adjacent to $z$, the path $F$ does not contain them.
It is also disjoint from $X\cup Y$, since the predecessor of the first vertex in $X\cup Y$ would already have a neighbor in this set.
Only $f$ has a neighbor in $X\cup Y$.
If $f$ has neighbors in both $X$ and $Y$, then we obtain a theta with ends $f$ and $a$.
One path follows $F$ back to $t$ and uses the edges $tz$ and $za$.
The other two go along $P$ to $x$ and $y$, starting at the neighbors of $f$ closest to $x$ and $y$, respectively, and then end at $a$.
The two portions of $P$ are anticomplete, and our choices exclude all other edges among the three paths.

By symmetry, we may assume that $f$ has a neighbor in $X$ and none in $Y$.
No vertex of $F-t$ is adjacent to $q$.
Indeed, such an edge would give a path from $q$ to $a$ through $f$ and $x$ with interior in $V(F-t)\cup X$.
A shortest such path, the path $qza$, and the path from $q$ along $P$ to $y$ and then to $a$ would form a theta.
The interiors are pairwise anticomplete, since $V(F)\cup X$ is anticomplete to $Y$ and $z$ has no neighbor in $V(F-t)\cup X\cup Y$.

If $t$ were also nonadjacent to $q$, then $z$ would be a loaded pyramid corner of the pyramid.
Indeed, $V(F)$ would be anticomplete to the whole constituent path through $y$.
Only $t$ is adjacent to $z$, and only $f$ has a neighbor in the interior $X$ of the constituent path to $p$.
Edges from $F$ to $p$ are unrestricted.
Thus, $tq$ is an edge.
From $x$, we follow $P$ to the first neighbor of $f$ in $X$, go through $f$ along $F$ to $t$, and finish through $q$ along $P$ to $y$.
By the exclusions just proved, this path is induced and its only neighbors of $z$ are $t$ and $q$.
\end{proof}

We can now use two anticomplete paths to rule out every $xy$-path containing a neighbor of $z$.

\begin{lemma}\label{lem:route-pair}
Under the hypotheses of \cref{lem:route-naming}, the following hold.
\begin{enumerate}[(a)]
\item If disjoint anticomplete paths $R_1,R_2$ in $W$ lead from $x,y$, respectively, to neighbors of $z$, then no $xy$-path in $W$ contains a neighbor of $z$.
\item Such paths $R_1,R_2$ exist whenever an $xy$-path containing no neighbor of $z$ has $z$-arms at two distinct edges.
\end{enumerate}
\end{lemma}

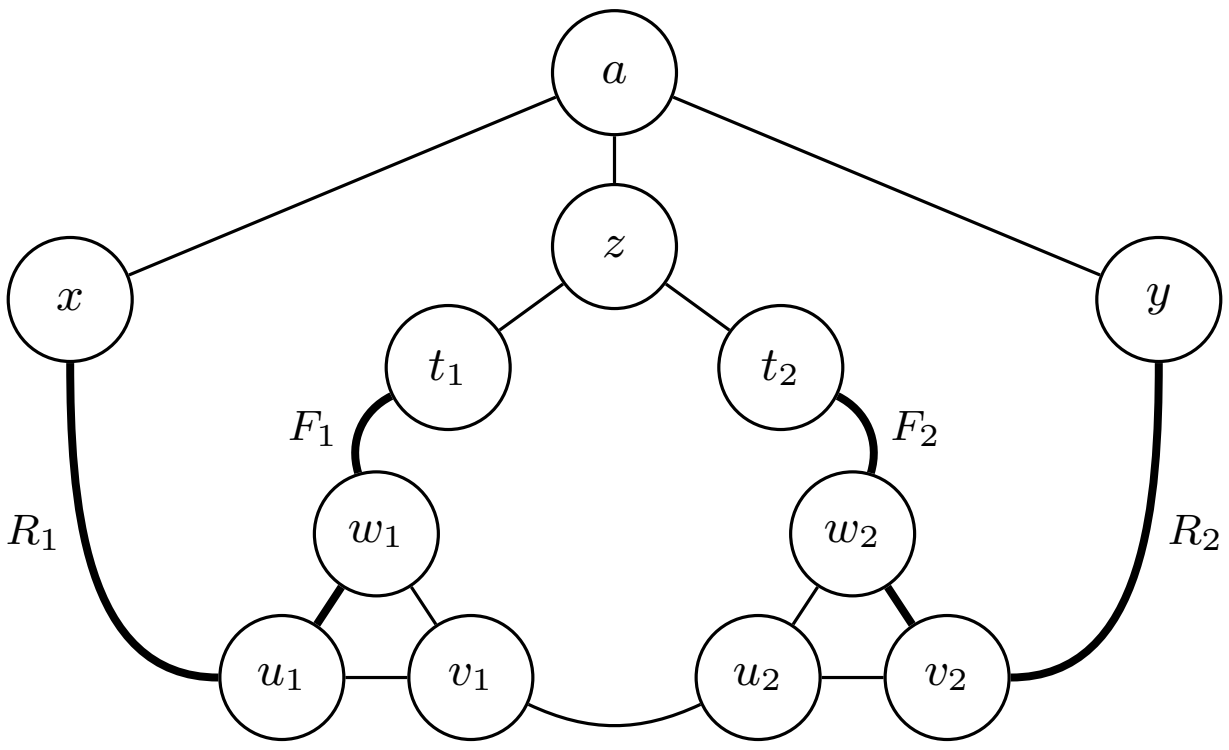
\begin{figure}[tb]
\centering
\begin{adjustbox}{max width=\textwidth}
\begin{tikzpicture}[line width=.6pt,font=\small,
  vertex/.style={circle,draw=black,fill=white,inner sep=0pt,
  minimum size=8.2mm,font=\small},
  hl/.style={line width=1.5pt},
  pl/.style={font=\footnotesize}]
  \node[vertex] (a) at (0,4) {$a$};
  \node[vertex] (x) at (-3.6,2.5) {$x$};
  \node[vertex] (z) at (0,2.85) {$z$};
  \node[vertex] (y) at (3.6,2.5) {$y$};
  \node[vertex] (t1) at (-1.1,2.05) {$t_1$};
  \node[vertex] (t2) at (1.1,2.05) {$t_2$};
  \node[vertex] (w1) at (-1.575,.95) {$w_1$};
  \node[vertex] (w2) at (1.575,.95) {$w_2$};
  \node[vertex] (u1) at (-2.2,0) {$u_1$};
  \node[vertex] (v1) at (-.95,0) {$v_1$};
  \node[vertex] (u2) at (.95,0) {$u_2$};
  \node[vertex] (v2) at (2.2,0) {$v_2$};
  \draw (a) -- (x);
  \draw (a) -- (y);
  \draw (a) -- (z);
  \draw (z) -- (t1);
  \draw (z) -- (t2);
  \draw[hl] (x) to[out=-90,in=180] node[pl,left,pos=.4] {$R_1$} (u1);
  \draw[hl] (u1) -- (w1);
  \draw[hl] (w1) to[bend left=40] node[pl,left] {$F_1$} (t1);
  \draw[hl] (y) to[out=-90,in=0] node[pl,right,pos=.4] {$R_2$} (v2);
  \draw[hl] (v2) -- (w2);
  \draw[hl] (w2) to[bend right=40] node[pl,right] {$F_2$} (t2);
  \draw (u1) -- (v1);
  \draw (v1) to[bend right=25] (u2);
  \draw (u2) -- (v2);
  \draw (w1) -- (v1);
  \draw (w2) -- (u2);
\end{tikzpicture}
\end{adjustbox}
\caption{Two $z$-arms $F_1$ and $F_2$ at distinct edges $u_1v_1$ and $u_2v_2$ of an $xy$-path $P$ containing no neighbor of $z$, as in the proof of \cref{lem:route-pair}.
The thick paths $R_1=xPu_1w_1F_1t_1$ and $R_2=yPv_2w_2F_2t_2$ lead from $x$ and $y$ to the neighbors $t_1$ and $t_2$ of $z$.
Curves represent induced paths, possibly of length zero, with internal vertices suppressed.}\label{fig:arm-pair}
\end{figure}

\begin{proof}
For the first part, we argue by contradiction, and for the second, we construct the paths from two arms, as illustrated in \cref{fig:arm-pair}.
\begin{enumerate}[(a)]
\item Suppose that some $xy$-path in $W$ contains a neighbor of $z$.
We use \cref{lem:route-switch} to find a neighbor of $z$ that has neighbors on both $R_1$ and $R_2$.
Counting the neighbors of $z$ on a new $xy$-path will then force $z$ to be a loaded pyramid corner.

We keep only the initial segments of $R_1$ and $R_2$ ending at their first neighbors $t_1$ and $t_2$ of $z$, respectively.
If $t_1$ is not one of the two neighbors of $z$ on the given $xy$-path, then we apply \cref{lem:route-switch} using the path from $t_1$ back to $x$.
In either case, we obtain an $xy$-path on which the neighbors of $z$ are $t_1$ and a vertex $r$.
The vertex $t_2$ is distinct from both, since $t_1r$ is an edge and $t_2$ is nonadjacent to $t_1$.
By \cref{lem:route-switch} applied to $t_2$ and the path back to $y$, the vertex $t_2$ must be adjacent to $r$.
Hence, $r$ is adjacent to $z,t_1,t_2$ and lies on neither $R_1$ nor $R_2$.

Let $s_1$ and $s_2$ be the first neighbors of $r$ on $R_1$ and $R_2$ from $x$ and $y$, respectively.
Joining the initial segments through $r$ gives an induced $xy$-path, since the segments are anticomplete.
If $s_i\ne t_i$ for both indices, then $r$ is the only neighbor of $z$ on this path.
If $s_i=t_i$ for both indices, then the path contains three neighbors of $z$.
Both possibilities contradict the restriction on the neighbors of $z$.

By symmetry, we may assume that $s_1\ne t_1$ and $s_2=t_2$.
The new path together with $a$ and $z$ gives a pyramid with short constituent path $az$ and base $z,r,t_2$.
The part of $R_1$ strictly after $s_1$, read from $t_1$ back to the successor of $s_1$, makes $z$ a loaded pyramid corner.
Indeed, this path is anticomplete to the whole constituent path through $y$, and only $t_1$ is adjacent to $z$.
Only the successor of $s_1$ has a neighbor in the interior of the constituent path to $r$, namely $s_1$.
Edges to $r$ are allowed.
Since $H$ is hub-free, we have proved the first part.
\item Suppose that an $xy$-path $P$ containing no neighbor of $z$ has $z$-arms at two distinct edges.
The arms are disjoint and anticomplete by \cref{lem:route-separated} applied to $C(P)$.
From $x$, we follow $P$ to the nearer end of the first of these edges and then follow its arm backwards.
From $y$, we do the same for the other edge.
Even if the two edges share a vertex, the portions of $P$ used by these paths end at least two edges apart.
Each arm is anticomplete to the opposite portion, so the two paths satisfy the hypothesis.
\qedhere
\end{enumerate}
\end{proof}

We next treat the case in which no ordering gives two arms at distinct edges of the same path.
We need the conclusion for each ordering because we will later interchange two neighbors of $a$.

\begin{lemma}\label{lem:route-uniform}
Under the hypotheses of \cref{lem:route-naming}, suppose that no ordering $x,y,z$ of $N_H(a)$ gives an $xy$-path in $W$ that contains no neighbor of $z$ and has $z$-arms at two distinct edges.
For each ordering $x,y,z$, if some $xy$-path in $W$ contains no neighbor of $z$, then no $xy$-path in $W$ contains a neighbor of $z$.
\end{lemma}

\begin{proof}
We derive the lemma from \cref{lem:route-changes,lem:route-lost} by contradiction.
Suppose that one $xy$-path in $W$ contains a neighbor of $z$ and another does not.
By \cref{lem:route-changes}, some elementary change takes a path containing a neighbor of $z$ to one containing none.
The two consecutive neighbors of $z$ on the old path must both lie strictly inside the replaced segment.
Thus, the path $S=az$ satisfies the hypotheses of \cref{lem:route-lost} with $w=z$.
We obtain two arms at distinct edges of the same path for another ordering, a contradiction.
\end{proof}

\subsubsection{Persistence of the arms}\label{sec:route-persistence}

We now assume that no $xy$-path in $W$ contains a neighbor of $z$.
Our chosen ordering has this property by \cref{lem:route-pyramid,lem:route-pair,lem:route-uniform}.
After an elementary change, we follow an arm from its end near $z$ to the first vertex with a neighbor on the new path.
We will show that such a vertex exists and that the part of the arm up to this vertex attaches at an edge of the new path.
Reversing the change will then show that the entire arm attaches there.

The following description of the first vertex with a neighbor on a path will also help us construct the separating clique.

\begin{lemma}\label{lem:route-first}
Under the hypotheses of \cref{lem:route-naming}, let $Q$ be an $xy$-path in $W$ containing no neighbor of $z$.
If $F$ is a nonempty path in $W-V(Q)$ such that its first vertex is its only vertex adjacent to $z$ and its last vertex $w$ is its only vertex with a neighbor on $Q$, then either $F$ is a $z$-arm on $Q$ or $w$ has just one neighbor on $Q$ and that neighbor is an end of $Q$.
\end{lemma}

\begin{proof}
We show that every other choice of neighbors of $w$ on $Q$ would give a theta.
If the first and last neighbors of $w$ on $Q$ are distinct and nonadjacent, then we obtain a theta with ends $w$ and $a$.
Two paths follow $Q$ from these neighbors towards $x$ and $y$, respectively, and then end at $a$.
The third follows $F$ backwards and then goes through $z$ to $a$.
The two portions of $Q$ are anticomplete, and the choice of neighbors and the hypotheses on $F$ exclude all other edges.
If $w$ has just one neighbor on $Q$ and it is an internal vertex, then this vertex and $a$ are the ends of a theta.
Two paths follow $Q$ in opposite directions and the third goes through $w$, $F$, and $z$.
All the paths in each theta have length at least two, even when $F$ consists of a single vertex.
Thus, the neighbors of $w$ on $Q$ are either the two ends of an edge of $Q$ or a single end of $Q$.
\end{proof}

Suppose that $P$ and $P'$ are related by an elementary change and that $F$ is a $z$-arm on $P$.
If some initial segment of $F$ is a $z$-arm on $P'$, then this segment must end at the first vertex of $F$ with a neighbor on $P'$.
We use the orientation in \cref{sec:route-changes} to describe what happens if no initial segment of $F$ is a $z$-arm on $P'$.

\begin{lemma}\label{lem:route-loss}
Under the hypotheses of \cref{lem:route-naming}, let $P,P'$ be $xy$-paths in $W$ containing no neighbor of $z$ and related by an elementary change.
If no initial segment of a $z$-arm $F$ on $P$ is a $z$-arm on $P'$, then the following hold.
\begin{enumerate}[(a)]
\item The set $V(F)$ is disjoint from and anticomplete to $V(P')$.
\item The arm $F$ attaches to $P$ at $p_i p_{i+1}$ with $1\le i<h-1$, and the changed segment ends at $p_h=y$.
\item Some $xz$-path in $H-\{a,y\}$ contains no neighbor of $y$ and has $y$-arms at two distinct edges.
\end{enumerate}
\end{lemma}

\begin{proof}
We prove the three parts in order, using \cref{lem:route-first} and the absence of loaded pyramid corners.
Suppose that no initial segment of $F$ is a $z$-arm on $P'$.
\begin{enumerate}[(a)]
\item We first show that $F$ can have neighbors on $P'$ only at an end of $P'$, and then we rule out this possibility by finding a loaded pyramid corner.

Let $w$ be the last vertex of $F$.
The first vertex of $F$ does not lie on $P'$ because it is adjacent to $z$.
If some vertex of $F$ has a neighbor on $P'$, then the initial segment ending at the first such vertex is disjoint from $P'$.
Indeed, if this initial segment met $P'$, then the predecessor of its first vertex on $P'$ would already have a neighbor on $P'$.
Since this initial segment is not a $z$-arm on $P'$, \cref{lem:route-first} shows that its last vertex has just one neighbor on $P'$, and that this neighbor is an end of $P'$.
Both ends of $P'$ belong to $P$, so only $w$ can be adjacent to either of them.
As $w$ is the last vertex of $F$, the whole arm is disjoint from $P'$ and anticomplete to the new interior $V'$.
If no vertex of $F$ has a neighbor on $P'$, then $F$ is also disjoint from $P'$ by the same argument about the first vertex on $P'$.

Suppose that one of the two neighbors of $w$ on $P$ remains on $P'$.
It must be an end of $P'$, and the other neighbor must have been deleted.
In the pyramid on $V(P)\cup V(F)\cup\{a,z\}$, this end of $P'$ is a base vertex adjacent to the apex $a$.
There are two possibilities.
\begin{itemize}
\item \textbf{Case 1: The arm $F$ attaches at $p_0p_1$ with $p_0=x$.}
The path $v_1\cdots v_m$ makes $x$ a loaded pyramid corner.
Only $v_1$ is adjacent to $x$, and only $v_m$ has a neighbor in the interior of the constituent path to $p_1$, namely $p_h$.
The edge $v_1p_1$ to the base vertex is allowed.

\item \textbf{Case 2: The arm $F$ attaches at $p_{h-1}p_h$ with $p_h=y$.}
The path $v_m\cdots v_1$ makes $y$ a loaded pyramid corner.
Only $v_m$ is adjacent to $y$, and only $v_1$ has a neighbor in the interior of the constituent path to $p_{h-1}$, namely $p_0$ and possibly also $p_1$.
If $h=2$, then $p_1$ is the base vertex itself.
\end{itemize}
In both cases, the path on $V'$ is anticomplete to the whole constituent path through $z$, including $a$, since $V'$ is anticomplete to $V(F)$, $z$ has no neighbor on $P'$, and $a$ has no neighbor in $V'$.
Both arguments allow $m=1$.
Since $H$ is hub-free, neither neighbor of $w$ on $P$ remains on $P'$.
Hence, $V(F)$ is anticomplete to $V(P')$.
\item Since neither neighbor of $w$ on $P$ remains on $P'$, the edge at which $F$ attaches to $P$ lies strictly inside the replaced segment.
The path from $a$ through $z$ and $F$ to $w$ now satisfies the hypotheses of \cref{lem:route-lost}, which gives $p_h=y$.
\item The same lemma gives the required $xz$-path.
\qedhere
\end{enumerate}
\end{proof}

We next consider the possibility in \cref{lem:route-first} that the only neighbor is an end of the path.
To rule out such a path, it suffices to find an arm that is disjoint from the path and anticomplete to all but possibly its last vertex.

\begin{lemma}\label{lem:route-end}
Under the hypotheses of \cref{lem:route-naming}, let $P$ be an $xy$-path in $W$ containing no neighbor of $z$, and let $F$ be a $z$-arm on $P$.
If $E$ is a path in $W-V(P)$ such that its first vertex is its only vertex adjacent to $z$ and the only edge joining $E$ to $P$ joins its last vertex $e$ to $x$, then $E$ meets $F$ or some vertex of $E-e$ has a neighbor in $F$.
\end{lemma}

\begin{proof}
To show that $E$ meets $F$ or some vertex of $E-e$ has a neighbor in $F$, we argue by contradiction.
Suppose that $E$ is disjoint from $F$ and $V(E-e)$ is anticomplete to $V(F)$.
We obtain a theta or a proper wheel according to which vertices of $F$ are adjacent to $e$.
Let $uv$ be the edge at which $F$ attaches to $P$, with $u$ closer to $x$, and let $t,w$ be the first and last vertices of $F$, respectively.
Neither $ez$ nor $xt$ is an edge, since each would give an induced four-cycle through $a,x,z$.
In particular, $E$ has at least two vertices.

If $e$ has no neighbor on $F$, then three paths join $x$ to $z$.
One goes through $a$, another through $E$, and the third follows $xPu$ and then $wFt$ before reaching $z$.
The last path omits $v$ and $y$, and the paths form a theta.
Thus, $e$ has a neighbor on $F$.
Let $s$ be its first neighbor on $wFt$ starting at $w$.

\begin{itemize}
\item \textbf{Case 1: $s=t$.}
There is a theta with ends $x$ and $t$.
One path goes through $a$ and $z$, another goes through $e$, and the third follows $xPu$ and then $wFt$.
The last path has length at least two since $xt$ is absent, and $e$ has no neighbor in its interior.

\item \textbf{Case 2: $s\ne t$ and $x\ne u$.}
Three paths join $e$ to $a$.
One goes through $x$, the second follows $E$ backwards and then goes through $z$, and the third uses $sFw$ followed by $vPy$.
The third omits $t$ and $u$, so neither $z$ nor $x$ has a neighbor in its interior.
The choice of $s$ excludes a chord from $e$ on this path.
Again, the paths form a theta.

\item \textbf{Case 3: $s\ne t$ and $x=u$.}
Starting at $w$, we follow $vPy$ to $y$, go through $a$ and $z$ and along $E$ to $e$, and return through $sFw$.
The cycle is induced since it omits $t$, the choice of $s$ excludes every chord from $e$, and $V(E-e)$ is anticomplete to $V(F)$.
On this hole, $x$ is adjacent to the four distinct vertices $w,v,a,e$, giving a proper wheel.
\end{itemize}
All cases are impossible.
\end{proof}

We now show that if two arms attach at distinct edges, then each has an initial segment that is an arm on the new path, and these segments still attach at distinct edges.
The distinction between the two edges lets us repeat the argument after each elementary change.

\begin{lemma}\label{lem:route-double}
Under the hypotheses of \cref{lem:route-naming}, let $P,P'$ be $xy$-paths in $W$ containing no neighbor of $z$ and related by an elementary change.
If two $z$-arms on $P$ attach at distinct edges, then each of them has an initial segment that is a $z$-arm on $P'$, and these two initial segments attach at distinct edges of $P'$.
\end{lemma}

\begin{proof}
We prove the lemma by a case analysis of the arms after the elementary change.
First, we determine which arms can have an initial segment attaching at an edge inside the new interior.
We use this restriction to show that if both given arms have initial segments that are arms on $P'$, then these segments still attach at distinct edges.
Finally, we rule out the cases in which one or both arms have no such initial segment.

If $m\ge 2$, let $T=\{v_1,\dots,v_{m-1}\}$.
In this case, $T$ is connected and its only edges to $C(P)$ are $v_1p_0$ and $v_1p_1$.
By \cref{lem:route-separated}, every arm on $P$ that attaches at an edge other than $p_0p_1$ is disjoint from and anticomplete to $T$.
Since every edge inside $V'$ has an end in $T$, only an arm at $p_0p_1$ can have an initial segment attaching at such an edge.
If $m=1$, then there is no edge inside $V'$.

Suppose that the two initial segments attach at the same edge of $P'$.
By the preceding observation, this edge has at least one end on $P$.
On each arm, only the original last vertex can be adjacent to this end, so each initial segment is the whole arm.
If both ends lie on $P$, then both arms already attached at this same edge of $P$.
If just one end lies on $P$, then for each arm the other end of the edge at which it attached to $P$ must have been deleted.
Otherwise, the last vertex of the arm would have at least three neighbors on $P'$.
Only one edge of $P$ incident with the surviving end was removed, so again the two arms attached at the same edge of $P$.
Both possibilities contradict the hypothesis.

It remains to show that both arms have initial segments that are arms on $P'$.
By \cref{lem:route-loss}, an arm without such an initial segment is anticomplete to $V(P')$ and attaches to $P$ strictly inside the replaced segment, with $p_h=y$.
The two original arms are disjoint and anticomplete by \cref{lem:route-separated}.

\begin{itemize}
\item \textbf{Case 1: Exactly one arm has no such initial segment.}
Let $F$ be that arm and let $p_i p_{i+1}$ be the edge at which it attaches, where $1\le i<h-1$.
Appending $p_{i+1}\cdots p_{h-1}$ to $F$ gives an induced path $E$ whose only edge to $P'$ is $p_{h-1}y$.
Indeed, the appended portion starts after $p_1$, so it does not contain the extra edge $p_1v_1$.
Only the first vertex of $E$ is adjacent to $z$.

Let $F'$ be the initial segment of the other arm that is an arm on $P'$.
It is disjoint from $E$ because the original arms are disjoint and are disjoint from $P$.
Moreover, $V(F')$ is anticomplete to $V(F)$, and only the original last vertex of the other arm can have a neighbor in the part appended to $F$.
If this vertex belongs to $F'$ and has a neighbor in the appended part, then the edge at which the other arm attached to $P$ has an end in $\{p_{i+1},\dots,p_{h-1}\}$.
In particular, this edge differs from $p_0p_1$.
If both its ends had been deleted, then $F'$ would attach at an edge inside $V'$, contrary to the observation about $T$.
Thus, in this situation the other arm attached to $P$ at $p_{h-1}y$, and its only possible neighbor on $E$ is $p_{h-1}$.
In all cases, $F'$ is disjoint from $E$ and $V(E-p_{h-1})$ is anticomplete to $V(F')$, contrary to \cref{lem:route-end} applied to $P'$ with $x$ and $y$ interchanged.

\item \textbf{Case 2: Neither arm has such an initial segment.}
Let the arms attach at $p_i p_{i+1}$ and $p_j p_{j+1}$, where $1\le i<j<h-1$.
We obtain a theta with ends $y$ and $z$.
One path goes through $a$.
The second follows the old segment backwards to $p_{j+1}$ and then the second arm backwards to $z$.
The third follows the new segment backwards to $v_1$, uses $v_1p_1$, and continues through $p_1\cdots p_i$ and the first arm to $z$.
These two portions of $P$ are at least two edges apart on $P$, and each omits the other neighbor of the last vertex of its arm.
The arms are anticomplete to each other and to $V'$, the edge $v_1p_1$ is used, and $p_0$ is absent.
Hence, no further edges occur.
\end{itemize}
Both cases give a contradiction, so both arms have initial segments that are arms on $P'$, and these segments attach at distinct edges of $P'$.
\end{proof}

We can now show that the entire path forming an arm remains an arm after every elementary change.
We will also rule out a single edge to an end of the path without any restriction on how the path in question meets the arms.

For convenience, we restate \cref{lem:route-naming}.
\begin{restated}{lem:route-naming}
If $H$ is a hub-free even-hole-free graph, $a$ is a vertex of $H$ with exactly three neighbors, these neighbors are pairwise nonadjacent, and $H-N_H[a]$ is connected and contains a neighbor of each vertex in $N_H(a)$, then there is an ordering $x,y,z$ of $N_H(a)$ with the following properties for $W=H-\{a,z\}$.
\begin{enumerate}[(a)]
\item No $xy$-path in $W$ contains a neighbor of $z$.
\item If a path $F$ is a $z$-arm on some $xy$-path in $W$, then $F$, with the same vertices in the same order, is a $z$-arm on every $xy$-path in $W$.
\item For every $xy$-path $P$ in $W$, there is no nonempty path $E$ in $W-V(P)$ such that the first vertex of $E$ is its only vertex adjacent to $z$ and the only edge joining $E$ to $P$ joins its last vertex to an end of $P$.
\end{enumerate}
\end{restated}

\begin{proof}
To prove the three properties for the ordering chosen after \cref{lem:route-pyramid}, we first use \cref{lem:route-pyramid,lem:route-pair,lem:route-uniform} to show that no $xy$-path in $W$ contains a neighbor of $z$, then reverse elementary changes to recover entire arms, and finally rule out a single edge to an end of the path.

\begin{enumerate}[(a)]
\item If we chose the ordering because some $xy$-path containing no neighbor of $z$ has $z$-arms at two distinct edges, then \cref{lem:route-pair} shows that no $xy$-path in $W$ contains a neighbor of $z$.
Otherwise, the assertion follows from \cref{lem:route-pyramid,lem:route-uniform}.

\item In the first case, every $xy$-path in $W$ has arms at two distinct edges.
Indeed, by \cref{lem:route-changes}, we can reach each path from the one with arms at two distinct edges.
By \cref{lem:route-double}, two such arms exist after each elementary change.
Thus, we can pair every arm with another that attaches at a different edge, so after each elementary change, some initial segment of every arm is an arm on the new path.
In the second case, no ordering gives two arms at distinct edges of the same path.
By \cref{lem:route-loss}, every arm has such an initial segment in this case as well.
In fact, by \cref{lem:route-uniform}, the same argument applies to every ordering for which the third vertex has no neighbor on at least one path joining the other two.

Let $F$ be an arm on $P$ and let $F'$ be its initial segment that is an arm on $P'$ after one elementary change.
Under the reverse change, an initial segment of $F'$ is an arm on $P$.
Only the last vertex of $F$ has a neighbor on $P$.
Thus, both initial segments must equal $F$.
Repeating the argument along the sequence in \cref{lem:route-changes} proves the assertion.

\item Suppose that a path $E$ as in \cref{lem:route-naming-c} has its only edge to an $xy$-path $P$ at an end of $P$, say $x$, and let $e$ be its last vertex.
In the first case, $P$ has arms at two distinct edges, as shown in the proof of \cref{lem:route-naming-b}.
The set $V(E)\setminus\{e\}$ is anticomplete to $V(C(P))$.
If $E-e$ is nonempty, then \cref{lem:route-separated} gives an arm disjoint from and anticomplete to $V(E-e)$.
If $E-e$ is empty, then either arm has this property.
The vertex $e$ belongs to neither arm since it has exactly one neighbor on $P$.
Hence, $E$ is disjoint from the selected arm and $V(E-e)$ is anticomplete to it, contrary to \cref{lem:route-end}.

In the second case, $P$ has at least one arm $F$ by \cref{lem:route-naming-b} and \cref{lem:route-pyramid}.
Let $uv$ be the edge at which $F$ attaches, with $u$ closer to $x$, and let $w$ be its last vertex.
Let $Q$ be the $xz$-path formed by $x$, the reverse of $E$ and $z$.
It contains no neighbor of $y$, since $y$ lies on $P$, the only edge joining $E$ to $P$ ends at $x$, and $y$ is nonadjacent to $x$ and $z$.
By \cref{lem:route-uniform} for the ordering $x,z,y$, no $xz$-path in $H-\{a,y\}$ contains a neighbor of $y$.
The same reversal argument as in the proof of \cref{lem:route-naming-b} shows that each $y$-arm on one such path is a $y$-arm on every such path.

Let $Q_0$ be the path from $x$ along $P$ to $u$, then through $w$ and backwards along $F$ to $z$.
It is induced since it omits $v$.
If $v=y$, then $y$ is adjacent to both $u$ and $w$ on $Q_0$, a contradiction.
Thus, the part of $P$ from the neighbor of $y$ back to $v$ is a nonempty $y$-arm on $Q_0$ at the edge $uw$.
Only its first vertex is adjacent to $y$, and its only neighbors on $Q_0$ are the neighbors $u,w$ of $v$.
Hence, this same path is a $y$-arm on $Q$.
Yet all its vertices are internal vertices of $P$, so they have no neighbor in $V(E)\cup\{z\}$, and $x$ is their only possible neighbor on $Q$.
The last vertex of a $y$-arm has two neighbors on $Q$, a contradiction.
Our argument allows arbitrary intersections of $E$ and $F$ and arbitrary edges joining them.
\end{enumerate}
\end{proof}

\subsubsection{A clique separating three vertices}\label{sec:route-cut}

We fix one ordering $x,y,z$ satisfying \cref{lem:route-naming} for the rest of \cref{sec:route-cut}.
For each neighbor $t$ of $z$ in $W$, we seek a clique $S$ such that each component of $W-S$ contains at most one of the three vertices $x,y,t$.
The clique may depend on $t$ and may contain one of $x,y,t$.
We first find a set of vertices near $t$ that have the same neighbors on each $xy$-path.
These neighbors are the ends of an edge that may depend on the path.

Let $t\in N_H(z)\cap V(W)$ and let $P$ be an $xy$-path in $W$.
By \cref{lem:route-naming}, no $xy$-path in $W$ contains $t$.
If $t$ has a neighbor on $P$, then we take $U=\varnothing$ and $T=\{t\}$.
Otherwise, let $U$ be the vertex set of the component of $W-N_W[V(P)]$ containing $t$, and let $T=N_W(U)$.
If $U\ne\varnothing$, then each vertex of $T$ lies outside $P$ and has a neighbor on $P$ by the choice of the component.
In either case, $T$ is nonempty since $W$ is connected.
Let $M=U\cup T$.
The set $M$ is connected and contains $t$.

\begin{lemma}\label{lem:route-boundary}
For $H,a,x,y,z$ as in \cref{lem:route-naming} and $t,P,U,T,M$ as above, every $xy$-path $Q$ in $W$ is disjoint from $M$, and $U$ is anticomplete to $V(Q)$.
On each such path $Q$, all vertices of $T$ have the same neighbors, namely the two ends of one edge of $Q$.
\end{lemma}

\begin{proof}
We show that $U$ is disjoint from and anticomplete to $V(Q)$, and that all vertices of $T$ lie outside $Q$ and have the same two consecutive neighbors on $Q$, by using the fact that an arm on one $xy$-path in $W$ is an arm on every such path.
Suppose that $U$ and $V(Q)$ touch.
In particular, $U$ is nonempty and contains $t$.
Since $t$ does not lie on $Q$ and $U$ is connected, some vertex of $U$ outside $Q$ has a neighbor on $Q$.
Indeed, if $U$ meets $Q$, then a path in $H[U]$ from $t$ to $Q$ has such a vertex just before it first meets $Q$.
Let $F$ be a shortest path in $H[U]$ from $t$ to a vertex outside $Q$ with a neighbor on $Q$.
It is disjoint from $Q$, and only its last vertex has a neighbor on $Q$.
The part of $F$ starting at its last neighbor of $z$ is an arm on $Q$ by \cref{lem:route-first,lem:route-naming}, since a single edge to an end of $Q$ is impossible.
It is therefore an arm on $P$, contrary to the choice of $U$.

For each $w\in T$, let $F_w$ be a shortest path from $t$ to $w$ in $H[U\cup\{w\}]$.
If $U=\varnothing$, then $F_w$ consists of $w=t$ alone.
On $F_w$, only $w$ has a neighbor on $P$, so the part of $F_w$ starting at its last neighbor of $z$ is again an arm on $P$.
By \cref{lem:route-naming}, the same path is an arm on $Q$.
In particular, $w$ does not lie on $Q$ and has exactly two consecutive neighbors there.
The only edges joining the connected set $U\cup\{w\}$ to $C(Q)$ join $w$ to these two neighbors.
Since all the sets $U\cup\{w\}$ contain $t$, \cref{lem:route-separated} implies that the neighbors on $Q$ are the same for every $w\in T$.
The edge joining these neighbors may depend on $Q$.
\end{proof}

To describe the separation even when the clique contains one of $x,y,t$, we add a new pendant vertex at each of them, that is, a new vertex adjacent only to that vertex.

\begin{lemma}\label{lem:route-cut}
Under the hypotheses of \cref{lem:route-naming}, if $x,y,z$ is an ordering satisfying its conclusions, then for every $t\in N_H(z)\cap V(W)$, there is a clique $S$ in $W$ such that, after we add new pendant vertices at $x,y,t$, deleting $S$ puts the three new vertices in distinct components.
\end{lemma}

\begin{proof}
To construct the separating clique, we examine the neighborhoods of components containing the pendant vertices at $x$ and $y$ after deleting a suitable closed neighborhood.
These two neighborhoods are disjoint and complete to each other.
If their union is a clique, then it gives the required separation.
Otherwise, two nonadjacent vertices in one neighborhood force the other neighborhood together with $T$ to be a clique, which gives the alternative separator.

For a fixed $xy$-path, let $U,T,M$ be as in \cref{lem:route-boundary} and let $w\in T$.

We first add just the pendant vertices $x',y'$ at $x,y$, respectively, obtaining $W^+$.
Let $X,Y$ be the vertex sets of the components of $W^+-N_{W^+}[w]$ containing $x',y'$, respectively.
Both pendant vertices survive since $w$ is neither $x$ nor $y$, and either component may consist of a single pendant vertex.
Every induced $x'y'$-path is obtained by extending an $xy$-path in $W$.
Hence, it does not contain $w$ and contains exactly two neighbors of $w$ by \cref{lem:route-boundary}.
In particular, $X$ and $Y$ are distinct.

Let $B_X=N_{W^+}(X)$ and $B_Y=N_{W^+}(Y)$.
Both are nonempty subsets of $N_{W^+}(w)$.
If they shared a vertex $b$, then $X\cup Y\cup\{b\}$ would contain an $x'y'$-path.
A shortest such path would have only one neighbor of $w$, a contradiction.
Thus, $B_X$ and $B_Y$ are disjoint.

For $b\in B_X$ and $d\in B_Y$, let $P_b$ be a shortest $x'b$-path with interior in $X$ and $P_d$ a shortest $dy'$-path with interior in $Y$.
If $b$ and $d$ were nonadjacent, then we could join these paths through $bwd$ to obtain an induced $x'y'$-path containing $w$.
Indeed, $X$ and $Y$ are anticomplete, and $w$ has no neighbor in $X\cup Y$.
Since $B_X$ and $B_Y$ are disjoint, $B_X$ is anticomplete to $Y$ and $B_Y$ is anticomplete to $X$.
Thus, $B_X$ is complete to $B_Y$.
Joining $P_b$ and $P_d$ by $bd$ now gives an induced $x'y'$-path whose two neighbors of $w$ are $b$ and $d$.
By \cref{lem:route-boundary}, this path is disjoint from $M$, and every vertex of $T$ is adjacent to both $b$ and $d$.
Since the pair was arbitrary, $M$ is disjoint from $B_X\cup B_Y$ and $T$ is complete to $B_X\cup B_Y$.

We now add the pendant vertex $t'$ at $t$.
\begin{itemize}
\item \textbf{Case 1: The set $B_X\cup B_Y$ is a clique.}
We take $S=B_X\cup B_Y$.
Deleting $S$ separates $X$ and $Y$ from each other and from the rest of $W^+$.
Neither set contains $t$, since $M$ still connects $t$ to $w$ and $w$ belongs to neither set.
Thus, $t'$ lies in a third component.

\item \textbf{Case 2: The set $B_X\cup B_Y$ is not a clique.}
Since $B_X$ is complete to $B_Y$, we may assume by symmetry that $B_Y$ contains two nonadjacent vertices $d_1,d_2$.
Every vertex of $B_X\cup T$ is adjacent to both.
Consequently, $B_X\cup T$ is a clique, since two nonadjacent common neighbors of $d_1,d_2$ would give an induced four-cycle.
We take $S=B_X\cup T$.
In $W^+-S$, the component containing $x'$ lies in $X$, so $x'$ cannot reach $y'$.
If $U=\varnothing$, then $t\in T$ is deleted and $t'$ is isolated.
Otherwise, $t\in U$, and $T$ is the neighborhood of $U$ in $W$.
Since neither $x$ nor $y$ lies in $U$, the pendant vertex $t'$ cannot reach $x'$ or $y'$.
\end{itemize}
In both cases, $S$ consists of vertices of $W$, and deleting $S$ puts the three pendant vertices in distinct components.
Equivalently, each component of $W-S$ contains at most one vertex of $\{x,y,t\}\setminus S$, since each pendant vertex whose neighbor lies in $S$ is isolated, while every other pendant vertex remains in the component of its neighbor.
\end{proof}

The ordering in \cref{lem:route-naming} works for all neighbors $t$ of $z$ in $W$.
We may choose a different separating clique for each $t$.

\subsubsection{Three anticomplete paths give a clique cutset}\label{sec:route-proof}

We now prove \cref{lem:routes} by applying \cref{lem:route-naming,lem:route-cut} to the graph induced by $a$, the first vertices of the paths and the component of $G-N_G[a]$ containing the rest of the paths.

\begin{restated}{lem:routes}
If $G$ is a hub-free even-hole-free graph, $a\in V(G)$, and $A$ is an induced subgraph of $G-N_G[a]$ that is an atom, then $G$ has no three pairwise disjoint, pairwise anticomplete $N_G(a)$--$V(A)$ paths.
\end{restated}

\begin{proof}
We show that three such paths would give a clique cutset of $A$ by applying \cref{lem:route-naming,lem:route-cut} to their first vertices and the component containing the atom.
After we add the pendant vertices, the separating clique meets at most one of the three paths.
The two surviving paths therefore end in different components of the atom after its intersection with the clique is deleted.

Suppose that three disjoint pairwise anticomplete $N_G(a)$--$V(A)$ paths exist.
Their first vertices are pairwise nonadjacent.
As noted after \cref{lem:routes}, the paths do not contain $a$.
Hence, all vertices after the first vertex of each path lie in $G-N_G[a]$, and they belong to the same component $D$ of $G-N_G[a]$ because the three paths all reach $A$.
Each of the three first vertices has a neighbor in $D$.
Let $H$ be the subgraph of $G$ induced by $V(D)$, $a$ and the three first vertices.
It is hub-free and even-hole-free, the neighborhood of $a$ in $H$ consists of the three first vertices, and $H-N_H[a]=D$.
Let $x,y,z$ be the ordering of these three vertices given by \cref{lem:route-naming}, and let $W=H-\{a,z\}$.
The vertex $t$ immediately after $z$ on its path lies in $V(D)\cap N_H(z)$, and $t\in V(A)$ if this path has just one edge.
By \cref{lem:route-cut}, there is a clique $S$ in $W$ such that, after we add new pendant vertices at $x,y,t$, deleting $S$ puts the three pendant vertices in distinct components.

We extend the paths starting at $x$ and $y$ by their respective pendant vertices and replace $z$ on the third path by the pendant vertex at $t$.
The resulting paths to $A$ are still disjoint and pairwise anticomplete.
Since $S$ is a clique, it meets at most one of them.
At least two paths therefore survive, and their ends in $A$ lie in different components after we delete $S$ because their pendant vertices are separated.
Hence, $A-(S\cap V(A))$ is disconnected, so the clique $S\cap V(A)$ is a clique cutset of $A$.
Such a clique cutset contradicts the definition of an atom.
\end{proof}

\subsection{Hitting a bramble with closed neighborhoods}\label{sec:centres}

In this subsection, we consider an arbitrary bramble, whose members need not all meet the neighborhood of a single vertex.
We first show how to separate the constituent paths of a pyramid by deleting two closed neighborhoods.
We then study the vertices adjacent to both a segment of an induced path and a connected set outside the closed neighborhood of the path.
If more than $16$ closed neighborhoods are needed to cover these vertices, then we can construct such a pyramid.
To find the set $Z$ in \cref{lem:centres}, we grow an induced path until its closed neighborhood hits the bramble, and we put its last vertex into $Z$.\footnote{
This path argument adapts one of Chudnovsky et~al.~\cite{Chudnovsky2026inducedXV}.
}
By varying a segment of the path before this last vertex, we find a bounded number of further vertices of $Z$, and the closed neighborhoods of all vertices of $Z$ together hit the bramble.
In \cref{sec:combine}, we will apply \cref{lem:localhit} at the vertices of $Z$ to bound the independence number of a hitting set.

\begin{lemma}\label{lem:centres}
For every bramble $\mathcal B$ in a hub-free even-hole-free graph $G$, there exists a set $Z\subseteq V(G)$ of at most $23$ vertices such that $N_G[Z]$ hits $\mathcal B$.
\end{lemma}

Choi et al.~\cite{Choi25} also use a path for strong brambles, whose members pairwise intersect.
Here, two disjoint members may touch by an edge.

Throughout this subsection, $G$ is hub-free and even-hole-free, and all neighborhoods without a subscript are taken in $G$.

\subsubsection{Separating the constituent paths of a pyramid}

In this subsection, we choose a base vertex of a pyramid whose closed neighborhood, together with that of the apex, separates the constituent paths.
The pyramid separation theorem of Chudnovsky et~al.~\cite{Chudnovsky2026inducedXV} uses the apex and all three base vertices in a more general setting.
Here, \cref{lem:route-naming} gives us an arm that persists on every induced path between two specified vertices in a suitable induced subgraph.
We use this arm to select the base vertex.
The choice of this vertex may depend on the whole graph.

\begin{lemma}\label{lem:pyramid-separation}
If a pyramid in a hub-free even-hole-free graph $G$ has apex $a$, then some base vertex $b$ on a long constituent path has the following property.
No component of $G-(N_G[a]\cup N_G[b])$ meets two constituent paths of the pyramid.
\end{lemma}

\begin{proof}
To prove the separation, we choose $b$ by \cref{lem:route-naming} and argue by contradiction.
We first pass to an induced subgraph in which the only neighbors of $a$ are the first vertices of the three constituent paths after $a$.
The names assigned to these vertices by \cref{lem:route-naming} determine which constituent path ends at $b$.
We then show that a component meeting two constituent paths after the deletion would give an induced path with too few neighbors of $b$.

The three first vertices are pairwise nonadjacent, since at most one constituent path is short.
On each long constituent path, all vertices strictly after the first lie outside $N[a]$.
All these portions of the long constituent paths lie in one component $D$ of $G-N[a]$, since their base vertices are pairwise adjacent.
Each first vertex has a neighbor in $D$, including the first vertex of a short constituent path if there is one.
Let $H$ be the subgraph of $G$ induced by $D$, the three first vertices and $a$.
The graph $H$ is hub-free and even-hole-free, and $H-N_H[a]=G[D]$ is connected.

Let $x,y,z$ be the names of the three first vertices supplied by \cref{lem:route-naming}, and let $W=H-\{a,z\}$.
For $i\in\{x,y,z\}$, let $P_i$ be the constituent path through $i$ and let $b_i$ be its base vertex.
Joining $P_x-a$ and $P_y-a$ by the edge $b_xb_y$ gives an induced $xy$-path in $W$.
If $z=b_z$, then $z$ is adjacent to both $b_x$ and $b_y$ on this path, contrary to \cref{lem:route-naming}.
Thus, $P_z$ is long.

Let $b=b_z$ and let $F$ be the part of $P_z$ strictly after $z$.
On the $xy$-path just constructed, $F$ is a $z$-arm with last vertex $b$ that attaches at $b_xb_y$.
The arm may consist of $b$ alone.
By \cref{lem:route-naming}, every induced $xy$-path in $W$ is disjoint from $F$ and contains two neighbors of $b$.

Suppose that a component $C$ of $G-(N[a]\cup N[b])$ meets two constituent paths.
The deletion removes all three first vertices and all three base vertices.
Hence, each vertex of $C$ on a constituent path lies strictly after its first vertex and strictly before its base vertex.
In particular, $C$ meets $D$.
Since $C$ is connected in $G-N[a]$, we have $C\subseteq D$.
Thus, $C\subseteq V(W)$, and $b$ has no neighbor in $C$.

\begin{itemize}
\item \textbf{Case 1: The component $C$ meets $P_x$ and $P_y$.}
We add to $C$ the portion of $P_x$ from $x$ to a vertex of $C$ and the portion of $P_y$ from $y$ to a vertex of $C$.
The union is connected in $W$ and contains no neighbor of $b$.
A shortest $xy$-path in this union is induced and therefore must contain two neighbors of $b$, a contradiction.

\item \textbf{Case 2: The component $C$ meets $P_z$ and one other constituent path.}
By symmetry, we may assume that $C$ meets $P_x$.
We add to $C$ the portion of $P_x$ from $x$ to a vertex of $C$, the portion of $P_z$ from a vertex of $C$ to $b$, and all of $P_y-a$.
The union is connected in $W$, since $b$ is adjacent to $b_y$.
A shortest $xy$-path in this union is induced, so it is disjoint from $F$.
In particular, it is disjoint from the entire added portion of $P_z$.
Since $b$ has no neighbor in $C$, the edges of the pyramid leave $b_y$ as the only possible neighbor of $b$ on the path.
Again, the path cannot contain two neighbors of $b$.
\end{itemize}
The two cases prove the assertion for the full neighborhoods in $G$.
\end{proof}

\subsubsection{Common neighbors of a path and a connected set}

In this subsection, we study the set $N(V(P))\cap N(B)$ of common neighbors of $V(P)$ and $B$, where $P$ is an induced path with a specified order and $B$ is a connected set disjoint from and anticomplete to $V(P)$.
For a vertex $t$ in this set, let $P(t)$ be the subpath of $P$ from the first to the last neighbor of $t$.
Disjoint subpaths of $P$ inherit the order of $P$.
To construct the pyramid, we need three common neighbors such that the two whose subpaths come first and last each have a unique neighbor in a connected subset of $B$.
The two unique neighbors may coincide.
A theorem of Chudnovsky et~al.~\cite{Chudnovsky2026inducedXV} implies that three such common neighbors exist in every even-hole-free graph if sufficiently many pairwise nonadjacent common neighbors have pairwise disjoint subpaths, and the next lemma shows that five suffice if the graph is also hub-free.

\begin{lemma}\label{lem:five-terminals}
Let $P,B$ be as above in a hub-free even-hole-free graph $G$.
If five pairwise nonadjacent vertices $t$ of $N(V(P))\cap N(B)$ have pairwise disjoint subpaths $P(t)$, then there are three of them, say $x,y,z$, and a connected set $B'\subseteq B$ such that $P(x),P(y),P(z)$ occur in this order along $P$ and $B'$ contains a neighbor of each of $x,y,z$ and exactly one neighbor of each of $x$ and $z$.
\end{lemma}

\begin{proof}
To show that three such vertices and such a set $B'$ exist, we argue by contradiction.
Suppose that no such choice exists.
We first show that an inclusion-minimal connected subset of $B$ containing a neighbor of each of the five vertices induces a path.
On this second path, the order of the neighbors of two of the five vertices forces the distances between their respective first and last neighbors to have opposite parities.
We derive a contradiction by comparing holes that use both paths.

Let $J\subseteq B$ be inclusion-minimal among the connected sets containing a neighbor of each of the five vertices.
At most two of the five vertices have a unique neighbor in $J$, since otherwise three of them, in the order of their subpaths, together with $J$ suffice.
In particular, $|J|\ge 2$.
If deleting a vertex of $J$ leaves $G[J]$ connected, then minimality makes this vertex the unique neighbor in $J$ of one of the five vertices.
Thus, at most two vertices of $G[J]$ can be deleted individually while preserving connectedness.

If some vertex of $G[J]$ has degree at least three, then we can extend three edges incident with it to a spanning tree of $G[J]$.
Deleting that vertex from the tree separates its three chosen neighbors into distinct components, each containing a leaf of the tree.
Deleting each of these leaves alone from $G[J]$ preserves connectedness, a contradiction.
Hence, $G[J]$ has maximum degree at most two.
If it contains a cycle, then connectedness and the degree bound imply that the cycle is all of $G[J]$.
Every vertex of the cycle can be deleted individually while preserving connectedness, again a contradiction.
It follows that $G[J]$ is a path.

Each end of $G[J]$ is the unique neighbor in $J$ of one of the five vertices.
The subpaths of these two vertices must be consecutive among the five subpaths on $P$.
Indeed, a vertex whose subpath lies between them would suffice together with the two vertices and $J$.
At least two of the other three subpaths lie on the same side of both.
We may reverse $P$ if necessary so that these subpaths come later, since reversing $P$ only exchanges $x$ and $z$ in the conclusion.
Let $s,t$ be the two vertices with unique neighbors in $J$, in the order of their subpaths on $P$.
Let $u,v$ be two of the five vertices whose subpaths follow both, also in the order of their subpaths on $P$.

We order $G[J]$ from the neighbor of $s$ to the neighbor of $t$ and number the positions on each of $G[J]$ and $P$ separately from zero.
For $i\in\{u,v\}$, let $\ell_i,r_i$ be the positions of the first and last neighbors of $i$ on $G[J]$, respectively.
The prefix of $G[J]$ through $\ell_v$ contains exactly one neighbor of each of $s,v$.
If this prefix contains a neighbor of $u$, then $s,u,v$ and the vertex set of the prefix satisfy the conclusion.
Similarly, if the suffix from $r_v$ contains a neighbor of $u$, then $t,u,v$ and the vertex set of the suffix suffice.
Consequently, $\ell_v<\ell_u\le r_u<r_v$.
If $r_u-\ell_u\ge 2$, then the prefix through $\ell_u$ and the suffix from $r_u$ are anticomplete, and each contains neighbors of both $u$ and $v$.
Shortest $uv$-paths through these two portions and through $P$ would form a theta, since their interiors are disjoint and no edge joins two of them.
Thus, $r_u-\ell_u\le 1$.
Since only $s,t$ have unique neighbors in $J$, we obtain $r_u-\ell_u=1$.

We next show that $r_v-\ell_v$ is even.
The $st$-path through all of $J$ and the $st$-path through the segment of $P$ from the last neighbor of $s$ to the first neighbor of $t$ form a hole.
All neighbors of $v$ on this hole lie in $J$, since $P(v)$ follows $P(t)$ on $P$.
The two extreme neighbors of $v$ are nonadjacent, since $r_v-\ell_v\ge 3$.
By \cref{lem:wheel-parity} and the absence of proper wheels, $v$ has exactly three neighbors on the hole.
In the order of $G[J]$ from the neighbor of $s$ to the neighbor of $t$, let $m$ be the position of the middle one.
Along $G[J]$, the subpaths of the hole from position $\ell_v$ to position $m$ and from position $m$ to position $r_v$ each join consecutive neighbors of $v$.
Each of these subpaths has odd length.
Indeed, its interior contains no neighbor of $v$, and the other subpath of the hole joining its ends contains the third neighbor of $v$.
A subpath of even length would therefore have length at least two and nonadjacent ends, and it would form an even hole with $v$.
Thus, $r_v-\ell_v$ is the sum of two odd lengths and is even.

Finally, for $i\in\{u,v\}$, let $a_i$ be the position of the first neighbor of $i$ on $P$.
Let $b_s,b_t$ be the positions of the last neighbors of $s,t$ on $P$, respectively, and let $q$ be the length of $G[J]$.
For each $i$, we form two holes.
The first joins $s$ to $i$ through the prefix of $G[J]$ ending at $\ell_i$ and returns through the segment of $P$ from $a_i$ to $b_s$.
The second joins $t$ to $i$ through the suffix of $G[J]$ starting at $r_i$ and returns through the segment of $P$ from $a_i$ to $b_t$.
The extreme choices of neighbors, the independence of the five vertices and the fact that $V(P)$ is anticomplete to $J$ exclude all chords, even when a segment of $G[J]$ has length zero.
Each hole has two edges at each of its two vertices outside $V(P)\cup J$, so their respective lengths are $a_i-b_s+\ell_i+4$ and $a_i-b_t+q-r_i+4$.
The difference $b_t-b_s+\ell_i+r_i-q$ of these odd lengths is even.
Since $\ell_i+r_i$ and $r_i-\ell_i$ have the same parity, $r_i-\ell_i$ has the parity of $q+b_s-b_t$ for both $u$ and $v$.
The two differences have opposite parities, a contradiction.
\end{proof}

\subsubsection{Separation inside a segment}

If more than $16$ closed neighborhoods are needed to cover the common neighbors of $V(P)$ and $B$ with a neighbor in a segment of $P$, then we can select five such vertices whose subpaths are well separated.
The three vertices from \cref{lem:five-terminals} then give a pyramid whose two outer constituent paths contain vertices of the segment.
For the proof of \cref{lem:centres}, we need to know which of the two parts of $P$ outside the segment a component can reach after we separate the constituent paths.
Chudnovsky et~al.~\cite{Chudnovsky2026inducedXV} obtain a related separation of two portions of an induced path by at most four closed neighborhoods.

\begin{lemma}\label{lem:segment-separation}
Let $P,B$ be as above in a hub-free even-hole-free graph $G$, and let $I$ be a nonempty segment of $P$.
If covering the vertices of $N(V(P))\cap N(B)$ with a neighbor in $I$ requires more than $16$ closed neighborhoods in $G$, then there is a set $Y\subseteq V(G)$ of at most two vertices with the following property.
For every component $H$ of $G-N_G[Y]$, the set $N_G[H]$ is disjoint from the prefix strictly before $I$ or from the suffix strictly after $I$.
\end{lemma}

\begin{proof}
We prove the lemma by constructing a pyramid and applying \cref{lem:pyramid-separation} to it.
First, we select five pairwise nonadjacent common neighbors with at least one position of $P$ between successive subpaths.
We then construct the pyramid so that the two closed neighborhoods supplied by \cref{lem:pyramid-separation} leave the parts of $P$ before and after $I$ intact.

Initially, we take all vertices of $N(V(P))\cap N(B)$ with a neighbor in $I$.
At each step, we select a remaining vertex $t$ whose subpath $P(t)$ ends earliest, say at a vertex $p$.
We discard $t$ and its neighbors among the remaining vertices, all remaining vertices whose subpaths contain $p$, and all whose subpaths start at the successor of $p$ if it exists.

At most four closed neighborhoods cover the vertices discarded at this step.
We may use the closed neighborhoods of $t$, of the vertex $p$ and of its successor, if present.
Each discarded vertex outside these closed neighborhoods is nonadjacent to $p$ but has neighbors strictly on both sides of $p$.
All such vertices form a clique.
Indeed, if two were nonadjacent, then shortest paths joining them through the two components of $P-p$ and through $B$ would form a theta.
The three interiors are disjoint, and no edge joins two of them.
Thus, one further closed neighborhood suffices.

By the choice of $p$, every remaining subpath starts at least two positions after $p$.
The selected vertices are pairwise nonadjacent, and four steps cannot exhaust the family, since $16$ closed neighborhoods do not suffice.
We can therefore select five vertices and apply \cref{lem:five-terminals} to obtain $x,y,z$ and $B'$.
Let $u$ be the last neighbor of $x$ and $v$ the first neighbor of $z$ along $P$.
Both $u$ and $v$ lie in $I$, since the three subpaths $P(x),P(y),P(z)$ are ordered and disjoint and each contains a neighbor in $I$ of the corresponding vertex.
The whole subpath $P(y)$ lies strictly between $u$ and $v$, at distance at least two along $P$ from each.

We now construct the pyramid.
The path from $x$ through $uPv$ to $z$ and a shortest $xz$-path with interior in $B'$ form a hole.
Let $R$ be the nonempty interior of the latter path, ordered from $x$ toward $z$.
We take a shortest path from $y$ to $R$ using only vertices of $B'$ after $y$ and omit its last vertex.
Let $F=f_1\cdots f_k$ be the resulting path.
It starts at $f_1=y$ and may consist of $y$ alone.
The only edges from $F$ to the hole join $f_1$ to $uPv$ or $f_k$ to $R$, and both sets of edges are nonempty.
Indeed, $B'$ is anticomplete to $V(P)$, the only neighbors of $x,z$ in $B'$ belong to $R$, and no vertex of $F$ before $f_k$ has a neighbor in $R$.

We compare the neighbors of $f_1$ on $uPv$ with those of $f_k$ on $R$.
On each of these two paths, the corresponding end of $F$ has a single neighbor, exactly two neighbors that are adjacent, or two nonadjacent neighbors.
With both paths ordered from $x$ toward $z$, let $O_x$ be the subpath of the hole that joins the first neighbor of $f_1$ on $uPv$ to the first neighbor of $f_k$ on $R$ through $x$.
Let $O_z$ be the subpath of the hole that joins the last neighbor of $f_1$ on $uPv$ to the last neighbor of $f_k$ on $R$ through $z$.
We show that on exactly one of the two paths, the corresponding end of $F$ has exactly two neighbors and they are adjacent.

\begin{itemize}
\item \textbf{Case 1: $k=1$.}
The vertex $y$ has a neighbor on each of the two paths, which are anticomplete.
Two neighbors on the hole in total are impossible by \cref{lem:wheel-parity}, and at least four would give a proper wheel.
Three consecutive vertices of the hole meeting both paths would include $x$ or $z$, which are nonadjacent to $y$.
Thus, to avoid a proper wheel, two of the three neighbors must be adjacent and lie on one path, and the third must lie on the other.
Hence, $y$ has exactly two adjacent neighbors on one path and a single neighbor on the other.

\item \textbf{Case 2: $k>1$, and at least one end of $F$ has a single neighbor on its path.}
If both ends of $F$ have single neighbors, then the two subpaths of the hole joining these neighbors and the path through $F$ form a theta.
If one end has a single neighbor and the other end has two nonadjacent neighbors, then we obtain a theta whose ends are the single neighbor and the other end of $F$.
One path uses $F$, and the other two follow $O_x$ and $O_z$ to the extreme neighbors of the other end and then reach that end.
The extreme neighbors are nonadjacent, and neither path uses a neighbor strictly between them.
Thus, the other end has exactly two neighbors on its path, and they are adjacent.

\item \textbf{Case 3: $k>1$, and neither end of $F$ has a single neighbor on its path.}
If both ends have exactly two adjacent neighbors, then $F$, $O_x$ and $O_z$ are the constituent paths of a near-prism.
If both ends have two nonadjacent neighbors and $k\ge 3$, then $F$, $O_x$ and $O_z$, together with the edges joining the ends of $O_x$ and $O_z$ to $f_1$ and $f_k$, form a theta with ends $f_1$ and $f_k$.
Suppose that both ends have two nonadjacent neighbors and $k=2$.
Each end of $F$ has exactly three neighbors on its path by \cref{lem:wheel-parity} and the absence of proper wheels.
Replacing the segment of $uPv$ between the extreme neighbors of $f_1$ by the two edges through $f_1$ gives a hole.
On this hole, $f_2$ is adjacent to exactly its three old neighbors and $f_1$, giving a proper wheel.
Hence, one end has exactly two adjacent neighbors, and the other has two nonadjacent neighbors.
\end{itemize}

The two adjacent neighbors of one end of $F$ form a triangle with that end, and this triangle is the base.
If the other end has a single neighbor, then this neighbor is the apex.
The paths $O_x$ and $O_z$ are constituent paths, and the third constituent path consists of $F$ and the edge from the apex to $F$.
If the other end has two nonadjacent neighbors, then this end is the apex.
The two edges from the apex to its extreme neighbors start the constituent paths along $O_x$ and $O_z$, and $F$ is the third constituent path.
The extreme neighbors are nonadjacent, and we retain no neighbor of the apex strictly between them.
In either case, the three paths induce a pyramid.
The third constituent path has length $k$ if the apex is a single neighbor and $k-1$ otherwise.
The constituent path along $O_x$ contains $x$ and $u$, and the one along $O_z$ contains $z$ and $v$, with $u$ and $v$ internal by the spacing of the subpaths.
In particular, only the third constituent path can be short.

It remains to show that the two closed neighborhoods leave the prefix of $P$ through $u$ and the suffix from $v$ intact.
Let $Y$ consist of the apex and the base vertex supplied by \cref{lem:pyramid-separation}.
Each vertex of $Y$ belongs to $B'$, equals $y$, or is a neighbor of $y$ on $P$.
Since $B'$ is anticomplete to $V(P)$ and the neighbors of $y$ on $P$ are at distance at least two along $P$ from both $u$ and $v$, the prefix through $u$ and the suffix from $v$ are disjoint from $N[Y]$.
By \cref{lem:pyramid-separation}, they lie in different components of $G-N[Y]$.
If $N[H]$ meets either of these paths for a component $H$ of $G-N[Y]$, then the entire path lies in $H$ by connectedness.
Thus, $N[H]$ is disjoint from at least one of the two paths.
Since $u,v$ lie in $I$, the desired separation follows.
\end{proof}

\subsubsection{Choosing the closed neighborhoods}

In this subsection, we describe where the members of a bramble lie after we delete a set that does not hit the bramble, and we prove \cref{lem:centres}.
Let $\mathcal B$ be a bramble in $G$.
For a set $X\subseteq V(G)$ that does not hit $\mathcal B$, the members of $\mathcal B$ disjoint from $X$ all lie in one component of $G-X$, since they are connected, pairwise touch, and distinct components are anticomplete.
We denote this component by $\beta(X)$.
If $X\subseteq X'$ and $X'$ does not hit $\mathcal B$, then $\beta(X')\subseteq\beta(X)$, since $\beta(X')$ is a connected subset of $G-X$ containing a member of $\mathcal B$.

We now restate and prove \cref{lem:centres}.
\begin{restated}{lem:centres}
For every bramble $\mathcal B$ in a hub-free even-hole-free graph $G$, there exists a set $Z\subseteq V(G)$ of at most $23$ vertices such that $N_G[Z]$ hits $\mathcal B$.
\end{restated}

\begin{proof}
We find a set $Z$ of at most $23$ vertices such that $N_G[Z]$ hits $\mathcal B$ by growing an induced path until its closed neighborhood hits $\mathcal B$ and putting its last vertex into $Z$.
To find the other vertices of $Z$, we apply \cref{lem:segment-separation} to segments starting at successive vertices of the path, and we consider the component $\beta(N[Y])$ whenever $N[Y]$ does not hit $\mathcal B$.
We use the first segment for which the closed neighborhood of this component is disjoint from the suffix after the segment.
If there is a preceding segment, then the corresponding closed neighborhood is disjoint from the prefix before that segment.
A vertex in both components can then have neighbors on the path only in the chosen segment or immediately before it.

For the empty bramble, we take $Z=\varnothing$.
Otherwise, all members lie in the same component of $G$.
We start at a vertex of this component.
While the closed neighborhood of the current path $P'$ does not hit $\mathcal B$, we append a neighbor of its last vertex that is nonadjacent to the earlier vertices and has a neighbor in $\beta(N[V(P')])$.
For the first extension, we take a shortest path from the starting vertex to $\beta(N[V(P')])$.
Every vertex of this path after the first two lies outside the closed neighborhood of the starting vertex and hence belongs to $\beta(N[V(P')])$.
Thus, the second vertex has the required properties.
For a later extension, let $v$ be the last vertex appended and let $D=\beta(N[V(P'-v)])$.
The vertex $v$ has a neighbor in $D$.
By nesting, $\beta(N[V(P')])$ is a component of $G[D\setminus N(v)]$.
Since $D$ is connected, some vertex of $D\cap N(v)$ has a neighbor in this component.
That vertex is nonadjacent to all path vertices before $v$, since $D$ is disjoint from their closed neighborhood.
Thus, we can extend the induced path at each step, and finiteness ensures termination.

If the resulting path consists of one vertex, then that vertex suffices.
Otherwise, let $P=p_1\cdots p_m$ be the path before its final extension, let $p$ be the vertex appended last, let $B=\beta(N[V(P)])$, and let $T=N(B)$.
The set $T$ is exactly the set $N(V(P))\cap N(B)$ of common neighbors of $V(P)$ and $B$.
Indeed, each neighbor of $B$ outside $B$ lies in $N[V(P)]$, and $B$ is anticomplete to $V(P)$.

We claim that $T\cup N[p]$ hits $\mathcal B$.
By connectedness, a member disjoint from $T$ either lies in $B$ or is disjoint from and anticomplete to $B$.
The second possibility would prevent the member from touching a member contained in $B$.
In the first case, the member is disjoint from $N[V(P)]$ and therefore meets $N[p]$ by the stopping condition.

For $1\le i\le j\le m$, let $g(i,j)$ be the minimum number of closed neighborhoods of vertices of $G$ covering the vertices of $T$ with a neighbor in $\{p_i,\ldots,p_j\}$.
Enlarging the segment by one position cannot decrease $g$ and increases it by at most one, since we can add the closed neighborhood of the vertex at the new position.
If $g(1,m)\le 17$, then some set $Z$ of at most $18$ vertices, including $p$, suffices.
Otherwise, let $r$ be the greatest index with $g(r,m)\ge 17$.
Since $g(1,m)\ge18$, we have $g(2,m)\ge17$ and hence $r>1$.
Also, $r<m$ since $g(m,m)\le 1$.
The maximality of $r$ and the bound on the increase give $g(r,m)=17$.
For each $i<r$, let $e_i$ be the least end position with $g(i,e_i)=17$.
Such a position exists by the same bound, since $g(i,i)\le1$ and $g(i,m)\ge g(r,m)$.
For $i=r$, we take $e_r=m$.

For each $1\le i\le r$, the segment from $p_i$ to $p_{e_i}$ satisfies the hypothesis of \cref{lem:segment-separation}.
Let $Y_i$ be the resulting set of at most two vertices.
If $N[Y_i]$ hits $\mathcal B$ for some $i$, then $Y_i$ suffices.
Otherwise, let $H_i=\beta(N[Y_i])$.
Let $j$ be the least index such that $N[H_j]$ is disjoint from the suffix strictly after $p_{e_j}$.
Such an index exists because $e_r=m$.
Let $Z_j$ be a set of $17$ vertices whose closed neighborhoods cover the vertices of $T$ with a neighbor in $\{p_j,\ldots,p_{e_j}\}$.

\begin{itemize}
\item \textbf{Case 1: $j=1$.}
We take $Z=Y_1\cup Z_1\cup\{p\}$.
A member disjoint from $N[Z]$ would lie in $H_1$ and contain a vertex of $T$, since $T\cup N[p]$ hits $\mathcal B$.
By the choice of $Z_1$, every neighbor of this vertex on $P$ would lie strictly after $p_{e_1}$.
Such a neighbor would belong to $N[H_1]$, contrary to the choice of $j$.

\item \textbf{Case 2: $j>1$.}
By the minimality of $j$, the set $N[H_{j-1}]$ meets the suffix strictly after $p_{e_{j-1}}$.
It follows from \cref{lem:segment-separation} that $N[H_{j-1}]$ is disjoint from the prefix strictly before $p_{j-1}$.
We take $Z=Y_{j-1}\cup Y_j\cup\{p\}\cup Z_j\cup\{p_{j-1}\}$.
A member disjoint from $N[Z]$ would lie in both $H_{j-1}$ and $H_j$ and contain a vertex of $T$.
The restrictions on $N[H_{j-1}]$ and $N[H_j]$ exclude all neighbors of this vertex before $p_{j-1}$ or after $p_{e_j}$.
By our choice of $Z$, this vertex is nonadjacent to $p_{j-1}$ and to every vertex from $p_j$ through $p_{e_j}$.
Thus, it has no neighbor on $P$, contrary to the definition of $T$.
\end{itemize}

In both cases, $|Z|\le 2+2+1+17+1=23$.
\end{proof}

\subsection{Hitting a bramble near a vertex}\label{sec:local}

In this subsection, we prove the local part, \cref{lem:localhit}.
Let $J$ be a hub-free even-hole-free graph and let $a\in V(J)$.
We consider a bramble in $J-a$ whose members all meet the neighborhood of $a$ in $J$.
We first use \cref{lem:routes} to find a set $W$ meeting every path in $J-a$ from this neighborhood to a suitable atom outside $N_J[a]$.
To locate the atom, we intersect the members of the bramble with $N_J(a)$ and look for a set $Q$ of independence number at most two that hits these intersections.
Whenever no such set exists, the intersections identify a component in which to look for the atom.
We keep $Q$ separate from $W$ because we can add $a$ to $Q$ without exceeding the bound of two.

\begin{lemma}\label{lem:localhit}
Let $J$ be a hub-free even-hole-free graph and let $a\in V(J)$.
If $\mathcal B$ is a nonempty bramble in $J-a$ and every member of $\mathcal B$ meets $N_J(a)$, then there are sets $W\subseteq V(J)$ and $Q\subseteq N_J(a)$ such that $W\cup Q$ hits $\mathcal B$ and the bounds $\alpha_J(W)\le 29$ and $\alpha_J(Q)\le 2$ hold.
\end{lemma}

Throughout this subsection, $J$ and $a$ are as in \cref{lem:localhit}, and we use the notation $X=N_J(a)$ and $D=V(J)\setminus N_J[a]$.
For $S\subseteq V(J)$, we use $\alpha(S)$ for $\alpha_J(S)$, even when $S$ is a clique in an auxiliary graph.

\subsubsection{Covering pairs of endpoints}

To meet every $X$--$A$ path for an atom $J[A]$, it suffices to select at least one endpoint of each such path.
We first study this choice for an arbitrary set of pairs.
Let $Y\subseteq V(J)\setminus X$ and let $R\subseteq X\times Y$.
Two pairs in $R$ \emph{conflict} on the first side if their first coordinates are equal or adjacent in $J$.
They conflict on the second side if their second coordinates are equal or adjacent in $J$.
Two pairs conflict if they conflict on at least one side.
In particular, each pair conflicts with itself.
We name this relation because the proof of \cref{lem:endpointcover} counts pairs of conflicting members.

If $R$ has no five pairwise nonconflicting members, then we can cover $R$ by two sets of vertices, one on each side, with a separate bound on the independence number of each set.
The two bounds add up to the bound of $29$ for $W$ in \cref{lem:localhit}.

\begin{lemma}\label{lem:endpointcover}
If $Y\subseteq V(J)\setminus X$ and $R\subseteq X\times Y$ has no five pairwise nonconflicting members, then there exist $U_X\subseteq X$ and $U_Y\subseteq Y$ with $\alpha(U_X)\le 14$ and $\alpha(U_Y)\le 15$ such that every $(x,y)\in R$ satisfies $x\in U_X$ or $y\in U_Y$.
\end{lemma}

\begin{proof}
To show that suitable sets $U_X$ and $U_Y$ exist, we assume the contrary and count conflicts among the members of $R$, allowing each member to have a nonnegative weight.
The hypothesis on five members gives a lower bound for every choice of weights.
To obtain an upper bound, we assign each member to one of its two coordinates.
If every assignment violates one of the independence bounds, then we can repeatedly switch groups of members to the other side.
A sequence of switches returning to the same assignment will give weights for which the upper bound is smaller than the lower bound.

We first prove a lower bound for the weighted count.
For each $e\in R$, let $w_e$ be its weight and let $M$ be the sum of all the weights.
Let $C$ be the sum of $w_e w_f$ over all ordered pairs $(e,f)$ of conflicting members of $R$, including those with $e=f$.
We show that $C\ge M^2/4$ by applying a corollary of Motzkin and Straus~\cite{MotzkinStraus}.
Let $\Gamma$ be the graph with vertex set $R$ in which two distinct members are adjacent if they conflict.
By hypothesis, $\Gamma$ has no independent set of size five.
Motzkin and Straus showed that, for every nonempty graph $F$ and all nonnegative reals $x_u$ with $\sum_{u\in V(F)}x_u=1$, the sum of $x_u^2$ over all vertices $u$ plus twice the sum of $x_ux_{u'}$ over all edges $uu'$ of $F$ is at least $1/\alpha(F)$.
If $M>0$, then applying this bound to $\Gamma$ with $x_e=w_e/M$ gives $C\ge M^2/\alpha(\Gamma)\ge M^2/4$.
If $M=0$, then $C=0$ and the bound holds trivially.

Next, we obtain weights from a sequence of assignments.
Suppose that no cover satisfies both independence bounds.
For each assignment of the members of $R$ to the two sides, let $U_X$ consist of the first coordinates of the members assigned to the first side.
Similarly, let $U_Y$ consist of the second coordinates of the members assigned to the second side.
Since these sets cover $R$, either $U_X$ contains an independent set of $15$ vertices or $U_Y$ contains one of $16$ vertices.
For each vertex of one such independent set, we select a member assigned to that side with the given coordinate.
We record the selected members as a list on that side and switch all of them to the other side.
The members of the list are distinct, and their coordinates on the side they leave are distinct and pairwise nonadjacent.

Since there are finitely many assignments and we can always make another switch, some nonempty sequence of switches returns to its initial assignment.
We count only the lists in this sequence, keeping each occurrence of a repeated list.
Each $e\in R$ switches from the first side to the second as often as it switches in the opposite direction.
Let $w_e$ be this common number.
Thus, $e$ occurs $w_e$ times in the lists on each side.
If there are $s$ lists on the first side and $t$ lists on the second side, then counting all entries on each side gives $M=\sum_{e\in R}w_e=15s=16t>0$.

Finally, we derive an upper bound from pairs of lists.
For an ordered pair of lists on the same side, each of length $k$, we form a bipartite graph on separate copies of their positions.
Two positions in opposite parts are adjacent if the members at these positions conflict on this side.
Each coordinate common to both lists gives an isolated edge, since the coordinates in each list are distinct and pairwise nonadjacent.
After deleting the ends of these isolated edges, we can identify the remaining positions with their coordinates.
The remaining graph is precisely the subgraph of $J$ induced by two disjoint independent sets.
A shortest cycle in this bipartite graph would be an even hole of $J$.
Thus, the entire bipartite graph is a forest, even when the two lists coincide.
It has at most $2k-1$ edges, since rooting each tree gives each non-root vertex exactly one edge to its parent.

If $e$ and $f$ conflict on a fixed side, then the ordered pair $(e,f)$ contributes one edge for each choice of an occurrence of $e$ in the first list and an occurrence of $f$ in the second.
Over all ordered pairs of lists on this side, there are exactly $w_e w_f$ such choices, including when $e=f$.
Adding the two counts includes every term of $C$ at least once and counts twice exactly those pairs that conflict on both sides.
There are $s^2$ ordered pairs of lists of length $15$ on the first side and $t^2$ ordered pairs of lists of length $16$ on the second.
The bound of $2k-1$ edges therefore gives
\begin{equation*}
  \frac{M^2}{4}\le C\le 29s^2+31t^2
  =\left(\frac{29}{225}+\frac{31}{256}\right)M^2
  =\frac{14399}{57600}M^2<\frac{M^2}{4},
\end{equation*}
a contradiction.
\end{proof}

\subsubsection{Intercepting paths to an atom}

We next apply \cref{lem:endpointcover} to the endpoint pairs of the $X$--$A$ paths for an atom $J[A]$ of $J[D]$.
To verify its hypothesis, we require that each component left in $J[D]$ after deleting $A$ has a clique of neighbors in $A$.
The resulting cover meets every connected set joining $X$ to $A$ in $J-a$.

\begin{lemma}\label{lem:atomintercept}
If $A\subseteq D$ induces an atom and $N_J(C)\cap A$ is a clique for every component $C$ of $J[D\setminus A]$, then there is a set $W\subseteq X\cup A$ with $\alpha(W)\le 29$ meeting every connected vertex set of $J-a$ that meets both $X$ and $A$.
\end{lemma}

\begin{proof}
We prove the lemma by applying \cref{lem:endpointcover} to the pairs of endpoints of the $X$--$A$ paths.
Let $R\subseteq X\times A$ consist of all pairs $(x,y)$ for which some $X$--$A$ path starts at $x$ and ends at $y$.
We show that five pairwise nonconflicting members of $R$ would yield three disjoint, pairwise anticomplete $X$--$A$ paths, contrary to \cref{lem:routes}.
We use a bipartite graph to record which first vertices have neighbors on the other paths and prove that this graph is a forest.

Suppose that $(x_i,y_i)$ for $1\le i\le 5$ are five pairwise nonconflicting members of $R$.
For each $i$, let $P_i$ be a corresponding $X$--$A$ path and let $F_i=V(P_i)\setminus\{x_i\}$.
The first vertices $x_i$ are distinct and pairwise nonadjacent, as are the last vertices $y_i$.
As noted after \cref{lem:routes}, the path $P_i$ does not contain $a$.
If $P_i$ has internal vertices, then they lie in one component of $J[D\setminus A]$ with a neighbor $y_i$ in $A$.
Since the neighbors of this component in $A$ form a clique, $y_j$ has no neighbor in this component for every $j\ne i$.
In particular, two nonempty interiors lie in different components.
Thus, the connected sets $F_i$ are disjoint and pairwise anticomplete, even when some $F_i$ consists only of $y_i$.

Let $H$ be the bipartite graph with one part consisting of the first vertices and the other consisting of the sets $F_i$.
In $H$, the vertex $x_i$ is adjacent to $F_j$ precisely when $x_i$ has a neighbor in $F_j$.
Suppose that $H$ has a cycle, and let $\Omega$ be a shortest one.
We replace each segment $x_i F_j x_k$ of $\Omega$ by a shortest $x_i x_k$-path in $J[F_j\cup\{x_i,x_k\}]$.
Such a path exists by the connectedness of $F_j$, and its interior is nonempty since $x_i$ and $x_k$ are nonadjacent.
Its union with the path $x_i a x_k$ is a hole, since $a$ has no neighbor in $F_j$.
Thus, each replacement path has odd length.

Together, the replacement paths form a hole of $J$.
Indeed, their interiors are disjoint, no edge joins two of them, and no edge joins two first vertices.
Each replacement path is induced, and an edge from a different first vertex of $\Omega$ to its interior would give a chord of $\Omega$ in $H$.
If $\Omega$ contains just two first vertices, then the hole in $J$ has even length, since it consists of two odd paths.
If $\Omega$ contains at least three first vertices, then the neighbors of $a$ on this hole are precisely those vertices.
They form an independent set of at least three vertices, giving a proper wheel with center $a$.
Both possibilities are excluded, so $H$ is a forest.

The edges $x_i F_i$ form a perfect matching of $H$.
Contracting these edges gives a forest on five vertices, since a cycle after contraction would expand to a cycle before contraction.
We identify each contracted vertex with its index $i$.
In each tree, the parity of the distance from a root gives a bipartition.
The larger part of the resulting bipartition of the forest contains at least three indices.
For two distinct indices $i,j$ in this part, $x_i$ has no neighbor in $F_j$ and $x_j$ has no neighbor in $F_i$.
Since the first vertices are pairwise nonadjacent and the sets $F_i$ are disjoint and pairwise anticomplete, three of these indices give three disjoint, pairwise anticomplete $X$--$A$ paths, contrary to \cref{lem:routes}.

We can therefore apply \cref{lem:endpointcover} with $Y=A$.
For $W=U_X\cup U_Y$, we have $\alpha(W)\le\alpha(U_X)+\alpha(U_Y)\le 29$.
Every connected vertex set of $J-a$ meeting both $X$ and $A$ contains a shortest path within the set from $X$ to $A$.
Such a path is an $X$--$A$ path, possibly of length one.
At least one of its endpoints belongs to $W$.
\end{proof}

\subsubsection{Two tree decompositions}\label{sec:local-td}

We need a tree decomposition into atoms to locate a set $A$ as in \cref{lem:atomintercept}.
We will also use a tree decomposition into cliques to find a set that hits a bramble in an auxiliary graph.
Both decompositions are standard.

Let $H$ be a nonempty graph.
If $S$ is a clique cutset of $H$ and $C$ is a component of $H-S$, then $H$ arises from $H[V(C)\cup S]$ and $H-V(C)$ by pasting these graphs along the clique $S$ in the sense of Diestel~\cite{Diestel}.
Both graphs have fewer vertices than $H$.
Repeating this step, as in the decomposition by clique cutsets due to Tarjan~\cite{Tarjan} and described by Cameron et~al.~\cite{Cameron2018cap}, we construct $H$ recursively from atoms by pasting along cliques.
Hence, $H$ has a tree decomposition in which each bag induces an atom and each adhesion is a clique~\cite{Diestel}.

For every bag $A$ in this decomposition, the neighbors in $A$ of each component of $H-A$ form a clique.
Indeed, let $s$ be a node with bag $A$, and let $C$ be a component of $H-A$.
The adhesions of the tree edges at $s$ are contained in $A$.
If $C$ met bags in two components of $T-s$, where $T$ is the tree of the decomposition, then \cref{lem:td-facts}\labelcref{lem:td-facts-a} applied to the edge joining $s$ to one of these components would give a vertex of $C$ in $A$.
Hence, all bags meeting $C$ lie in one component of $T-s$.
Every neighbor of $C$ in $A$ occurs at $s$ and in that component, since some bag contains the ends of its edge to $C$.
Since the nodes whose bags contain a given vertex induce a subtree, all these neighbors belong to the adhesion of the edge joining $s$ to that component, and they form a clique.

Recall that a graph is chordal if it has no hole.
Every chordal graph has a tree decomposition into cliques~\cite{Diestel}.

\subsubsection{Connections through \texorpdfstring{$D$}{D}}

To keep track of the connections through $D$ after deleting a set $Z\subseteq D$, we form a graph $H_Z$ on $X$ from $J[X]$ by making $N_J(C)\cap X$ a clique for each component $C$ of $J[D\setminus Z]$.
In particular, two distinct vertices $x,y$ of $X$ nonadjacent in $J$ are adjacent in $H_Z$ precisely when $\{x,y\}\subseteq N_J(C)$ for some component $C$ of $J[D\setminus Z]$.

We will use a clique of $H_Z$ to hit the sets $B\cap X$ for the members $B$ of a bramble.
If the clique has independence number greater than two in $J$, then its independent sets of size three in $J$ identify a single component $C$ of $J[D\setminus Z]$, in the sense that all these sets are contained in $N_J(C)$.

\begin{lemma}\label{lem:localsupport}
For every $Z\subseteq D$, the graph $H_Z$ is chordal.
If $M$ is a clique of $H_Z$ with $\alpha(M)\ge 3$, then for each independent set $I$ of size three in $J[M]$, there is a unique component $C$ of $J[D\setminus Z]$ with $I\subseteq N_J(C)$, and this component is the same for all such sets $I$.
\end{lemma}

\begin{proof}
To prove that $H_Z$ is chordal and that a unique component $C$ exists and is the same for all sets $I$, we replace added edges of $H_Z$ by paths through components of $J[D\setminus Z]$.
A hole of $H_Z$ would then give the rim of a proper wheel in $J$.
The same argument shows that the three pairs in an independent set of size three in $J[M]$ lie in the neighborhood of a common component.
Finally, we compare such sets by changing one vertex at a time.

First, suppose that $x$ and $y$ are distinct vertices of $X$ nonadjacent in $J$, and let $C$ be a component of $J[D\setminus Z]$ with $\{x,y\}\subseteq N_J(C)$.
A shortest $xy$-path in $J[C\cup\{x,y\}]$ forms a hole with $xay$, since $a$ has no neighbor in $C$.
The path therefore has odd length.
If two different components had this property, then the two resulting paths would form an even hole, since their interiors are disjoint and no edge joins them.
Thus, the component $C$ is unique.

Suppose that $H_Z$ has a hole.
For each added edge on this hole, we replace the edge by the path just described.
No third vertex of the hole has a neighbor in the component used for the replacement, since the three vertices would form a triangle in the hole.
In particular, different added edges use different components.
The interiors of the new paths are therefore disjoint, with no edges joining distinct interiors.
No chord joins two original vertices, because $H_Z$ contains all the edges of $J[X]$ and the ends of each replaced edge are nonadjacent in $J$.
The paths are induced, and the exclusion of a third neighbor rules out all remaining chords.
Hence, we obtain a hole of $J$ on which $a$ is adjacent to all the original vertices and to none of the new ones.
At least four vertices are original, so $a$ is the center of a proper wheel, a contradiction.

Now let $M$ be a clique of $H_Z$ with $\alpha(M)\ge 3$ and let $I$ be an independent set of size three in $J[M]$.
For each pair in $I$, some component of $J[D\setminus Z]$ has the pair in its neighborhood.
If no component $C$ satisfies $I\subseteq N_J(C)$, then the three components for the pairs are distinct, and none of them contains a neighbor of the vertex of $I$ outside the corresponding pair.
Replacing the three edges of this triangle in $H_Z$ gives a hole in $J$.
Indeed, the three paths are induced, their interiors lie in distinct components, and the vertices of $I$ are pairwise nonadjacent in $J$.
The neighbors of $a$ on the hole are precisely the three vertices of $I$, again giving a proper wheel.
Thus, $I\subseteq N_J(C)$ for some component $C$, and each pair in $I$ determines this component uniquely.

It remains to compare two independent sets $I$ and $I'$ of size three in $J[M]$.
We change $I$ into $I'$ one vertex at a time, keeping an independent set of size three throughout.
Suppose that $I\ne I'$ and let $h=|I\setminus I'|=|I'\setminus I|$.
The subgraph of $J$ induced by their symmetric difference is a bipartite forest, since its two parts are independent and a shortest cycle would be an even hole.
It has at most $2h-1$ edges, so some vertex $v\in I'\setminus I$ has at most one neighbor in $I\setminus I'$.
Since $I'$ is independent, $v$ has no neighbor in $I\cap I'$.
If $v$ has a neighbor in $I$, then we replace that neighbor by $v$.
Otherwise, we replace an arbitrary vertex of $I\setminus I'$ by $v$.
The new set is independent and has one more vertex in common with $I'$.
The unchanged pair forces its component to be the same as before.
Repeating this step proves the assertion.
\end{proof}

\subsubsection{Nested components and the choice of an atom}

In this subsection, we prove \cref{lem:localhit} by using nested components to choose an atom.
Let $\mathcal B$ be a nonempty bramble in $J-a$ whose members all meet $X$.
For $Z\subseteq D$, let
\[
 \mathcal F_Z=\{B\cap X: B\in\mathcal B\text{ and }B\cap Z=\varnothing\}.
\]
We use $\mathcal Z$ for the family of all $Z\subseteq D$ for which no set $Q\subseteq X$ with $\alpha(Q)\le 2$ hits $\mathcal F_Z$.
Equivalently, $Z\in\mathcal Z$ if and only if for every such $Q$ some member of $\mathcal B$ is disjoint from $Z\cup Q$.
In particular, taking $Q=\varnothing$ shows that $\mathcal F_Z$ is nonempty for $Z\in\mathcal Z$.

We compare the components obtained from \cref{lem:localsupport} as the deletion set $Z$ grows.
Since we delete vertices only in $D$, the set $B\cap X$ of each member $B$ disjoint from the deleted set remains unchanged.
We use this fact to choose components that are nested whenever the deletion sets are nested.

\begin{lemma}\label{lem:localnesting}
For each $Z\in\mathcal Z$, we can choose a component $C_Z$ of $J[D\setminus Z]$ so that $C_Z\subseteq C_{Z'}$ whenever $Z,Z'\in\mathcal Z$ and $Z'\subseteq Z$.
\end{lemma}

\begin{proof}
We obtain components $C_Z$ with the required inclusions by finding, for each $Z\in\mathcal Z$, a clique of $H_Z$ hitting $\mathcal F_Z$ and using three vertices of this clique that are pairwise nonadjacent in $J$ to select $C_Z$.
For $Z'\subseteq Z$ with $Z,Z'\in\mathcal Z$, we compare the two choices along a path in a tree decomposition of $H_{Z'}$.
Each adhesion along the path will contain three vertices that are pairwise nonadjacent in $J$, which forces consecutive bags to determine the same component.

For every connected vertex set $S$ of $J-a$ disjoint from $Z$ and meeting $X$, the set $S\cap X$ is connected in $H_Z$.
Indeed, on a path in $J[S]$ joining two vertices of $X$, consecutive visits to $X$ give adjacent vertices of $H_Z$.
They are either adjacent in $J$ or both have neighbors in one component of $J[D\setminus Z]$.
If two members of $\mathcal B$ are disjoint from $Z$, then their union also satisfies these conditions, since they touch.
The union of their intersections with $X$ is therefore connected in $H_Z$, so these two nonempty sets touch in $H_Z$.
Thus, $\mathcal F_Z$ is a bramble in $H_Z$.

For $Z\in\mathcal Z$, the graph $H_Z$ is nonempty since $\mathcal F_Z$ is nonempty, and it is chordal by \cref{lem:localsupport}.
We choose a tree decomposition of $H_Z$ into cliques.
By \cref{lem:td-facts}\labelcref{lem:td-facts-c}, some bag $M_Z$ hits the bramble $\mathcal F_Z$.
Since $Z\in\mathcal Z$, we have $\alpha(M_Z)\ge 3$.
By \cref{lem:localsupport}, there is a unique component $C_Z$ of $J[D\setminus Z]$ such that $I\subseteq N_J(C_Z)$ for every independent set $I$ of size three in $J[M_Z]$.

Suppose that $Z,Z'\in\mathcal Z$ and $Z'\subseteq Z$.
Every component of $J[D\setminus Z]$ lies in one component of $J[D\setminus Z']$.
It follows that $H_Z$ is a subgraph of $H_{Z'}$.
By \cref{lem:td-facts}\labelcref{lem:td-facts-b}, some bag $R$ of the chosen decomposition of $H_{Z'}$ contains the clique $M_Z$.
Each member of $\mathcal F_Z$ also belongs to $\mathcal F_{Z'}$, so it meets both $M_{Z'}$ and $R$.
Since it is connected in $H_{Z'}$, \cref{lem:td-facts}\labelcref{lem:td-facts-a} shows that it meets each adhesion on the tree path from the node with bag $M_{Z'}$ to the one with bag $R$.
Every such adhesion therefore hits $\mathcal F_Z$ and has independence number at least three in $J$, since $Z\in\mathcal Z$.

Each adhesion on this path contains three vertices that are pairwise nonadjacent in $J$ and belong to both incident bags.
By \cref{lem:localsupport}, the independent sets of size three in those two bags are contained in the neighborhood of the same component of $J[D\setminus Z']$.
Following the path from $M_{Z'}$ to $R$, we conclude that $I\subseteq N_J(C_{Z'})$ for every independent set $I$ of size three in $J[R]$.
The conclusion also holds when the path has length zero, since then $R=M_{Z'}$.
In particular, $I\subseteq N_J(C_{Z'})$ for some independent set $I$ of size three in $J[M_Z]$.
The component of $J[D\setminus Z']$ containing $C_Z$ also has $I$ in its neighborhood.
By \cref{lem:localsupport} applied to the clique $I$ of $H_{Z'}$, this component equals $C_{Z'}$, so $C_Z\subseteq C_{Z'}$.
\end{proof}

We now apply the nesting property to the clique adhesions of a decomposition into atoms.
The component chosen for each adhesion determines on which side of the corresponding edge we should look for the atom.

We now restate and prove \cref{lem:localhit}.
\begin{restated}{lem:localhit}
Let $J$ be a hub-free even-hole-free graph and let $a\in V(J)$.
If $\mathcal B$ is a nonempty bramble in $J-a$ and every member of $\mathcal B$ meets $N_J(a)$, then there are sets $W\subseteq V(J)$ and $Q\subseteq N_J(a)$ such that $W\cup Q$ hits $\mathcal B$ and the bounds $\alpha_J(W)\le 29$ and $\alpha_J(Q)\le 2$ hold.
\end{restated}

\begin{proof}
We prove the lemma by contradiction, using a tree decomposition into atoms.
Suppose that no such $W$ and $Q$ exist.
We orient the edges of a decomposition tree toward the components chosen in \cref{lem:localnesting}.
At a sink, \cref{lem:atomintercept} will give a set $W$ meeting all members of $\mathcal B$ that meet the bag at that sink.
We then show that the members disjoint from the bag force an edge to point away from the sink.

For every $W\subseteq V(J)$ with $\alpha(W)\le 29$ and every $Q\subseteq X$ with $\alpha(Q)\le 2$, some member of $\mathcal B$ is disjoint from $W\cup Q$.
In particular, every clique in $J[D]$, including the empty set, belongs to $\mathcal Z$.
Let the components $C_Z$ be as in \cref{lem:localnesting}.
The component $C_{\varnothing}$ of $J[D]$ is nonempty, and $C_Z\subseteq C_{\varnothing}$ for all $Z\in\mathcal Z$.

Let $T$ be the tree of a decomposition of $J[C_{\varnothing}]$ into atoms with clique adhesions.
For each edge $e$ of $T$, let $S_e$ be its adhesion.
The component $C_{S_e}$ is contained in $C_{\varnothing}$ and is disjoint from $S_e$.
Since it is connected, \cref{lem:td-facts}\labelcref{lem:td-facts-a} shows that all bags meeting it lie in the same component of $T-e$.
We orient $e$ toward that component.
The finite tree has a sink, since following outgoing edges can never return to an earlier node.
Let $s$ be a sink and let $A$ be its bag.

Every component of $J[C_{\varnothing}\setminus A]$ has a clique of neighbors in $A$ by the property proved in \cref{sec:local-td}.
All other components of $J[D\setminus A]$ have no neighbor in $A$.
By \cref{lem:atomintercept}, there is a set $W\subseteq X\cup A$ with $\alpha(W)\le 29$ meeting every connected set of $J-a$ that meets both $X$ and $A$.
Since every member of $\mathcal B$ meets $X$, every member that meets $A$ also meets $W$.
For every $Q\subseteq X$ with $\alpha(Q)\le 2$, some member is disjoint from $W\cup Q$ and therefore from $A\cup Q$.
Consequently, $A\in\mathcal Z$.

It follows that $C_A$ is a nonempty connected subset of $C_{\varnothing}\setminus A$.
Since $C_A$ lies in a component of $J[C_{\varnothing}\setminus A]$, the argument in \cref{sec:local-td} shows that all bags meeting $C_A$ lie in one component $T'$ of $T-s$.
Let $e$ be the edge joining $s$ to $T'$.
Since $S_e\subseteq A$, \cref{lem:localnesting} gives $C_A\subseteq C_{S_e}$.
Hence, a bag in $T'$ meets $C_{S_e}$, and the orientation of $e$ points away from the sink.
The contradiction proves \cref{lem:localhit}.
\end{proof}

\subsection{Combining the three parts}\label{sec:combine}

In this subsection, we prove \cref{lem:globalhit} by combining \cref{lem:centres,lem:localhit} with the clique covers of \cref{lem:cliquecover}.

\begin{restated}{lem:globalhit}
In a hub-free even-hole-free graph $J$, every bramble is hit by the union of at most $K$ members of $\mathcal C(J)$.
\end{restated}

\begin{proof}
To prove the lemma, we treat the members meeting $N_J[a]$ separately for each vertex $a$ of the set $Z$ given by \cref{lem:centres}.
For the empty bramble, we use the empty union.
Otherwise, let $a$ be one of the at most $23$ vertices of the set $Z$ given by \cref{lem:centres}.
The members meeting $N_J[a]$ but not containing $a$ form a bramble in $J-a$, and each meets $N_J(a)$.
By \cref{lem:localhit}, this subfamily is hit by $W\cup Q$, where $\alpha_J(W)\le29$, the set $Q$ is contained in $N_J(a)$, and $\alpha_J(Q)\le2$.
For an empty subfamily, we take $W=Q=\varnothing$.
Since $a$ is complete to $Q$, we have $\alpha_J(Q\cup\{a\})\le2$.
By \cref{lem:cliquecover}, we can cover $W$ and $Q\cup\{a\}$ by at most $435$ and $3$ members of $\mathcal C(J)$, respectively.
Their union also meets every member containing $a$.
The sum over the vertices of $Z$ is at most $K$.
\end{proof}

\section{Concluding remarks}\label{sec:conclusion}

In this paper, we have shown that \mis{} can be solved in polynomial time on even-hole-free graphs.
The main point of our approach is that we need the bound in \cref{thm:order} only on the subgraph induced by $U(x,r)$ for one suitably chosen pair $(x,r)$ of adjacent vertices in each iteration.

The constants in \cref{eq:constants} make the degree of our running-time bound very large.
Since $L=3K+1=30223$, the function $n^3(n+1)^{2L}$ in the bound of \cref{sec:time} is a polynomial of degree $2L+3=60449$ in $n$.
Thus, our algorithm settles the complexity of \mis{} on even-hole-free graphs, but it is far from practical.
Almost all of this degree comes from the dynamic program: one factor $(n+1)^L$ bounds the number of sets of forbidden vertices stored at a vertex, and a second factor $(n+1)^L$ bounds the number of stored sets with which we compare a set when we search for it in a table.
Every improvement of the bounds in \cref{lem:localhit,lem:centres} or of the bound $L$ in \cref{thm:order} lowers the degree.
For hub-free even-hole-free graphs, how small can the bound $L$ in \cref{thm:order} be made for an ordering that is constructed in polynomial time?
A natural direction is to decide in polynomial time whether some maximum independent set of $G[U(x,r)]$ avoids $N(r)$ while storing provably fewer sets than the families of \cref{sec:tables}.

It remains open whether \mwis{} can also be solved in polynomial time on even-hole-free graphs.
In \cref{lem:safe}, a strict increase in the number of vertices we can add compensates for deleting $r$ from an independent set.
For arbitrary vertex weights, a strict increase in the weight of the added vertices may be smaller than the weight of $r$.

\section*{AI Declaration}
GPT-6.3 Astra and Claude Fable 5.2 were used to assist with developing and reviewing mathematical arguments and drafting and revising the paper.
A Lean formalization of our results is available at \url{https://github.com/hoanganhduc/MIS-Even-Hole-Free}.
The author takes full responsibility for the correctness and content of the paper.

\printtemplatebibliography
\end{document}